%% file: S2_higher_twisting.tex
\documentclass[10pt,a4paper]{article}
\pdfoutput=1

\usepackage{jheppub}
\usepackage{arydshln}
\usepackage[dvipsnames]{xcolor}
\usepackage{tikz}
\usetikzlibrary{positioning}
\usetikzlibrary {arrows.meta}
\input{preamble}

\newif\ifniklas\niklastrue
\RequirePackage{verbatim}
\usepackage{graphicx}
\usepackage{tensor}

\makeatletter
\newwrite\bibinl@out
{\immediate\closeout\bibinl@out\@esphack}
\makeatother

\title{Higher R-twistings and the 2d/2d correspondence}
\author{Heeyeon Kim,}
\author{Hongseok Kim,}
\author{Hyejung Moon,}
\author{and Jaewon Song}
\affiliation{Department of Physics, Korea Advanced Institute of Science and Technology \\291 Daehak-ro, Yuseong-gu, Daejeon 34141, Republic of Korea}
\emailAdd{heeyeon.kim@kaist.ac.kr}
\emailAdd{rstone@kaist.ac.kr}
\emailAdd{moon130@kaist.ac.kr}
\emailAdd{jaewon.song@kaist.ac.kr}

\abstract{
The 2d/2d correspondence recently proposed by Rastelli, Rayhaun, Sacchi, and Zafrir relates supersymmetric partition functions on $S^2$ to CFT correlators on a Riemann surface $\Sigma$.
The unitary 2d $\mathcal{N}=(2,2)$ theory on $S^2$ arises from the reduction of a 4d $\mathcal{N}=2$ SCFT on $\Sigma$, while the non-unitary CFT on $\Sigma$ has the chiral algebra which coincides with the vertex operator algebra (VOA) associated with the parent 4d SCFT.
We propose an extension of this correspondence to the family of vertex algebras associated with higher R-twistings, whose characters are computed by traces of higher powers of the BPS monodromy operator. For this, we introduce a new family of supersymmetric backgrounds on $S^2$ implementing higher R-twistings.
We find that placing the same 2d $\mathcal{N}=(2,2)$ gauge theories proposed in the original 2d/2d correspondence on these backgrounds reproduces a distinguished class of correlation functions of the corresponding family of 2d CFTs.
We test this proposal by explicitly computing four-point correlators associated with the $(A_1, A_2)$ and $(A_1, A_4)$ Argyres–Douglas theories on $S^2\times\Sigma_{0,4}$.
Our results further support the correspondence between a family of vertex algebras arising from the higher R-twisting of a 4d $\mathcal{N}=2$ SCFT and extend it from the level of characters to that of correlation functions. 
}
\begin{document}

\maketitle

\section{Introduction}

Various quantum field theories can be connected in non-obvious ways. One way to realize such a connection is by considering dimensional reduction of a higher-dimensional field theory. For example, compactifying a 6d $\CN=(2, 0)$ theory on a (punctured) Riemann surface gives rise to a four-dimensional superconformal theory (SCFT) labeled by the Riemann surface, whose BPS observables are given by correlation functions of the (non-supersymmetric) two-dimensional theory living on the Riemann surface \cite{Alday:2009aq, Gadde:2009kb}. This relation is known as the 4d/2d correspondence.
Similarly, compactifying 6d theory on a three-manifold leads to the 3d/3d correspondence \cite{Dimofte:2011ju}. An interesting common feature of these correspondences is that they relate a supersymmetric field theory on one side to either a non-supersymmetric conformal field theory or a topological field theory on the other.  

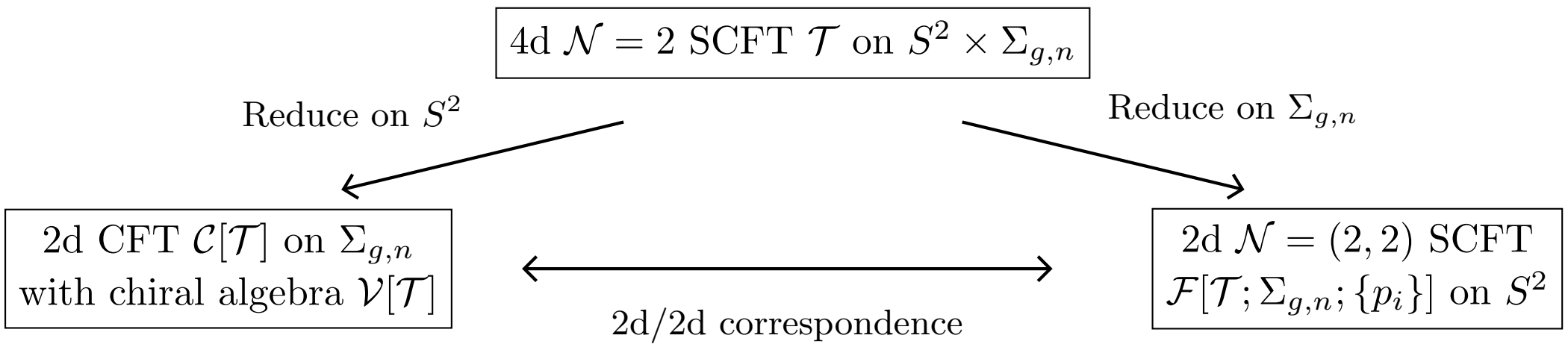
\begin{figure}[h]
\begin{center}
\begin{tikzpicture}
    \draw (0,0) node[draw, align=center] {4d $\cN=2$ SCFT $\cT$ on $S^2\times\Sigma_{g,n}$}
        (-5,-2) node[draw, align=center] {2d CFT $\cC[\cT]$ on $\Sigma_{g,n}$ \\ with chiral algebra $\cV[\cT]$}
        (5,-2) node[draw, align=center] {2d $\cN=(2,2)$ SCFT\\
        $\cF[\cT;\Sigma_{g,n};\{p_i\}]$ on $S^2$};
    \draw[thick, -Straight Barb] (-1.5,-.7) -- (-4,-1.3);
    \draw[thick, -Straight Barb] (1.5,-.7) -- (4,-1.3);
    \draw[thick, Straight Barb-Straight Barb] (-2.4,-2) -- (2.3,-2);
    \draw (-3.9,-.6) node {\small Reduce on $S^2$}
    (3.9,-.6) node {\small Reduce on $\Sigma_{g,n}$}
    (-.05,-2.5) node {\small 2d/2d correspondence}
    ;
\end{tikzpicture}
\label{fig:2d/2d}
\caption{Reduction of 4d $\CN=2$ SCFT and 2d/2d correspondence}
\end{center}
\end{figure}

In the same vein, in a recent paper \cite{Rastelli:2025nyn}, the authors considered compactifying a 4d $\cN=2$ superconformal theory on a Riemann surface to propose a 2d/2d correspondence. Here one side of the correspondence is given by a unitary $\CN=(2, 2)$ supersymmetric field theory, and the other side is given by a non-supersymmetric, non-unitary conformal field theory. The chiral algebra of the non-unitary conformal field theory is identical to the one that appears in the SCFT/VOA correspondence \cite{Beem:2013sza}. 
More precisely, the 2d/2d correspondence arises from two different dimensional reductions of a 4d $\cN=2$ SCFT $\cT$ on $S^2\times \Sigma_{g,n}$, where $\Sigma_{g,n}$ is a Riemann surface with genus $g$ and $n$ punctures.
Punctures may carry additional information (boundary conditions of the 4d fields) that we collectively denote as $\{p_1,\ldots,p_n\}$.
On one hand, reducing $\cT$ on $\Sigma_{g,n}$ yields a $\cN=(2,2)$ SCFT $\cF[\cT;\Sigma_{g,n};\{p_i\}]$ on $S^2$, which depends on the 4d theory $\cT$, Riemann surface $\Sigma_{g,n}$ and the puncture data $\{p_1,\ldots,p_n\}$.
On the other hand, reducing $T$ on $S^2$ yields a non-unitary CFT $\cC[T]$ on $\Sigma_{g,n}$, with local operators inserted on the punctures, where the boundary condition determines the corresponding local operators at each puncture.
The chiral algebra of the 2d CFT $\cC[\cT]$ is the vertex operator algebra $\cV[\cT]$ from the SCFT/VOA correspondence, as illustrated in Figure \ref{fig:2d/2d}. Under this correspondence, the genus $g$ $n$-point function of $\cV[\cT]$, and the $S^2$ partition function of $\cF[\cT;\Sigma_{g,n};\{p_i\}]$ on a B-twisted background precisely match.

In this correspondence, the VOA $\cV[\mathcal{T}]$ associated with a 4d $\cN=2$ SCFT $\mathcal{T}$ describes a protected subsector of the 4d theory known as the Schur sector. 
In particular, the Schur index \cite{Gadde:2011ik}
\be
\mathcal{I}_{\text{Schur}}(q) = {\rm Tr}_{\mathcal{H}(S^3)} (-1)^F q^{E-R}~,
\ee
which counts Schur operators weighted by fermion parity, coincides with the vacuum supercharacter of $\cV[T]$:
\be
\mathcal{I}_{\text{Schur}}(q) = \chi_{\cV[T]}(q).
\ee
One important feature of the SCFT/VOA correspondence is that it captures only the chiral algebra of a 2d CFT. In a sense, the 2d/2d correspondence proposed in \cite{Rastelli:2025nyn} provides a way to realize a full 2d CFT whose chiral algebra is precisely the VOA associated with the Schur sector of the 4d theory.

The SCFT/VOA correspondence admits a geometric interpretation in terms of a holomorphic-topological twist and an $\Omega$-deformation \cite{Oh:2019bgz, Jeong:2019pzg, Dedushenko:2023cvd}. 
Consider a 4d $\cN=2$ SCFT on $\mathbb{R}^2\times\mathbb{C}$, twisted by $U(1)_r$ along $\mathbb{R}^2$ and by $U(1)_R\subset SU(2)_R$ along $\mathbb{C}$. 
The resulting theory is topological along $\mathbb{R}^2$ and holomorphic along $\mathbb{C}$ with its local operators forming a Poisson vertex algebra. 
The $\Omega$-deformation $\mathbb{R}^2\rightarrow\mathbb{R}^2_{\epsilon}$ then localizes all degrees of freedom at the tip of the cigar and quantizes the Poisson vertex algebra into a VOA. 

The topological twist by $U(1)_r$ induces $U(1)_r$ holonomy around the circle of the cigar, parametrized by $0\leq\theta<2\pi$. As a consequence, a field $\phi$ of $U(1)_r$ charge $r$ obeys the twisted boundary condition;
\be
\phi(\theta+2\pi)=e^{2\pi ir}\phi(\theta),
\ee

In this paper, we consider a generalization of this background that gives rise to a family of supersymmetric boundary conditions labeled by an integer $k$. For bosonic fields, these take the form
\be
\phi(\theta+2\pi)=e^{-2\pi ik r}\phi(\theta)\ ,
\ee
with $k=-1$ corresponding to the original background. We refer to these generalized backgrounds as \emph{higher R-twistings}. See section \ref{subsec:s2bg} for their precise definition. When the theory contains fields with fractional $U(1)_r$ charges, different values of $k$ can lead to physically distinct boundary conditions, with periodicity determined by the least common multiple of the denominators of the charges.

It was proposed in \cite{Kim:2024dxu, Cecotti:2015lab} that the higher $R$-twistings in the SCFT/VOA correspondence associate a family of vertex algebras $\cV^{(k)}[\cT]$ to a single 4d $\cN=2$ SCFT. See also \cite{Deb:2025ypl, Deb:2025ddc, Chandra:2025qpv}, where the corresponding characters were directly reproduced from the superconformal index. For example, for the $(A_1,A_2)$ Argyres-Douglas theory, the vertex algebras $\cV^{(k)}[\mathcal{T}]$ are given by
\bea\label{eq:a1a2vk}
    (A_1,A_2):& \quad\mathfrak{osp}(1|2)_1,~ (G_2)_1,~ (F_4)_1,~(E_{7\frac12})_1\ ,
\eea
for $k=1,2,3,4$ respectively.

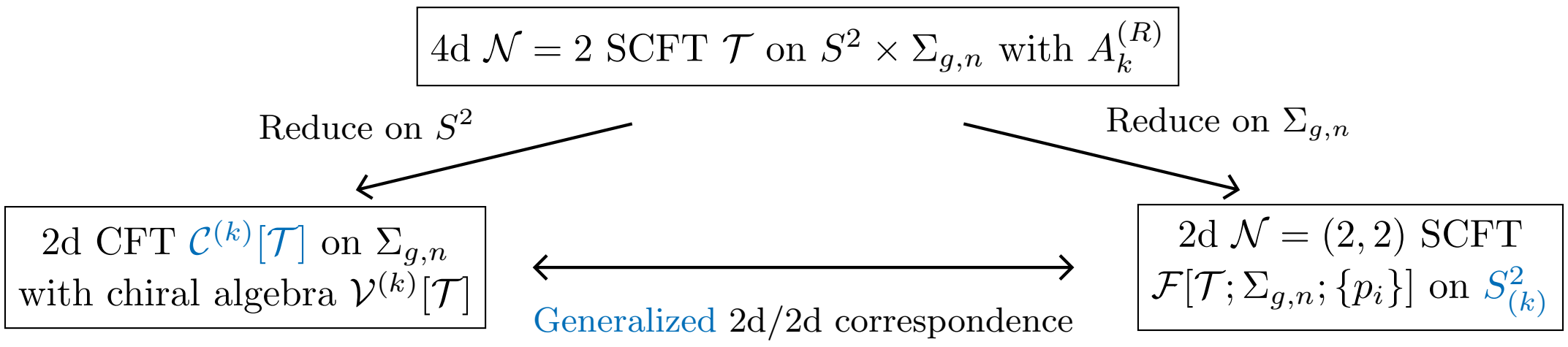
\begin{figure}[h]
\begin{center}
\begin{tikzpicture}
    \draw (0,0) node[draw, align=center] {4d $\cN=2$ SCFT $\cT$ on $S^2\times\Sigma_{g,n}$ {with $A_k^{(R)}$}}
        (-5,-2) node[draw, align=center] {2d CFT ${\color{NavyBlue}\cC^{(k)}[\cT]}$ on $\Sigma_{g,n}$ \\ with chiral algebra $\cV^{(k)}[\cT]$}
        (5,-2) node[draw, align=center] {2d $\cN=(2,2)$ SCFT \\$\cF[\cT;\Sigma_{g,n};\{p_i\}]$ on {\color{NavyBlue}$S^2_{(k)}$}};
    \draw[thick, -Straight Barb] (-1.5,-.7) -- (-4,-1.3);
    \draw[thick, -Straight Barb] (1.5,-.7) -- (4,-1.3);
    \draw[thick, Straight Barb-Straight Barb] (-2.4,-2) -- (2.5,-2);
    \draw (-3.9,-.7) node {\small Reduce on $S^2$}
    (3.9,-.7) node {\small Reduce on $\Sigma_{g,n}$}
    (0.05,-2.5) node {\small {\color{NavyBlue} Generalized} 2d/2d correspondence}
    ;
\end{tikzpicture} 
\caption{Generalized $2d/2d$ correspondence from higher $R$-twistings.}
\label{fig: generalized 2d/2d}
\end{center}
\end{figure}

The existence of a family of vertex algebras under higher $R$-twisting suggests a related generalization of the 2d/2d correspondence, which realizes a family of 2d CFTs possessing the chiral algebras $\cV^{(k)}[\CT]$. 
To this end, we propose a new class of $S^2$ supersymmetric backgrounds $S^2_{(k)}$ that realizes the higher $R$-twist, and argue that the partition function of $\mathcal{F}[\cT;\Sigma_{g,n};\{p_i\}]$ computes a certain $\Sigma_{g,n}$-correlator of 2d CFT $\cC^{(k)}[\cT]$, whose chiral algebra is precisely $\cV^{(k)}[\cT]$. This generalized proposal is illustrated in Figure \ref{fig: generalized 2d/2d}. 

We test this proposal for the $(A_1,A_2)$ and $(A_1,A_4)$ Argyres-Douglas theories on $S^2\times \Sigma_{0,4}$.
In the level-one WZW models associated with the algebras in \eqref{eq:a1a2vk}, the primary fields transform in representations of the finite-dimensional horizontal subalgebra. Consequently, their $n$-point correlators carry $n$ representation indices in each of the holomorphic and antiholomorphic sectors. To compare these correlators with the $S^2$ partition function, we should contract the indices in each sector with an invariant tensor of the horizontal subalgebra.
In particular, we find that the $S^2$ partition function is reproduced by contracting the four-point correlator with a specific rank-four invariant tensor, which we denote by $C^{\cC^{(k)}[\cT]}$,
\be
Z^{(k)}=C^{\cC^{(k)}[\cT]}_{a_1 a_2 a_3 a_4}C^{\cC^{(k)}[\cT]}_{\bar{a}_1 \bar{a}_2 \bar{a}_3 \bar{a}_4}\la \phi~\phi~\phi~\phi \ra_{a_1 a_2 a_3 a_4,\bar{a}_1 \bar{a}_2 \bar{a}_3 \bar{a}_4}.
\ee
Remarkably, the invariant tensor takes a common form across all the examples we study, although 
the physical principle underlying that singles out such an invariant tensor remains unclear.

Our construction demonstrates how a single 2d gauge theory, placed on a family of supersymmetric backgrounds, can compute correlation functions of seemingly unrelated CFTs. As pointed out in \cite{Kim:2024dxu, Gang:2024tlp, Go:2025ixu}, the family of chiral algebras associated with the $(A_1,A_2)$ AD theory exhibits rich arithmetic structure, with the corresponding modular data related by Galois conjugation. Interestingly, we observe that the same Galois action is manifest in the local monodromy eigenvalues of the four-point conformal blocks obtained from our construction, which suggests that the higher $R$-twistings provide a physical realization of this arithmetic operation at the level of genus-zero conformal data.

In addition, our proposal can be used in reverse to obtain explicit predictions for correlation functions of CFTs whose underlying current algebras are poorly understood. In particular, it provides a way to compute a class of correlators without detailed knowledge of the operator product expansions of the currents. We illustrate these predictive aspects of the correspondence in Sections \ref{subsec:e75} and \ref{subsec:x1}, where we are led to consider a generalization to WZW models associated with the intermediate algebras $E_{7\frac12}$ and $X_1$.\footnote{Some care is required in interpreting these models as ordinary WZW models, as the corresponding chiral algebras are expected to be non-rational. In the main text, we restrict our attention to a subsector whose characters span finite-dimensional modular invariant subspaces. Applying the Verlinde formula naively to this subsector yields negative fusion coefficients. We briefly discuss these subtleties and our treatment of them in relevant sections.}

Finally, our proposal raises an important conceptual question: \emph{In what precise sense are these full CFTs microscopically realized on the Riemann surface?} More concretely, what determines the choice of invariant tensor in the four-dimensional construction? Can one recover the full tensor-valued correlation functions by introducing suitable supersymmetric observables or defects in the 4d theory? Addressing these questions may provide a deeper understanding of the microscopic origin of the 2d/2d correspondence and its generalizations proposed in this paper. 

The organization of this paper is as follows:
In section \ref{sec:susybg}, we review the supersymmetric background on $S^2\times \Sigma$ for the 2d/2d correspondence and introduce a new singular background, which is reduced to the usual background for $k=-1$.
In section \ref{sec:S2partition}, we compute the $S^2$ partition function of $\cN=(2,2)$ GLSM on the deformed background. 
We compare the $S^2$ partition function and 4-point function of $\cC^{k}[T]$ for $(A_1,A_2)$ in section \ref{sec:a1a2} and for $(A_1,A_4)$ in section \ref{sec:a1a4}.

\section{Supersymmetric backgrounds}\label{sec:susybg}

\subsection{4d \texorpdfstring{$\CN=2$}{N=2} SCFT on \texorpdfstring{$S^2\times \Sigma$}{S2 x Sigma}}

In this section, we briefly review the rigid supersymmetric background on $S^2\times \Sigma$ for the 2d/2d correspondence \cite{Rastelli:2025nyn,Dedushenko:2023cvd}, together with a mild generalization realizing the higher R-twistings along the $S^2$-direction.

Consider a 4d $\CN=2$ SCFT with supersymmetry algebra
\be
\{Q_\alpha^I, \bar Q_{\dot\alpha J}\} = P_{\alpha\dot\alpha} {\delta^I}_J\ .
\ee
Let $(j_1, j_2)$ denote the charges under $U(1)_{l_1}\times U(1)_{l_2}$, the maximal torus of the Lorentz group $SU(2)_{l_1}\times SU(2)_{l_2}$. The rotation group of $\Sigma$ can be taken to be embedded diagonally, so that the spin along $\Sigma$ is
\be
J^\Sigma = j_1+j_2\ .
\ee
We perform a twist along $\Sigma$ by the maximal torus $U(1)_R\subset SU(2)_R$, defining the twisted spin
\be
J^\Sigma_{\text{twisted}} = J^\Sigma + \frac12 R\ ,
\ee
where $R$ is the generator of $U(1)_R$. There are four supercharges with zero twisted spin:
\be
Q_-^1\ ,~~ Q_+^2\ ,~~ \bar Q^1_{\dot -},~~\bar Q^2_{\dot +}\ ,
\ee
These transform as the four supercharges of a two-dimensional $\CN=(2,2)$ supersymmetry algebra on $S^2$. We identify them with the standard two-dimensional notation as
\be
Q_+\ ,~~\bar Q_-\ ,~~ \bar Q_+\ ,~~ Q_-
\ee
respectively. Their the charges under the $U(1)_V\times U(1)_A$ $R$-symmetry of the 2d $(2,2)$ algebra 
\be
\begin{array}{c|cccc}
& Q_+~ & \bar Q_-~ & \bar Q_+~ & Q_-~\\
\hline
U(1)_V & +1 & -1 & -1 & +1\\
U(1)_A & +1 & +1 & -1 & -1
\end{array}
\ee
This give the identification of the 4d and 2d $R$-symmetries as 
\be
U(1)_R = U(1)_V\ ,\qquad  U(1)_r = U(1)_A\ .
\ee

\subsection{Supersymmetric background on $S^2$ for higher R-twisting} \label{subsec:s2bg}

We review and generalize the A-type background in this section.\footnote{In 2d/2d correspondence, a twist along $S^2$ is done by the axial $R$-symmetry on $S^2$ (B-type), which is $U(1)_r$ in the 4d theory. However, we consider the twist by vector $R$-symmetry (A-type) for the actual computation, since the A-type partition function has been well studied. Due to the 2d mirror isomorphism, we can utilize this A-type partition function to calculate the B-type partition function.} Rigid supersymmetric backgrounds for two-dimensional $\CN=(2,2)$ theories are characterized by solutions to the Killing spinor equations \cite{Doroud:2012xw,Benini:2012ui,Closset:2014pda}
\be\label{eq:kse}
\begin{split}
&(\nabla_\mu -iA^{(R)}_\mu)\epsilon = -\frac12 H \gamma_\mu \epsilon + \frac{i}{2} G \gamma_\mu \gamma^3 \epsilon \ ,\\
& (\nabla_\mu + i A_\mu^{(R)})\bar\epsilon = -\frac12 H \gamma_\mu \bar\epsilon - \frac{i}{2} G \gamma_\mu \gamma^3 \bar\epsilon\ ,
\end{split}
\ee
where $A_\mu^{(R)}$ is the background gauge field for the vector $R$-symmetry, while $H$, $G$ are background fields in the supercurrent multiplet. For the round sphere partition function considered in \cite{Doroud:2012xw,Benini:2012ui}, we take
\be\label{eq:roundS2bg}
A_\mu^{(R)}=H=0\ ,\quad G = -\frac{i}{\ell}\ ,
\ee
where $\ell$ is the radius of the two-sphere. The Killing spinors satisfying \eqref{eq:kse} are
\be\label{eq:killingSpinor}
\epsilon = e^{-i \gamma^2 \theta/2} e^{i\gamma^3\varphi/2}\e_0\ ,\quad \bar\epsilon = e^{i \gamma^2 \theta/2} e^{i\gamma^3\varphi/2}\bar\e_0\ ,
\ee
where $\e_0$ and $\bar\e_0$ are constant Dirac spinors. See Appendix \ref{app:conventions} for conventions.

The localizing supercharge $\CQ$ can be chosen so that
\be\label{eq:localizingQ}
\CQ^2 = J + \frac{R}{2} + \delta_{\text{gauge/flavor}}\ ,
\ee
where $J$ generates the $U(1)$ isometry associated with the Killing vector 
\be
v^\mu = i\bar \epsilon \gamma^\mu \epsilon\ ,
\ee
For bosonic tensor fields, this action is represented as the ordinary Lie derivative $\CL_v$, while for spinor fields it is represented by the Kosmann Lie derivative $\CL^{\mathrm{spin}}_v\psi =
v^\mu\nabla_\mu\psi
+\frac14(\nabla_\mu v_\nu)\gamma^{\mu\nu}\psi$. 

The partition function of gauge theories on this background can be computed by supersymmetric localization as reviewed in Appendix \ref{app:localization}. For a $G=U(1)$ gauge theory with $N_f$ chiral multiplets of gauge charges $1$ and $N_a$ chiral multipelts of gauge charge $-1$, the Coulomb branch representation gives the integral formula
\be\label{eq:CBptnftn}
Z = \sum_{{\mathfrak m}\in\mathbb{Z}}\int_{-\infty}^\infty \frac{da}{2\pi}~z^{i\ell a + \frac{\mathfrak m}{2}} \bar z^{i\ell a-\frac{\mathfrak m}{2}} \prod_{i=1}^{N_f} \frac{\Gamma\left(-i\ell a -i\ell M_i - \frac{{\mathfrak m}}{2}\right)}{\Gamma\left(1+i\ell a + i \ell M_i - \frac{\mathfrak m}{2}\right)} \prod_{j=1}^{N_a} \frac{\Gamma\left(i\ell a -i\ell M_j + \frac{{\mathfrak m}}{2}\right)}{\Gamma\left(1-i\ell a + i \ell M_j + \frac{\mathfrak m}{2}\right)} \ , 
\ee
where we have introduced the complexified twisted mass
\be
M_i=m_i+\frac{i r_i}{2\ell}\,,
\ee
with $m_i$ the twisted mass and $r_i$ the vector $R$-charge of the $i$-th chiral multiplet. The integral contour is defined to enclose every pole either from the fundamental or anti-fundamental chiral multiplet. We also set
\be
z=e^{2\pi i\tau},\qquad
\tau=\frac{\theta}{2\pi}+i\zeta\ ,
\ee
where $\zeta$ is the Fayet-Iliopoulos parameter.

The background admits a one-parameter deformation to the squashed two-sphere background $S^2_b$, while preserving the supercharge \eqref{eq:localizingQ} \cite{Gomis:2012wy}. The deformation is accompanied by
a background connection for the $U(1)$ vector R-symmetry (see Appendix \ref{app:conventions} for our metric convention),
\be
 A^{(R)} = \frac12 \left(1-\frac{\ell}{f(\theta)}\right) d\varphi\ ,
\ee
which vanishes identically in the round sphere limit $f(\theta)\rightarrow \ell$. In the opposite limit $b\to 0$, where the sphere becomes infinitely
elongated, the R-symmetry connection near the north and south poles approaches
\be
A^{(R)}_N \to \frac12\, \omega_N\ ,
\qquad
A^{(R)}_S \to -\frac12\, \omega_S\ ,
\ee
where $\omega_N$ and $\omega_S$ are the corresponding spin connections, implying that the two polar regions realize the $A$- and $\bar A$-twists,
respectively.  The two regions are smoothly connected through the flat
cylindrical region in the middle, where
\be
A^{(R)} \to \frac12\, d\varphi\ .
\ee
As discussed in \cite{Gomis:2012wy}, the partition function is independent of the squashing parameter, which motivates the identification of the partition function \eqref{eq:CBptnftn} as the $n$-point correlator of the full CFT obtained by gluing chiral and anti-chiral conformal blocks of the associated VOAs \cite{Rastelli:2025nyn}.

In this paper, we introduce a family of supersymmetric backgrounds $S^2_{(k)}$, labeled by $k\in \mathbb{Z}$, by turning on a singular flat connection for the $R$-symmetry,
\be\label{eq:Rconnection}
A^{(R)}_k = -\frac12(k+1) d\varphi\ ,\quad H=0\ ,\quad G = -\frac{i}{\ell}\ ,
\ee
defined on the two-punctured sphere $S^2_* = S^2\setminus\{N,S\}$, labeled by $k \in \mathbb{Z}$. This reduces to \eqref{eq:roundS2bg} for $k=-1$. To preserve the supersymmetry algebra \eqref{eq:localizingQ}, we also tensor the
spin bundle on $S^2_*$ with a flat $\mathbb Z_2$ background for fermion
parity, whose holonomy around a non-contractible cycle $\gamma$ encircling the
north pole is
\be\label{eq:parityHol}
\mathrm{Hol}_\gamma\!\left(a_F^{(k)}\right)
=
(-1)^{k+1}\, .
\ee
Equivalently, relative to the original boundary conditions, the fields acquire
the fermion-parity twist
\be
\Phi(\varphi+2\pi)
=
(-1)^{F(k+1)}\Phi(\varphi)\ ,
\ee
where $F$ is the fermion number of $\Phi$. Locally, after an embedding $\mathbb{Z}_2\subset U(1)$, this can be represented as the connection
\be\label{eq:Z2connection}
a_F^{(k)} = \frac12 (k+1) d\varphi\ .
\ee
Together with \eqref{eq:Rconnection}, this leaves the Killing spinor \eqref{eq:killingSpinor} invariant under the $k$-deformation. This corresponds to the algebraic relation
\be
\left[ \CQ, (-1)^F e^{\pi i R} \right] =0\ .
\ee

\begin{figure}[t]
    \centering
    \begin{tikzpicture}
        \draw (0,0) node {\includegraphics[width=.25\textwidth]{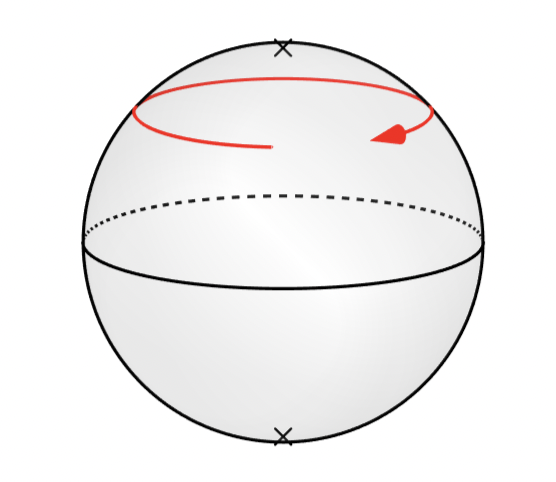}}
            (5.5,0) node {\includegraphics[width=.3\textwidth]{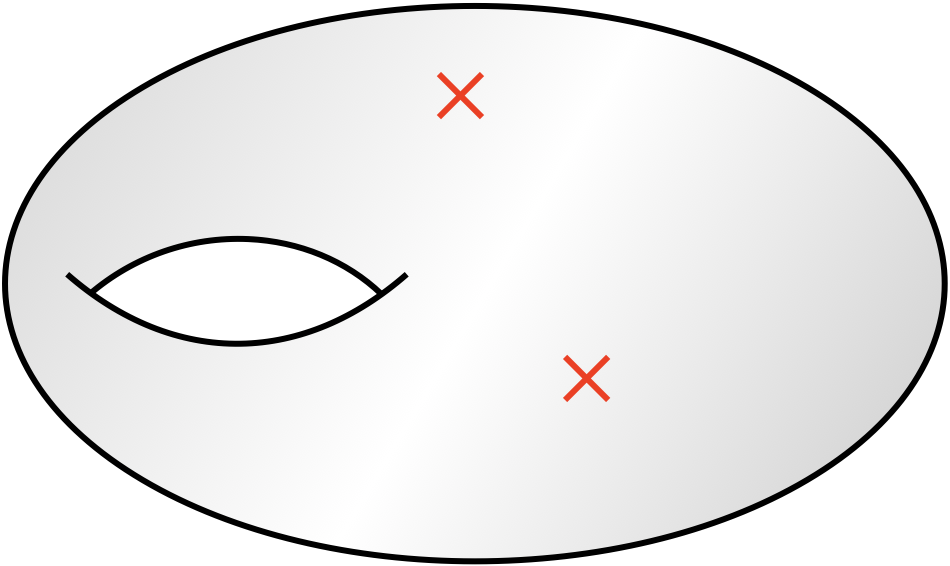}}
            (2.3,0) node {\large $\times$}
            (0.2,-2) node {$S^2\backslash \{N,S\}$}
            (5.5,-2) node {$\Sigma_{g,n}$}
            (-1.5,.7) node {$A^{(R)}_k$};
    \end{tikzpicture}
    \caption{The $R$-symmetry background $A_k^{(R)}$ on $S^2\times \Sigma_{g,n}$. It is singular at the north and south poles.}
    \label{fig:background}
\end{figure}

On the squashed-sphere background, the corresponding $k$-deformation can be implemented by replacing the $R$-symmetry connection with the singular background
\be
 A^{(R)}_k = \frac12 \left(-k-\frac{\ell}{f(\theta)}\right) d\varphi\ ,
\ee
together with the $\mathbb{Z}_2$ holonomy \eqref{eq:parityHol}. In the limit $b\rightarrow 0$, away from the north and south poles, this reduces to
\be
A^{(R)}_k \rightarrow -\frac{k}{2} d\varphi\ ,
\ee
which realizes the twisted compactification with the higher $R$-twisting on each hemisphere, as discussed in \cite{Cecotti:2010fi}. See Figure \ref{fig:background} for an illustration.

Supersymmetric localization on the punctured round sphere $S^2_*$ in the background \eqref{eq:Rconnection} is obtained by a simple modification of the original computations of \cite{Doroud:2012xw,Benini:2012ui}, as we discuss in Appendix \ref{app:localization}. Since the Killing spinor solution \eqref{eq:killingSpinor} can be chosen independently of $k$, the original boundary conditions for the fields around the non-contractible cycle $\gamma$ in $S^2_*$ remain compatible with supersymmetry for an arbitrary integer $k$. The only modification is the shift of the $\CQ^2$-weight of the modes, induced by the replacement of the Lie derivative 
\be
\CL_v \;\rightarrow\; \CL_v - i r_\Phi \iota_v A^{(R)}_k = \CL_v - \frac{ir_\Phi}{2\ell} (k+1)\ .
\ee

The partition function of the $U(1)$ gauge theory \eqref{eq:CBptnftn} then modifies to
\be
Z^{(k)} = \sum_{{\mathfrak m}\in\mathbb{Z}}\int_{-\infty}^\infty \frac{da}{2\pi}~z^{i\ell a + \frac{\mathfrak m}{2}} \bar z^{i\ell a-\frac{\mathfrak m}{2}} \prod_{i=1}^{N_f} \frac{\Gamma\left(-i\ell a -i\ell M^{(k)}_i - \frac{{\mathfrak m}}{2}\right)}{\Gamma\left(1+i\ell a + i \ell M^{(k)}_i - \frac{\mathfrak m}{2}\right)} \prod_{j=1}^{N_a} \frac{\Gamma\left(i\ell a -i\ell M^{(k)}_j + \frac{{\mathfrak m}}{2}\right)}{\Gamma\left(1-i\ell a + i \ell M^{(k)}_j + \frac{\mathfrak m}{2}\right)} \ , 
\ee
where 
\be
M_i^{(k)} = m_i - \frac{ik r_i}{2\ell}\ ,
\ee
which is obtained by uniformly rescaling the $R$-charges of the chiral multiplets by a factor of $-k$.

\section{From a family of $S^2$ partition functions to CFT correlators}\label{sec:S2partition}
The 2d/2d correspondence \cite{Rastelli:2025nyn} relates two 2d theories obtained by compactifying a 4d $\cN=2$ SCFT $\cT$ on $S^2\times \Sigma_{g,n}$, along either of the two factors. Compactification on $S^2$ gives rise to a 2d CFT $\cC[\cT]$ on $\Sigma_{g,n}$, while compactification on  $\Sigma_{g,n}$ yields a 2d SCFT $\cF[\cT;\Sigma_{g,n};\{p_i\}]$ on $S^2$ with B-type supersymmetric background preserving $\cN=(2,2)$ supersymmetry. The correspondence identifies
the B-type $S^2$ partition function of $\cF[\cT;\Sigma_{g,n};\{p_i\}]$ with an $n$-point correlation function of $\cC[\cT]$ on $\Sigma_{g,n}$, where the $n$ external operators are determined by the boundary conditions imposed on the 4d fields at the punctures.

We propose that this correspondence extends naturally to higher $R$-twistings. The partition function of the same $\CN=(2,2)$ SCFT on the deformed background $S^2_{(k)}$ is related to a correlation function of a CFT  $\cC^{(k)}[\cT]$ whose chiral algebras is $\mathcal{V}^{(k)}[\mathcal{T}]$. An important subtlety in formulating this generalization arises when the chiral algebra extends beyond the Virasoro algebra, as in WZW models. In such cases, the primary operators may carry additional indices associated with representations of a Lie algebra, and their correlation functions are therefore naturally tensor-valued. To compare them with the $S^2_{(k)}$ partition function, we consider contracting these indices with appropriate invariant tensors, as detailed in section \ref{subsec:contraction}. Denoting the resulting scalar-valued correlator by $G(z,\overline{z})$, we propose that
\be\label{eq:ZGeq}
Z^{(k)}(z,\overline{z})\sim G(z,\overline{z})~,
\ee
where $\sim$ denotes equality up to a multiplicative factor that factorizes into holomorphic and anti-holomorphic parts, reflecting the counterterm ambiguity of the supersymmetric partition function.

In the following, we test this proposal for the $(A_1,A_2)$ and $(A_1,A_4)$ Argyres-Douglas theories on $S^2\times\Sigma_{0,4}$. Based on the chiral algebras proposed in \cite{Kim:2024dxu}, we identify the corresponding CFTs $\cC^{(k)}[\cT]$ for $k=1,\ldots,4$ and $k=1,2$, respectively, as
\bea\label{eq:a1anck}
    (A_1,A_2):& \quad\mathfrak{osp}(1|2)_1,~ (G_2)_1,~ (F_4)_1,~(E_{7\frac12})_1,\\
   (A_1,A_4):& \quad\mathfrak{osp}(1|4)_1,~ (X)_1.
\eea
In the rest of this section, we summarize the partition function $Z^{(k)}$ on the supersymmetric side of the correspondence. We then turn to the CFT side in Sections \ref{sec:a1a2} and \ref{sec:a1a4}, where we compute the corresponding four-point functions and verify the proposal \eqref{eq:ZGeq}.

\subsection{\texorpdfstring{$(A_1,A_2)$}{(A1,A2)}}\label{subsec:a1a2}
The VOA associated with the $(A_1,A_2)$ theory is the Lee-Yang minimal model $\cM(2,5)$, which has a single non-trivial primary $\phi_{(2,1)}$ of conformal weights $h=\overline{h}=-\frac15$. It was argued in \cite{Rastelli:2025nyn} that the four-point correlator of $\phi_{(2,1)}$,
\be
\begin{split}
    \la\phi_{(2,1)}(z)\phi_{(2,1)}(0)\phi_{(2,1)}(1)\phi_{(2,1)}(\infty)\ra&=|z|^{\frac45}|1-z|^{\frac45}\left|_2F_1\left(\frac35,\frac45;\frac65;z\right)\right|^2\\
    &~~+\frac{\Gamma(\frac15)^2\Gamma(\frac25)\Gamma(\frac65)}{\Gamma(\frac45)^2\Gamma(\frac35)\Gamma(-\frac15)}|z|^{\frac25}|1-z|^{\frac45}\left|_2F_1\left(\frac25,\frac35;\frac45;z\right)\right|^2,
\end{split}
\ee
can be reproduced by the A-type $S^2$ partition function of the following GLSM with $U(1)$ gauge group:\footnote{Using Euler's transformation of a hypergeometric function,
\be
_2F_1(a,b;c;z)=(1-z)^{c-a-b}~_2F_1(c-a,c-b;c;z),
\ee
we obtain another $U(1)$ GLSM with the same $S^2$ partition function up to an overall factor of $|1-z|^{\frac{2}{5}}$:
\begin{center}
    \begin{tabular}{c|cccccc}
    & $\Phi_1$ & $\Phi_2$ & $\tilde\Phi_1$ & $\tilde\Phi_2$ & $F_1$ & $F_2$ \\\hline
         $U(1)_{\text{gauge}}$ & $+1$ & $+1$ & $-1$ & $-1$ & $0$ & $0$\\
         $U(1)_{V}$ & $\frac25$ & $\frac45$ & $\frac25$ & $0$ & $\frac65$ & $\frac65$
    \end{tabular}
\end{center}
However, their partition functions on the deformed background do not agree and are reproduced by contracting the corresponding four-point correlators with another invariant tensor. In the main text, we focus on the original GLSM.
\label{ft:GLSM2}}
\begin{center}
    \begin{tabular}{c|cccccc}
    & $\Phi_1$ & $\Phi_2$ & $\tilde\Phi_1$ & $\tilde\Phi_2$ & $F_1$ & $F_2$ \\\hline
         $U(1)_{\text{gauge}}$ & $+1$ & $+1$ & $-1$ & $-1$ & $0$ & $0$\\
         $U(1)_{V}$ & $\frac25$ & $\frac45$ & $\frac25$ & $\frac45$ & $\frac65$ & $\frac25$
    \end{tabular}
\end{center}
subject to the superpotential
\be
\cW=(\Phi_1)^2\tilde\Phi_1\tilde\Phi_2+\Phi_1\Phi_2(\tilde\Phi_1)^2+F_1\Phi_1\tilde\Phi_1+F_2\Phi_2\tilde\Phi_2+(F_2)^5,
\ee
which fixes the charges of matter fields.
The $S^2$ partition function on the background \eqref{eq:roundS2bg}, up to an overall constant contribution from the gauge singlets, is
\bea
Z(z,\overline{z})&=\sum_{\mathfrak{m}\in\mathbb{Z}}\int_{-\infty}^{\infty} \frac{da}{2\pi} z^{ia+\frac{\mathfrak{m}}{2}}\overline{z}^{ia-\frac{\mathfrak{m}}{2}}\frac{\Gamma(\frac{1}{5}\pm(ia-\frac{\mathfrak{m}}{2}))\Gamma(\frac{2}{5}\pm(ia-\frac{\mathfrak{m}}{2}))}{\Gamma(\frac{4}{5}\mp(ia+\frac{\mathfrak{m}}{2}))\Gamma(\frac{3}{5}\mp(ia+\frac{\mathfrak{m}}{2}))}\\
&=\frac{\Gamma(-\frac15)\Gamma(\frac35)\Gamma(\frac45)}{\Gamma(\frac65)\Gamma(\frac25)\Gamma(\frac15)}|z|^{\frac45}\left|_2F_1\left(\frac35,\frac45;\frac65;z\right)\right|^2+\frac{\Gamma(\frac15)}{\Gamma(\frac45)}|z|^{\frac25}\left|_2F_1\left(\frac25,\frac35;\frac45;z\right)\right|^2\\
&=|1-z|^{-\frac45}\frac{\Gamma(-\frac15)\Gamma(\frac35)\Gamma(\frac45)}{\Gamma(\frac65)\Gamma(\frac25)\Gamma(\frac15)}\la\phi_{(2,1)}(z)\phi_{(2,1)}(0)\phi_{(2,1)}(1)\phi_{(2,1)}(\infty)\ra.
\eea

From the discussion of Section \ref{sec:susybg}, we find that the partition function on the family of backgrounds $S^2_{(k)}$
can be written as
\begin{align}
    Z^{(k)}(z,\bar z)&=|z|^{-\frac{4k}{5}}\frac{\Gamma(-\frac{3k}{5})\Gamma(-\frac{4k}{5})\Gamma(\frac{k}{5})}{\Gamma(1+\frac{3k}{5})\Gamma(1+\frac{4k}{5})\Gamma(1-\frac{k}{5})}\left|_{2}F_{1}\left(-\frac{3k}{5},-\frac{4k}{5};1-\frac{k}{5};z\right)\right|^{2}\nonumber\\
    &~~~~~~~~+|z|^{-\frac{2k}{5}}\frac{\Gamma(-\frac{3k}{5})\Gamma(-\frac{2k}{5})\Gamma(-\frac{k}{5})}{\Gamma(1+\frac{3k}{5})\Gamma(1+\frac{2k}{5})\Gamma(1+\frac{k}{5})}\left|_{2}F_{1}\left(-\frac{2k}{5},-\frac{3k}{5};1+\frac{k}{5};z\right)\right|^{2}~\ ,\label{eq:kpartition}
\end{align}
for for $k=1,2,3$ and $4$.

In Section \ref{sec:a1a2}, we argue that $Z^{(k)}(z,\bar z)$ coincides with the four-point correlator of a family of 2d CFTs whose vertex algebras are predicted by higher powers of the monodromy operator \cite{Kim:2024dxu}.

\subsection{\texorpdfstring{$(A_1,A_4)$}{(A1,A4)}}
The VOA associated with the $(A_1,A_4)$ AD theory is the tricritical Lee-Yang minimal model $\cM(2,7)$, which has two non-trivial primaries $\phi_{(2,1)}$ and $\phi_{(3,1)}$ of conformal weights $h_{(2,1)}=-\frac27$ and $h_{(3,1)}=-\frac37$, respectively. As discussed in \cite{Rastelli:2025nyn}, there are five distinct four-point functions of these primaries, with the corresponding GLSM depending on the choice of external operators. 
Below, we review the four cases that admit a non-trivial GLSM description and compute their partition functions in the presence of higher $R$-twistings.

\paragraph{$(\phi_{(2,1)},\phi_{(2,1)},\phi_{(2,1)},\phi_{(2,1)})$ correlator} We begin with the four-point correlator of $\phi_{(2,1)}$s, given by
\bea\label{correlation four 21}
\la\phi_{(2,1)}(z)\phi_{(2,1)}(0)\phi_{(2,1)}(1)\phi_{(2,1)}(\infty)\ra&=|z|^{\frac87}|1-z|^{\frac87}\left|_2F_1\left(\frac57,\frac87;\frac{10}7;z\right)\right|^2\\
&~~-\frac{\Gamma(\frac{10}7)^2\Gamma(\frac27)\Gamma(-\frac17)}{\Gamma(\frac47)^2\Gamma(\frac57)\Gamma(\frac87)}|z|^{\frac27}|1-z|^{\frac87}\left|_2F_1\left(\frac27,\frac57;\frac47;z\right)\right|^2.
\eea
This correlator can be reproduced by the $S^2$ partition function of a $U(1)$ GLSM with the following matter contents:
\begin{center}
    \begin{tabular}{c|ccccccc}
    & $\Phi_1$ & $\Phi_2$ & $\tilde\Phi_1$ & $\tilde\Phi_2$ & $F_1$ & $F_2$ & $F_3$ \\\hline
         $U(1)_{\text{gauge}}$ & $+1$ & $+1$ & $-1$ & $-1$ & $0$ & $0$ & $0$ \\
         $U(1)_{V}$ & $\frac27$ & $\frac87$ & $\frac27$ & $\frac87$ & $\frac{10}7$ & $-\frac27$ & $\frac{16}7$ 
    \end{tabular}
\end{center}
The $R$-charges of the matter fields are fixed by the superpotential
\be
\cW=(\Phi_1)^2\tilde\Phi_1\tilde\Phi_2+\Phi_1\Phi_2(\tilde\Phi_1)^2+\Phi_1\tilde{\Phi}_1 F_1+\Phi_2\tilde{\Phi}_2 F_2+ F_2 F_3+(F_1)^2 (F_2)^3\ .
\ee
Evaluating the $S^2$ partition function on the background \eqref{eq:roundS2bg}, we obtain
\be
Z(z,\overline{z})=|z|^{\frac87}\frac{\Gamma(-\frac37)\Gamma(\frac57)\Gamma(\frac87)}{\Gamma(\frac{10}7)\Gamma(\frac27)\Gamma(-\frac17)}\left|_2F_1\left(\frac57,\frac87;\frac{10}7;z\right)\right|^2+|z|^{\frac27}\frac{\Gamma(\frac37)}{\Gamma(\frac{4}7)}\left|_2F_1\left(\frac27,\frac57;\frac47;z\right)\right|^2,
\ee
which indeed agrees with \eqref{correlation four 21} up to a counterterm ambiguity.

Applying the prescription of Section \ref{sec:susybg} to the same GLSM, we obtain the partition function on the higher $R$-twisting background $S^2_{(k)}$,
\bea\label{eq:2222kpartition}
Z^{(k)}(z,\bar z)&=|z|^{-\frac{8k}{7}}\frac{\Gamma(\frac{3k}{7})\Gamma(-\frac{5k}{7})\Gamma(-\frac{8k}{7})}{\Gamma(1-\frac{3k}{7})\Gamma(1+\frac{5k}7)\Gamma(1+\frac{8k}7)}\left|_2F_1\left(-\frac{5k}7,-\frac{8k}7;1-\frac{3k}7;z\right)\right|^2\\
&~~~~+|z|^{-\frac{2k}7}\frac{\Gamma(-\frac{3k}7)\Gamma(-\frac{2k}7)\Gamma(-\frac{5k}7)}{\Gamma(1+\frac{3k}7)\Gamma(1+\frac{2k}7)\Gamma(1+\frac{5k}7)}\left|_2F_1\left(-\frac{2k}7,-\frac{5k}7;1+\frac{3k}7;z\right)\right|^2.
\eea

\paragraph{$(\phi_{(3,1)},\phi_{(2,1)},\phi_{(2,1)},\phi_{(2,1)})$ correlator} The fusion rules allow only $\phi_{(3,1)}$ to appear in the intermediate channel of the four-point function $\la\phi_{(3,1)}\phi_{(2,1)}\phi_{(2,1)}\phi_{(2,1)}\ra$. As a consequence, the correlator factorizes completely into holomorphic and anti-holomorphic parts, and therefore can be absorbed into the counterterm ambiguity of the $S^2$ partition function.

\paragraph{$(\phi_{(3,1)},\phi_{(3,1)},\phi_{(2,1)},\phi_{(2,1)})$ correlator} In this case there are two distinct channel decompositions, depending on whether we pair identical or distinct operators. The two decompositions give rise to seemingly different GLSMs, whose $S^2$ partition functions are related by the crossing symmetry of the corresponding CFT correlators. Here, we consider the channel in which distinct operators are paired. The four-point correlator is given by \footnote{Our convention differs from \cite{Rastelli:2025nyn}, where the correlator $\la\phi_{(2,1)}(z)\phi_{(3,1)}(0)\phi_{(3,1)}(1)\phi_{(2,1)}(\infty)\ra$ was computed in t-channel, pairing two $\phi_{(2,1)}$s and two $\phi_{(3,1)}$s. It reduces to \eqref{eq:3322fourpoint} in t-channel, pairing $\phi_{(2,1)}$ and $\phi_{(3,1)}$, under the transformation $z\rightarrow\frac1z$. On the other hand, this transformation of the FI parameter of the $S^2$ partition function corresponds to exchanging the fundamental and anti-fundamental matter. The hypergeometric function appearing in \cite{Rastelli:2025nyn} is obtained from the Coulomb branch representation of the $S^2$ partition function for the given GLSM, by picking poles associated with the anti-fundamental matter, whereas \eqref{eq:3322partition} is obtained by picking up poles associated with the fundamental matter.}
\begin{align}\label{eq:3322fourpoint}
\la\phi_{(3,1)}(z)\phi_{(3,1)}(0)\phi_{(2,1)}(1)\phi_{(2,1)}(\infty)\ra&=|z|^{\frac{12}7}|1-z|^{\frac67}\left|_2F_1\left(\frac57,\frac67,\frac{10}{7};z\right)\right|^2\\
&~~-\frac{\Gamma(\frac{10}{7})^2\Gamma(\frac37)\Gamma(\frac27)^2\Gamma(\frac17)}{\Gamma(\frac47)^3\Gamma(\frac57)^2\Gamma(\frac67)}|z|^{\frac67}|1-z|^{\frac67}\left|_2F_1\left(\frac27,\frac37;\frac47;z\right)\right|^2.\nonumber
\end{align}
The corresponding GLSM has gauge group $U(1)$ and the following matter content and charges:
\begin{center}
    \begin{tabular}{c|ccccccc}
    & $\Phi_1$ & $\Phi_2$ & $\tilde\Phi_1$ & $\tilde\Phi_2$ & $F_1$ & $F_2$ & $F_3$ \\\hline
         $U(1)_{\text{gauge}}$ & $+1$ & $+1$ & $-1$ & $-1$ & $0$ & $0$ & $0$ \\
         $U(1)_{V}$ & $\frac27$ & $\frac87$ & $\frac27$ & $\frac47$ & $\frac27$ & $\frac{8}{7}$ & $\frac{10}{7}$ 
    \end{tabular}
\end{center}
The $R$-charges are fixed by the superpotential
\be
\cW=(\Phi_1)^2\tilde\Phi_1\tilde\Phi_2 (F_1)^2+\Phi_1\Phi_2(\tilde\Phi_1)^2+\Phi_1\tilde{\Phi}_1 F_3+\Phi_2\tilde{\Phi}_2 F_1+ (F_1)^3 F_2+(F_1)^2 F_3,
\ee
The $S^2$ partition function is
\bea\label{eq:3322partition}
Z(z,\overline{z})=|z|^{\frac87}\frac{\Gamma(-\frac37)\Gamma(\frac57)\Gamma(\frac67)}{\Gamma(\frac{10}7)\Gamma(\frac27)\Gamma(\frac17)}\left|_2F_1\left(\frac57,\frac67;\frac{10}7;z\right)\right|^2+|z|^{\frac27}\frac{\Gamma(\frac37)^2\Gamma(\frac27)}{\Gamma(\frac{4}7)^2\Gamma(\frac57)}\left|_2F_1\left(\frac27,\frac37;\frac{4}7;z\right)\right|^2\ ,
\eea
which reproduces \eqref{eq:3322fourpoint} up to a counterterm ambiguity. Turning on the higher $R$-twisting, we obtain
\bea\label{eq:3322kpartition}
Z^{(k)}&=|z|^{-\frac{8k}{7}}\frac{\Gamma(\frac{3k}7)\Gamma(-\frac{5k}7)\Gamma(-\frac{6k}7)}{\Gamma(1-\frac{3k}7)\Gamma(1+\frac{5k}7)\Gamma(1+\frac{6k}7)}\left|_2F_1\left(-\frac{5k}7,-\frac{6k}7;1-\frac{3k}7;z\right)\right|^2\\
&~~~~+|z|^{-\frac{2k}7}\frac{\Gamma(-\frac{3k}7)^2\Gamma(-\frac{2k}7)}{\Gamma(1+\frac{3k}7)^2\Gamma(1+\frac{2k}7)}\left|_2F_1\left(-\frac{2k}7,-\frac{3k}7;1+\frac{3k}7;z\right)\right|^2.
\eea

\paragraph{$(\phi_{(3,1)},\phi_{(3,1)},\phi_{(3,1)},\phi_{(2,1)})$ correlator} In this case, there is only one inequivalent channel decomposition, with two possible intermediate primaries, $\phi_{(2,1)}$ and $\phi_{(3,1)}$. The four-point correlator is
\bea
\la\phi_{(3,1)}(z)\phi_{(3,1)}(0)\phi_{(3,1)}(1)\phi_{(2,1)}(\infty)\ra&=|z|^{\frac87}|1-z|^{\frac87}\left|_2F_1\left(\frac47,\frac57;\frac87;z\right)\right|^2\\
&~~-\frac{\Gamma(\frac27)\Gamma(\frac37)\Gamma(\frac87)^2}{\Gamma(\frac47)\Gamma(\frac57)\Gamma(\frac67)^2}|z|^{\frac67}|1-z|^{\frac87}\left|_2F_1\left(\frac37,\frac47;\frac67;z\right)\right|^2.
\eea
This correlator is reproduced by the $S^2$ partition function of the following $U(1)$ GLSM:
\begin{center}
    \begin{tabular}{c|ccccccc}
    & $\Phi_1$ & $\Phi_2$ & $\tilde\Phi_1$ & $\tilde\Phi_2$ & $F_1$ & $F_2$ & $F_3$ \\\hline
         $U(1)_{\text{gauge}}$ & $+1$ & $+1$ & $-1$ & $-1$ & $0$ & $0$ & $0$ \\
         $U(1)_{V}$ & $\frac27$ & $\frac47$ & $\frac47$ & $\frac67$ & $\frac27$ & $\frac{6}{7}$ & $\frac{8}{7}$ 
    \end{tabular}
\end{center}
subject to the superpotential
\be
\cW=(\Phi_1)^2\tilde\Phi_1\tilde\Phi_2+\Phi_1\Phi_2(\tilde\Phi_1)^2+\Phi_1\tilde{\Phi}_1 F_3+\Phi_2\tilde{\Phi}_2 (F_1)^2+ (F_1)^4 F_2+F_2 F_3\ .
\ee
Evaluating the $S^2$ partition function, we find
\be
Z(z,\overline{z})=|z|^{\frac47}\frac{\Gamma(-\frac17)\Gamma(\frac47)\Gamma(\frac57)}{\Gamma(\frac{8}7)\Gamma(\frac37)\Gamma(\frac27)}\left|_2F_1\left(\frac47,\frac57;\frac{8}7;z\right)\right|^2+|z|^{\frac27}\frac{\Gamma(\frac17)}{\Gamma(\frac{6}7)}\left|_2F_1\left(\frac37,\frac47;\frac{6}7;z\right)\right|^2.
\ee
On the higher $R$-twisting background $S^2_{(k)}$, this generalizes to
\bea\label{eq:3332kpartition}
Z^{(k)}&=|z|^{-\frac{4k}7}\frac{\Gamma(\frac{k}7)\Gamma(-\frac{4k}7)\Gamma(-\frac{5k}7)}{\Gamma(1-\frac{k}7)\Gamma(1+\frac{4k}7)\Gamma(1+\frac{5k}7)}\left|_2F_1\left(-\frac{4k}7,-\frac{5k}7;1-\frac{k}7;z\right)\right|^2\\
&~~~~+|z|^{-\frac{2k}7}\frac{\Gamma(-\frac{k}7)\Gamma(-\frac{3k}7)\Gamma(-\frac{4k}7)}{\Gamma(1+\frac{k}7)\Gamma(1+\frac{3k}7)\Gamma(1+\frac{4k}7)}\left|_2F_1\left(-\frac{3k}7,-\frac{4k}7;1+\frac{k}7;z\right)\right|^2.
\eea

\paragraph{$(\phi_{(3,1)},\phi_{(3,1)},\phi_{(3,1)},\phi_{(3,1)})$ correlator} Finally, we consider the four-point function of the identical primaries $\phi_{(3,1)}$. This is the example where all the three primaries, $\phi_{(2,1)}$, $\phi_{(3,1)}$ and the identity, appear in the intermediate channel. The corresponding four-point correlator is
\begin{align}
\la\phi_{(3,1)}(z)\phi_{(3,1)}(0)\phi_{(3,1)}(1)\phi_{(3,1)}(\infty)\ra&=|z|^{\frac{12}7}|1-z|^{-\frac{12}7}\left|_{3}F_{2}\left(
    \begin{array}{c}
        \frac{6}{7},\frac{5}{7},\frac{9}{14}\\ \frac{9}{7},\frac{10}{7}
    \end{array};
    -\frac{4z}{(z-1)^2}
    \right)\right|^2\\
    &~~-\frac{\Gamma(\frac17)^2\Gamma(\frac27)\Gamma(\frac{10}{7})^2}{\Gamma(\frac37)\Gamma(\frac47)\Gamma(\frac57)\Gamma(\frac67)^2}|z|^{\frac87}|1-z|^{-\frac47}\left|_{3}F_{2}\left(
    \begin{array}{c}
        \frac{3}{7},\frac{4}{7},\frac{5}{14}\\ \frac{5}{7},\frac{8}{7}
    \end{array};
    -\frac{4z}{(z-1)^2}
    \right)\right|^2\nonumber\\
    &~~+\frac{\Gamma(\frac17)\Gamma(\frac27)^3\Gamma(\frac37)^2\Gamma(\frac87)^2\Gamma(\frac{10}{7})^2}{\Gamma(\frac37)\Gamma(\frac47)\Gamma(\frac57)\Gamma(\frac67)^3}|z|^{\frac67}\left|_{3}F_{2}\left(
    \begin{array}{c}
        \frac{2}{7},\frac{3}{7},\frac{3}{14}\\ \frac{4}{7},\frac{6}{7}
    \end{array};
    -\frac{4z}{(z-1)^2}
    \right)\right|^2.\nonumber
\end{align}
The GLSM reproducing this correlator has a non-abelian gauge group $U(2)$, with the following matter content:\footnote {In this case, the identification of the parameters is slightly modified. The four-point correlator with modular parameter $z$ is reproduced by the $S^2$ partition function upon replacing the FI parameter $z$ with $-z$.}:
\begin{center}
    \begin{tabular}{c|cccccccc}
    & $A$ & $\Phi_1$ & $\Phi_2$ & $\tilde\Phi_1$ & $\tilde\Phi_2$ & $F_1$ & $F_2$ & $F_{3,4}$ \\\hline
         $U(2)_{\text{gauge}}$ & $\mathbf{4}$ & $\mathbf{2}$ & $\mathbf{2}$ & $\overline{\mathbf{2}}$ & $\overline{\mathbf{2}}$ & $0$ & $0$ & $0$ \\
         $U(1)_{V}$ & $\frac47$ & $\frac47$ & $\frac27$ & $\frac47$ & $\frac27$ & $\frac{2}{7}$ & $\frac87$ & $\frac{10}{7}$ 
    \end{tabular}
\end{center}
The superpotential is
\be
\cW=\tilde{\Phi}_1 A \Phi_1 F_1+\tilde{\Phi}_2 A \Phi_2 (F_1)^3+\tilde{\Phi}_1 \Phi_1 (F_1)^3+\tilde{\Phi}_2\Phi_2 F_3+\tilde{\Phi}_1\Phi_2 F_2+(F_1)^3 F_2+ (F_1)^2 F_3+ (F_1)^2 F_4,
\ee
The $S^2$ partition function is
\begin{align}
    Z(z,\overline{z})&=\left|\frac{z}{(1+z)^2}\right|^\frac{12}7\frac{\Gamma(-\frac17)\Gamma(-\frac37)\Gamma(\frac47)\Gamma(\frac67)}{\Gamma(\frac87)\Gamma(\frac{10}7)\Gamma(\frac37)\Gamma(\frac17)}\left|_{3}F_{2}\left(
    \begin{array}{c}
        \frac{6}{7},\frac{5}{7},\frac{9}{14}\\ \frac{9}{7},\frac{10}{7}
    \end{array};
    \frac{4z}{(1+z)^2}
    \right)\right|^2\nonumber\\
    &~~~~+\left|\frac{z}{(1+z)^2}\right|^\frac{8}{7}\frac{\Gamma(\frac47)\Gamma(\frac17)\Gamma(-\frac17)\Gamma(\frac27)}{\Gamma(\frac37)\Gamma(\frac{6}7)\Gamma(\frac87)\Gamma(\frac57)}\left|_{3}F_{2}\left(
    \begin{array}{c}
        \frac{3}{7},\frac{4}{7},\frac{5}{14}\\ \frac{5}{7},\frac{8}{7}
    \end{array};
    \frac{4z}{(1+z)^2}
    \right)\right|^2\\
    &~~~~+\left|\frac{z}{(1+z)^2}\right|^{\frac67}\frac{\Gamma(\frac27)^3\Gamma(\frac17)\Gamma(\frac37)^2}{\Gamma(\frac57)^3\Gamma(\frac67)\Gamma(\frac47)^2}\left|_{3}F_{2}\left(
    \begin{array}{c}
        \frac{2}{7},\frac{3}{7},\frac{3}{14}\\ \frac{4}{7},\frac{6}{7}
    \end{array};
    \frac{4z}{(1+z)^2}
    \right)\right|^2.\nonumber
\end{align}
The partition function on the higher $R$-twisting background is
\begin{align}\label{eq:3333kpartition}
    Z^{(k)}&=c_1 \left|\frac{z}{(1+z)^2}\right|^{-\frac{12k}7}\left|_{3}F_{2}\left(
    \begin{array}{c}
        -\frac{6k}{7},1+\frac{2k}{7},\frac12-\frac{k}{7}\\ 1-\frac{2k}{7},1-\frac{3k}{7}
    \end{array};
    \frac{4z}{(1+z)^2}
    \right)\right|^2\nonumber\\
    &~~~~+c_2\left|\frac{z}{(1+z)^2}\right|^{-\frac{8k}{7}}\left|_{3}F_{2}\left(
    \begin{array}{c}
        1+\frac{4k}{7},-\frac{4k}{7},\frac12+\frac{k}{7}\\ 1+\frac{2k}{7},1-\frac{k}{7}
    \end{array};
    \frac{4z}{(1+z)^2}
    \right)\right|^2\\
    &~~~~+c_3\left|\frac{z}{(1+z)^2}\right|^{-\frac{6k}7}
    \left|_{3}F_{2}\left(
    \begin{array}{c}
        1+\frac{5k}{7},-\frac{3k}{7},\frac12+\frac{2k}{7}\\ 1+\frac{3k}{7},1+\frac{k}{7}
    \end{array};
    \frac{4z}{(1+z)^2}
    \right)\right|^2,\nonumber
\end{align}
where
\begin{align}
    c_1&=\frac{\Gamma(-\frac{2k}7)\Gamma(-\frac{4k}7)^2\Gamma(\frac k7)\Gamma(\frac{3k}7)\Gamma(-\frac{6k}7)\Gamma(-\frac{3k}7)\Gamma(-\frac{5k}7)}{\Gamma(1+\frac{2k}7)\Gamma(1+\frac{4k}7)^2\Gamma(1-\frac k7)\Gamma(1-\frac{3k}7)\Gamma(1+\frac{6k}7)\Gamma(1+\frac{3k}7)\Gamma(1+\frac{5k}7)}~,\nonumber\\
    c_2&=\frac{\Gamma(-\frac{2k}7)^2\Gamma(-\frac{4k}7)^2\Gamma(-\frac{k}7)\Gamma(\frac k7)\Gamma(-\frac{3k}7)\Gamma(-\frac{5k}7)}{\Gamma(1+\frac{2k}7)^2\Gamma(1+\frac{4k}7)^2\Gamma(1+\frac k7)\Gamma(1-\frac k7)\Gamma(1+\frac{3k}7)\Gamma(1+\frac{5k}7)}~,\\
    c_3&=\frac{\Gamma(-\frac{2k}7)^3\Gamma(-\frac{k}7)\Gamma(-\frac{3k}7)^3\Gamma(-\frac{4k}7)}{\Gamma(1+\frac{2k}7)^3\Gamma(1+\frac k7)\Gamma(1+\frac{3k}7)^3\Gamma(1+\frac{4k}7)}~.\nonumber
\end{align}

In Section \ref{sec:a1a4}, we argue that $Z^{(k)}(z,\bar z)$ coincides with the four-point correlator of a family of 2d CFTs whose vertex algebras are predicted by higher powers of the monodromy operator \cite{Kim:2024dxu}.
The two types of punctures represented by $\phi_{(1,2)}$ and $\phi_{(1,3)}$ at $k=-1$ give rise to primary fields of conformal dimensions $h=2k/7$ and $h=3k/7$, respectively, in $\mathcal{C}^{(k)}[(A_1,A_4)]$ as summarized in the following table.
\begin{center}
\begin{tabular}{c|ccc}\hline
    $k$ & $-1$ & $1$ & $2$\\ \hline
    $\mathcal{C}^{(k)}[(A_1,A_4)]$ & $\mathcal{M}(2,7)$ & $\mathfrak{osp}(1|4)_1$ & $(X_1)_1$ \\ 
    $h=2k/7$& $\phi_{(1,2)}$ & $\mathbf{5}$ & $\mathbf{13}$ \\
    $h=3k/7$& $\phi_{(1,3)}$ & $\mathbf{10}$ & $\mathbf{78}$ \\ \hline
\end{tabular}
\end{center}

\section{Four-point correlators from \texorpdfstring{$(A_1,A_2)$}{(A1,A2)} Argyres-Douglas theory}\label{sec:a1a2}
In this section, we used the Wronskian method to compute the four-point functions of the family of 2d CFTs associated with the $(A_1,A_2)$ AD theory. For $k=1,2,3$ and 4, the corresponding chiral algebras are $\mathfrak{osp}(1|2)_1$, $(G_2)_1$, $(F_4)_1$ and the intermediate vertex algebra $(E_{7\frac12})_1$, respectively.

\subsection{Wronskian method for four-point correlator}\label{subsec: wronskian}
The Wronskian method for computing four-point functions involving only two conformal blocks was developed in \cite{Mukhi:2017ugw,Mukhi:2020sxt}. We briefly review the relevant results for level-one WZW models $\mathfrak g_1$, where $\mathfrak g$ is a Lie (super)algebra. Let us consider a primary field $\phi_A$ of conformal weights $(h_A, h_A)$ transforming in a real representation $A$ of $\mathfrak{g}$, in each chiral sector. We denote the components of this primary multiplet by 
$\phi_{a,b}(z,\bar{z})$, where $a,b=1,\cdots, \text{dim }A$ are representation indices for the left and right copies of $\mathfrak g$, respectively.

We are interested in the four-point function of identical primaries $\phi_A$ obeying the fusion 
\be
    \phi_A\times\phi_A=I+\phi_B~,
\ee
where $I$ is the identity field and $\phi_B$ is a primary field with conformal weight $h_B$. It follows that the four-point function
\be
\mathbb{F}_{a_1 a_2 a_3 a_4,b_1 b_2 b_3 b_4}(z_i,\bar{z}_i)=\langle\phi_{a_1,b_1}(z_1,\bar{z}_1)\phi_{a_2,b_2}(z_2,\bar{z}_2)\phi_{a_3,b_3}(z_3,\bar{z}_3)\phi_{a_4,b_4}(z_4,\bar{z}_4)\rangle,
\ee
admits a decomposition in terms of two independent conformal blocks,
\be\label{eq:4correlator}
\mathbb{F}_{a_1 a_2 a_3 a_4,b_1 b_2 b_3 b_4}(z_i,\bar{z}_i)=\sum_{\alpha,\beta=1,2}X_{\alpha,\beta}F_{\alpha,a_1 a_2 a_3 a_4}(z_i)\overline{F}_{\beta,b_1 b_2 b_3 b_4}(\bar{z}_i),
\ee
where we choose a basis in which $\alpha=1,2$ corresponds to the identity and $\phi_B$ intermediate channels, respectively. The coefficients $X_{\alpha,\beta}$ are determined, up to an overall normalization, by requiring the single-valuedness around $z=0$ and $z=1$. Since $h_B\notin \mathbb{Z}$ in all the examples considered in this section, the single-valuedness requires $X_{12}=X_{21}=0$. Fixing the overall normalization by setting $X_{11}=1$, we determine the remaining coefficient $X_{22}$ by imposing single-valuedness around $z=1$.

When the chiral algebra extends beyond the Virasoro algebra, a single conformal family of the extended chiral algebra generally decomposes into multiple Virasoro families. In particular, descendants with respect to the extended chiral algebra can themselves be Virasoro primaries, which we refer to as secondaries. In WZW models, the affine lowering operators $J^a_{-n}$ transform in the adjoint representation of the horizontal subalgebra $\mathfrak g$, while the Virasoro generators commute with $\mathfrak g$. Consequently, affine descendants can transform in representations of $\mathfrak g$ different from that of the original affine primary.  
  
To account for these contributions, we further decompose each conformal block into a sum of invariant rank-four tensors multiplied by scalar functions, which we refer to as sub-blocks,
\begin{align}
F_{\alpha,a_1 a_2 a_3 a_4}(z_i)=\sum_{p_\alpha\in\{0,\cdots N\}} D_{\alpha,a_1 a_2 a_3 a_4}^{(p_\alpha)}f_\alpha^{(p_\alpha)}(z_i) \ , \label{eq:subblockDecomposition}
\end{align}
where $p_\alpha$ labels the irreducible representations $R_\alpha^{(p_\alpha)}$ of $\mathfrak g$ in $A\otimes A$. We choose the basis of the invariant tensors adapted to the t-channel pairing $(14)\rightarrow(23)$. Then, $D_{\alpha,a_1 a_2 a_3 a_4}^{(p_\alpha)}$ is the invariant tensor combining $A\otimes A$ through $R_\alpha^{(p_\alpha)}$ in $(a_1,a_4)$ and $(a_2,a_3)$ channel. In all the examples considered in this section, the intermediate primary $\phi_B$ coincides with the external primary $\phi_A$. We label the representations $R_\alpha^{(p_\alpha)}$ according to the lowest level $p_\alpha$ at which they appear in the corresponding affine module, as summarized in Table \ref{tab:palpha label}. For a given representation $R\in A\otimes A$, the two labels $p_1$ and $p_2$ are not independent; they satisfy $p_1+p_2=N$. Therefore, we choose $p=p_2$ as a single label of the representation and omit the index $\alpha$ for $R^{(p)}$ and $D^{(p)}$.
{\renewcommand{\arraystretch}{1.3}
\begin{table}[h]
    \centering
    \begin{tabular}{|c|c||c|c|}
         \hline \multicolumn{2}{|c||}{Vacuum channel($\alpha=1$)} & \multicolumn{2}{|c|}{Non-vacuum channel($\alpha=2$)}\\\hline
         $R_1^{(0)}$ & $\mathbf{1}$ & $R_2^{(0)}$ & $A$\\\hline
         $R_1^{(1)}$ & Adj & $R_2^{(1)}$ & $R\in\{(A\otimes A)\cap(A\otimes \text{Adj})\}$ \\\hline
         $\vdots$ & $\vdots$ & $\vdots$ & $\vdots$ \\\hline
         $R_1^{(N)}$ & $A$ & $R_2^{(N)}$ & $\mathbf{1}$\\\hline
    \end{tabular}
    \caption{The labeling of irreducible representation $R_{\alpha}^{(p_\alpha)}\in A\otimes A$. The representation $R_{1}^{(p_1)}$($R_{2}^{(p_2)}$) first appears at level-$p_1$($p_2$) affine descendent of primary field $I$($\phi$).}
    \label{tab:palpha label}
\end{table}}

Fixing the insertion points to $(z_1,z_2,z_3,z_4) = (z,0,1,\infty)$, the Wronskian method determines the number of sub-blocks and their dependence on the cross-ratio $z$ in terms of the conformal weights \cite{Mukhi:2017ugw,Mukhi:2020sxt}
\bea\label{eq:WronskianGen}
N&=8h_A-3h_B+1,\\
f_1^{(p)}(z)&=(z(1-z))^{-2h_A}~_2F_1\left(\frac13(1-4h_A-N)+p,-4h_A+N-p;\frac13(2-8h_A+N);z\right),\\
f_2^{(p)}(z)&=\cN^{(p)}(z(1-z))^{-2h_A}z^{\frac{8h_A+1-N}{3}}\\
&~~~~~~~~\times~_2F_1\left(\frac23(1+2h_A-N)+p,\frac13(1-4h_A+2N)-p;\frac13(4+8h_A-N);z\right),\\
\cN^{(p)}&=a_p\frac{\Gamma(-h_B)}{\Gamma(h_B)}\sqrt{\frac{\Gamma(-4h_A+3h_B+p)\Gamma(1+4h_A-h_B-p)}{\Gamma(-4h_A+h_B+p)\Gamma(1+4h_A-3h_B-p)}},
\eea
 Here the normalization factor $\cN^{(p)}$ is determined only up to a phase $a_p$. For $(G_{2})_1$, $(F_4)_1$ and $(E_{7\frac12})_1$, they are partially constrained by embedding them into $(E_8)_1$, as discussed in \cite{Mukhi:2020sxt}. In the remaining cases, additional input is required to fix the phases.

\subsection{Choice of scalar four-point correlator}\label{subsec:contraction}

The four-point correlator \eqref{eq:4correlator} carries representation indices of $\mathfrak{g}$ in both the holomorphic and antiholomorphic sectors. To compare it with the partition function $Z^{(k)}$, we must specify a prescription for extracting a scalar-valued function $G(z,\bar z)$ from this tensor-valued correlator.

For the examples considered in this section, we propose to extract a scalar four-point function by projecting each of the pairs $(a_1,a_3)$ and $(a_2,a_4)$ onto the singlet representation of the horizontal subalgebra $\mathfrak g$. More explicitly, let $g_{ab}$ be a non-degenerate invariant bilinear form on $A$. The corresponding contraction tensor is given by
\be
C^{a_1a_2a_3a_4}=g^{a_1a_3}g^{a_2a_4}\ ,
\ee
up to an overall normalization. Recall that $D^{(N)}$ corresponds to the singlet representation $R^{(N)}={\bf 1}$ in the $(14)(23)$ pairing. Therefore, $C$ can be equivalently obtained from $D^{(N)}$ by exchanging the third and fourth indices and raising all four indices.\footnote{Alternatively, one can construct $C$ by pairing $(a_1,a_3)$ and $(a_2,a_4)$ through an intermediate representation $R^{(0)}$. Interestingly, the resulting four-point correlator computes the $S^2_{(k)}$ partition function of the alternative GLSM description described in footnote \ref{ft:GLSM2}.} Let $P_{34}$ denote the permutation of the third and fourth tensor factors,
\be
(P_{34}D^{(p)})_{a_1a_2a_3a_4}
=D^{(p)}_{a_1a_2a_4a_3}\ .
\ee
The scalar four-point correlator can then be written as 
\be
G(z,\overline{z})=\sum_{\alpha,\beta}X_{\alpha,\beta}F_\alpha(z)F_\beta(\overline{z})~,
\ee
where the scalar conformal blocks are
\be\label{eq:prescription1}
F_\alpha=\sum_{p=0}^{N}\la P_{34}D^{(N)},D^{(p)}\ra f^{(p)}_\alpha(z)~.
\ee
Here $\la\cdot,\cdot\ra$ denotes the contraction of two rank-four tensors using the invariant bilinear form on $A$.

It is useful to reformulate the prescription \eqref{eq:prescription1} in a way that applies uniformly to all the examples considered in this paper. In particular, the contraction in \eqref{eq:prescription1} makes use of a non-degenerate invariant bilinear form on $A$, which need not exist in general. An example is the representation $\mathbf{57}$ of the intermediate Lie algebra $E_{7\frac12}$, which is not self-dual \cite{Wang:2026gyi,Sextonions}. As we will see, crossing symmetry allows us to express the same prescription entirely in terms of sub-blocks, without explicit reference to an invariant bilinear form on $A$.

To see this, let us first assume that the invariant bilinear form on $A$ is non-degenerate. Since $P_{34}$ preserves the contraction of the invariant tensors, we have
\be
\la P_{34}D^{(N)},D^{(p)}\ra=\la D^{(N)},P_{34}D^{(p)}\ra\ .
\ee
Therefore, we can transfer the action of $P_{34}$ to the conformal block itself. The exchange of the third and fourth insertions induces the transformation $z\rightarrow z/(z-1)$ of the cross-ratio.
\be
\sum_{p=0}^{N}P_{34}D^{(p)}f_\alpha^{(p)}(z)=(1-z)^{-2h_1}\eta_\alpha\sum_{p=0}^{N}D^{(p)}f_\alpha^{(p)}\left(\frac{z}{z-1}\right)\ ,
\ee
where $\eta_\alpha$ is a phase determined by the exchange symmetry of the intermediate primary. Using the orthogonality of the invariant tensors associated with distinct intermediate representations, and also choosing the normalization such that
\be
\la D^{(N)},D^{(p)}\ra=\delta_{pN}\ ,
\ee
we obtain
\bea\label{eq:prescription2}
F_\alpha(z)&=\sum_{p=0}^{N}\la D^{(N)},P_{34}D^{(p)}\ra f_\alpha^{(p)}(z) \\
&=(1-z)^{-2h_1}\eta_\alpha\sum_{p=0}^{N}\la D^{(N)},D^{(p)}\ra f_\alpha^{(p)}\left(\frac{z}{z-1}\right) \\
&=(1-z)^{-2h_1}\eta_\alpha f_\alpha^{(N)}\left(\frac{z}{z-1}\right)\ .
\eea
This is a uniform prescription for extracting the scalar four-point function, projecting onto the singlet subblock in the crossed channel.\footnote{Demanding that \eqref{eq:prescription1} and \eqref{eq:prescription2} are equivalent, we can also fix the phase $a_p$ of $\cN^{(p)}$.}. Since the last expression above is formulated entirely in terms of the subblocks, we propose that this prescription applies equally well to the intermediate Lie algebras we encounter in this paper.

It remains an interesting open question to understand the physical origin of this pairing, and more generally, what singles out the singlet projection in this particular channel from the perspective of the four-dimensional construction.

\subsection{\texorpdfstring{$k=1$: $\mathfrak{osp}(1|2)_1$}{k=1: osp(1|2)1}}\label{subsec:osp12}

Let us review some basic aspects of the representation theory of  $\mathfrak{osp}(1|2)$. Its finite-dimensional irreducible representations(irreps) of $\mathfrak{osp}(1|2)$ are labeled by the isospin $j\in \frac12 \mathbb{Z}_{\geq 0}$ and the Grassmann parity of the highest weight state. Each state of the irrep has a Cartan eigenvalue $m\in\frac12\mathbb{Z}$, which is in the range $-j\leq m\leq j$. We denote an irrep with isospin $j$ and an even (odd) highest weight state by $[j]$($[\tilde{j}]$). We can define the superdimension of an irrep, which is the parity-graded dimension. For $\mathfrak{osp}(1|2)$ irreps, the superdimensions are 
\be
\text{sdim}~[j]=1,~~~~\text{sdim}~[\tilde{j}]=-1.
\ee

 For the ${\mathfrak{osp}(1|2)}_k$ WZW model at positive integer level $k$, the integrable representations satisfy $j\leq\frac k2$. At level $k=1$, there are only two admissible representations with $j=0$ and $j=\frac12$. We consider a four-point correlator of $\phi_{[\frac12]}$ of dimension $h_{[\frac12]}=\frac15$. The tensor product of $\left[\frac12\right]$ decomposes under the horizontal subalgebra as
\be\label{osp12 33 decomposition}
\left[\frac12\right]\otimes\left[\frac12\right]=[0]\oplus\left[\tilde{\frac12}\right]\oplus[1],
\ee
and the fusion rule of $\phi_{[\frac12]}$ is
\be\label{osp12 fusion}
\phi_{[\frac12]}\times\phi_{[\frac12]}=I+\phi_{[\frac12]}.
\ee
Plugging in $h_A=h_B=\frac15$ in \eqref{eq:WronskianGen}, we obtain $N=2$ and
\bea
f_1^{(p)}&=(z(1-z))^{-\frac25}~_2F_1\left(p-\frac35,\frac65-p;\frac45;z\right),\\
f_2^{(p)}&=\cN^{(p)}(z(1-z))^{-\frac25}z^{\frac15}~_2F_1\left(p-\frac25,\frac75-p;\frac65;z\right),\\
\cN^{(p)}&=a_p\frac{\Gamma(-\frac15)}{\Gamma(\frac15)}\sqrt{\frac{\Gamma(\frac85-p)\Gamma(p-\frac15)}{\Gamma(\frac65-p)\Gamma(p-\frac35)}}.
\eea
We identify the three representations in \eqref{osp12 33 decomposition} as
\be
R^{(0)}=\left[\tilde{\frac12}\right],~~~~R^{(1)}=[1],~~~~ R^{(2)}=[0].
\ee

To determine the invariant tensors $D^{(p)}$ explicitly, it is useful to consider symmetric and anti-symmetric parts under $a_1\leftrightarrow a_4$ separately.
For the Lie superalgebra, we should take into account the parity of the states when determining the exchange symmetry.
Let us use a basis $\{|0\ra,|+\ra,|-\ra\}$ of $\left[\frac12\right]$, where $|0\ra$ is Grassmann odd.
Then the state $|0\ra\otimes|0\ra\in\left[\frac12\right]\otimes\left[\frac12\right]$ is anti-symmetric.
In the decomposition \eqref{osp12 33 decomposition}, $[0]$ and $\left[\tilde{\frac12}\right]$ are anti-symmetric and $[1]$ is symmetric.
In this basis, the invariant rank-2 tensor is
\be
g_{ab}=\begin{pmatrix}
    1 & 0 & 0\\
    0 & 0 & 1\\
    0 & -1 & 0
\end{pmatrix}.
\ee
The tensors $D^{(1)}$ and $D^{(0)}+D^{(2)}$ should be propotional to symmetric and anti-symmetric rank-4 tensors $g_{a_1 a_2}g_{a_3 a_4}\pm(-1)^{p(a_1)p(a_4)}g_{a_1 a_3}g_{a_2 a_4}$, where $p(a)$ counts the sign due to exchange of $a_1$ and $a_4$,
\be
p(0)=1,~~~~p(+)=p(-)=0.
\ee
Their relative normalization can be fixed by the expected behavior of the vacuum conformal blocks in the two OPE limits $z\rightarrow0$ and $z\rightarrow1$,
\bea
\lim_{z\rightarrow0}F_{1,a_1 a_2 a_3 a_4}&\sim z^{-\frac25}g_{a_1 a_2}g_{a_3 a_4},\\
\lim_{z\rightarrow1}F_{1,a_1 a_2 a_3 a_4}&\sim (z-1)^{-\frac25}(-1)^{p(a_1)p(a_4)}g_{a_1 a_3}g_{a_2 a_4}.
\eea
Therefore,
\bea
(D^{(0)}+D^{(2)})_{a_1 a_2 a_3 a_4}&=\frac12(g_{a_1 a_2}g_{a_3 a_4}-(-1)^{p(a_1)p(a_4)}g_{a_1 a_3}g_{a_2 a_4}),\\
D^{(1)}_{a_1 a_2 a_3 a_4}&=\frac12(g_{a_1 a_2}g_{a_3 a_4}+(-1)^{p(a_1)p(a_4)}g_{a_1 a_3}g_{a_2 a_4}).
\eea
Furthermore, we can determine $D^{(2)}$ up to a normalization $N^{(2)}$,
\be
D^{(2)}=N^{(2)}g_{a_1 a_4}g_{a_2 a_3}.
\ee
To fix the remaining normalization, we define the trace in the (14)(23) channel by,
\be
\text{Tr}D^{(p)}\equiv \sum_{a,b}(D^{(p)}){}^{a}{}_{ab}{}^{b}=\sum_{a,b,a',b'}(g^{-1})^{aa'}(D^{(p)})_{a'abb'}(g^{-1})^{b'b},
\ee
where $(g^{-1})^{aa'}$ is the inverse invariant bilinear form.
Then, we demand that $\text{Tr}D^{(p)}$ counts the degeneracy of intermediate states,\footnote{For WZW models of ordinary Lie algebras, this normalization is also consistent with the transformation of the conformal blocks under exchanging $(a_3,a_4)$; $\sum_{p}(P_{34}D^{(p)})f^{(p)}_{\alpha}=\eta_\alpha\sum_{p}D^{(p)}(P_{34}f^{(p)}_{\alpha})$.}
\be\label{traceD}
\text{Tr}D^{(p)}=\text{dim}~ R^{(p)}.
\ee
It is straightforward to check that $\text{Tr}D^{(0)}+\text{Tr}D^{(1)}+\text{Tr}D^{(2)}=9$, showing that it correctly counts the degeneracy of the total internal state. 
Demanding this condition, we can fix the normalization to $N^{(2)}=-1$. 

Following the prescription of Section \ref{subsec:contraction}, we construct the scalar conformal blocks $F_\alpha(z)$ by contracting each tensor-valued conformal block with the invariant tensor
\be
C^{a_1a_2a_3a_4}
=(-1)^{p(a_3)p(a_4)}(D^{(2)})^{a_1a_2a_4a_3}
=-(-1)^{p(a_3)p(a_4)}(g^{-1})^{a_1a_3}(g^{-1})^{a_2a_4}\ .
\ee
Using the explicit expressions for $D^{(p)}$ above, we find
\be
F_\alpha=-f^{(0)}_\alpha-f^{(1)}_\alpha+f^{(2)}_\alpha.
\ee
For the vacuum conformal block, the result simplifies to
\bea\label{osp12 F1}
F_1&=-(z(1-z))^{-2/5}\left[_2F_1\left(-\frac35,\frac65;\frac45;z\right)+~_2F_1\left(\frac25,\frac15;\frac45;z\right)-~_2F_1\left(\frac75,-\frac45;\frac45;z\right)\right]\\
&=-(z(1-z))^{-2/5}~_2F_1\left(-\frac35,-\frac45;\frac45;z\right)\ .
\eea
Similarly, for the non-vacuum conformal block, we have
and
\bea\label{osp12 F2}
F_2&=-(z(1-z))^{-2/5}z^{1/5}\frac{\Gamma(-\frac15)}{\Gamma(\frac15)}\sqrt{\frac{\Gamma(\frac85)\Gamma(-\frac15)}{\Gamma(\frac65)\Gamma(-\frac35)}}\\
&~~~~\times\left[_2F_1\left(-\frac25,\frac75;\frac65;z\right)+\frac13~_2F_1\left(\frac35,\frac25;\frac65;z\right)-\frac23~_2F_1\left(\frac85,-\frac35;\frac65;z\right)\right]\\
&=-(z(1-z))^{-2/5}z^{1/5}\frac23\frac{\Gamma(-\frac15)}{\Gamma(\frac15)}\sqrt{\frac{\Gamma(\frac85)\Gamma(-\frac15)}{\Gamma(\frac65)\Gamma(-\frac35)}}~_2F_1\left(-\frac25,-\frac35;\frac65;z\right),
\eea
where we have chosen $a_p=1$ for all $p$. We provide a term-by-term proof of these identities in Appendix \ref{app:hypergeometric}.

We are now ready to construct the scalar four-point function $G$. Requiring invariance under monodromy fixes the relative coefficients in \eqref{eq:4correlator} to $X_{22}=-1$. We obtain
\begin{align}
G&\equiv(-1)^{p(a_1)p(a_4)+p(b_1)p(b_4)}(g^{-1})^{a_1 a_3}(g^{-1})^{a_2 a_4}(g^{-1})^{b_1 b_3}(g^{-1})^{b_2 b_4}\mathbb{F}_{a_1 a_2 a_3 a_4,b_1 b_2 b_3 b_4}\\
&=|1-z|^{-\frac45}|z|^{-\frac25}\left(|z|^{-\frac25}\left|_2F_1\left(-\frac35,-\frac45;\frac45;z\right)\right|^2-\frac49\frac{\Gamma(-\frac15)^3\Gamma(\frac85)}{\Gamma(\frac15)^2\Gamma(\frac65)\Gamma(-\frac35)}\left|_2F_1\left(-\frac25,-\frac35;\frac65;z\right)\right|^2\right).\nonumber
\end{align}
Comparing this with the $S^2_{(1)}$ partition function \eqref{eq:kpartition}, we find 
\be
G(z,\overline{z})=|1-z|^{-4/5}\frac{\Gamma(\frac{8}{5})\Gamma(\frac{9}{5})\Gamma(\frac{4}{5})}{\Gamma(-\frac{3}{5})\Gamma(-\frac{4}{5})\Gamma(\frac{1}{5})}Z^{(1)}(z,\overline{z})\ ,
\ee
in agreement with our proposal.

As an independent check of our choices of the normalization $N^{(2)}$ and the phases $a_p$, we also compute the four-point function directly using the free-field realization of $\mathfrak{osp}(1|2)_1$ given in \cite{Ennes:1996wt}.
The details are presented in Appendix \ref{app:osp12freefield}.

\subsection{\texorpdfstring{$k=2$: $(G_2)_1$}{k=2: (G2)1}}
Next we consider the $(G_2)_1$ WZW model, whose non-trivial primary field $\phi$ is in the representation $\mathbf 7$ under $G_2$ with $h_{\phi}=\frac25$. The tensor product of $\mathbf 7$ is decomposed as
\begin{align}
\mathbf 7\otimes\mathbf7=\mathbf 1\oplus\mathbf 7\oplus\mathbf{14}\oplus\mathbf{27},\label{G2 77 decomposition}
\end{align}
which are labeled as
\be
R^{(0)}=\mathbf{7},~~~~R^{(1)}=\mathbf{27},~~~~R^{(2)}=\mathbf{14},~~~~R^{(3)}=\mathbf{1}.
\ee

Taking the limit $z_2\rightarrow0$, $z_3\rightarrow1$, $z_4\rightarrow\infty$, with $z_1=z$, the sub-block $f_\alpha^{(p)}$ corresponding to each tensor structure can be computed in terms of the hypergeometric functions
\begin{align}
\begin{split}
f_1^{(p)}=~&(z(1-z))^{-4/5} {}_{2}F_{1}\left( p-\frac65, \frac75-p , \frac35;z\right), \\
f_{2}^{(p)}=~&\mathcal{N}^{(p)}(z(1-z))^{-4/5}z
^{2/5} {}_{2}F_{1}\left( p-\frac45, \frac95-p, \frac75;z\right), \\
\mathcal{N}^{(p)}=~& a_p\frac{\Gamma\left( -\frac25 \right)}{\Gamma\left( \frac25 \right)}\sqrt{\frac{\Gamma\left( \frac{11}{5}-p\right)\Gamma\left( p-\frac25 \right)}{\Gamma\left( \frac75-p \right)\Gamma\left( p-\frac65 \right)}}. \label{G2 subblocks}
\end{split}
\end{align}
Here the coefficient $a_p$ is
\begin{align}
a_p=
\begin{cases}
+1 ~~~~&p<2\\
-1 ~~~~&p\geq2
\end{cases}\ .\label{cN phase}
\end{align}

As in the previous example, we determine the invariant tensors $D^{(p)}$ by first separating the symmetric and antisymmetric components under the exchange $a_1\leftrightarrow a_4$.
In the decomposition \eqref{G2 77 decomposition}, $\mathbf{1}$ and $\mathbf{27}$ belong to the symmetric part, while $\mathbf{7}$ and $\mathbf{14}$ belong to the antisymmetric part.
We therefore have
\bea
(D^{(0)}+D^{(2)})_{a_1 a_2 a_3 a_4}&=\frac12(\delta_{a_1 a_2}\delta_{a_3 a_4}-\delta_{a_1 a_3}\delta_{a_2 a_4}),\\
(D^{(1)}+D^{(3)})_{a_1 a_2 a_3 a_4}&=\frac12(\delta_{a_1 a_2}\delta_{a_3 a_4}+\delta_{a_1 a_3}\delta_{a_2 a_4}).
\eea
We now determine the tensors $D^{(0)}$ and $D^{(3)}$, which connects $(a_1,a_4)$ and $(a_2,a_3)$ through $\mathbf{7}$ and $\mathbf{1}$ respectively.
These tensors can be constructed from the invariant metric $\delta_{ab}$ and the totally antisymmetric invariant tensor $q_{abc}$ of $G_2$, which realize the maps 
$\mathbf{7}\otimes\mathbf{7}\rightarrow\mathbf{1}$ and $\mathbf{7}\otimes\mathbf{7}\rightarrow\mathbf{7}$, respectively. Explicitly,
\bea
    D^{(0)}_{a_1 a_2 a_3 a_4}&=N^{(0)}\sum_b q_{a_1 a_4 b}q_{b a_2 a_3},\\
    D^{(3)}_{a_1 a_2 a_3 a_4}&=N^{(3)}\delta_{a_1 a_4}\delta_{a_2 a_3}.\label{G2 normalization}
\eea
For the explicit computation, we use the octonion basis for $\mathbf7$ of $G_2$. Since this is an orthonormal basis, the rank-2 invariant tensor $\delta_{ab}$ is the Kronecker delta. The invariant tensor $q_{abc}$ of $G_2$ is an anti-symmetric tensor, whose nonzero components are $+1$ if $(a,b,c)$ is a cyclic permutation of
\be
(1,2,3),~(1,4,5),~(1,7,6),~(2,4,6),~(2,5,7),~(3,4,7),~(3,6,5),
\ee
and $-1$ for its anti-symmetrization.

The coefficients $N^{(0)}$ and $N^{(3)}$ are fixed by imposing the condition \eqref{traceD}. For $G_2$, the trace is defined
\be
\text{Tr}D^{(p)}\equiv\sum_{a,b} \tensor{(D^{(p)})}{^{a}_{ab}^{b}}~,
\ee
where the indices are raised and lowered with the Kronecker delta $\delta^{ab}$. It is straightforward to check that $\text{Tr}D^{(0)}+\text{Tr}D^{(1)}+\text{Tr}D^{(2)}+\text{Tr}D^{(3)}=49$, $\text{Tr}D^{(0)}+\text{Tr}D^{(2)}=21$ and $\text{Tr}D^{(1)}+\text{Tr}D^{(3)}=28$, in agreement with the dimensions of the antisymmetric and symmetric parts of ${\bf 7}\otimes {\bf 7}$, respectively. Then the normalization factors are:
\footnote{To check that this normalization is consistent, let us consider a coset construction $\CT=\frac{(G_2)_1}{(A_2)_1}$. The central charge of $\CT$ is $\frac{14}{5}-2=\frac45$. The branching rule for $\mathbf{7}$ of $G_2$ into irreps of $A_2$ is
\be
\mathbf{7}\rightarrow\mathbf{1}\oplus\mathbf{3}\oplus\bar{\mathbf{3}}.
\ee
In the octonion basis, we may choose an element $\phi_1$ among the primary fields $\phi_a$, transforming as a singlet under $A_2$ and corresponding to a field in $\CT$. Thus $\CT$ is a unitary CFT with $c=\frac45$ and contains a field with $h=\frac25 \mod 1$, which is the critical three-state Potts model. We expect that the conformal blocks of four identical fields $F_{\alpha,1111}(z)$ reproduce those of $\CT$. From \eqref{eq:subblockDecomposition},
\be
F_{\alpha,1111}(z)=\sum_{p=0}^{3}D^{(p)}_{aaaa}f_{\alpha}^{(p)}(z)=\frac67 f_{\alpha}^{(1)}(z)+\frac17 f_{\alpha}^{(3)}(z).
\ee
It can be checked, as a $z$-Laurent series expansion, that they coincide with the conformal blocks of the critical three-state Potts model, up to $\CO(z^{10})$, for identical fields $\phi_{2,1}$ of $h_{2,1}=\frac25$.}
\be
N^{(0)}=\frac16,~~~~N^{(3)}=\frac17.
\ee

Following the prescription of Section \ref{subsec:contraction}, we construct the scalar conformal blocks by contracting each tensor-valued conformal block with the invariant tensor
\be
C^{a_1a_2a_3a_4}=(D^{(3)})^{a_1a_2a_4a_3}=\frac17\delta^{a_1a_3}\delta^{a_2a_4}\ .
\ee
Since the exchange of the last two indices in $D^{(p)}_{aabb}$ introduces a minus sign for the antisymmetric representations, the coefficients of the sub-blocks are simply given by the signed dimensions of the corresponding representations, up to an overall normalization. We obtain
\be
F_\alpha=\frac17\sum_{a,b}F_{\alpha,abab}=\frac17\left(-7f_{\alpha}^{(0)}(z)+27f_{\alpha}^{(1)}(z)-14f_{\alpha}^{(2)}(z)+f_{\alpha}^{(3)}(z)\right)\ .
\ee
We checked, up to $\CO(z^{10})$, the $\alpha=1$ term simplifies
\begin{align}\label{G2 F1}
F_1&=(z(1-z))^{-4/5}\nonumber\\
&~~~\times\bigg(-~ _{2}F_{1}\Big(-\frac{6}{5},\frac{7}{5};\frac{3}{5};z\Big)+\frac{27}{7}~_{2}F_{1}\Big(-\frac{1}{5},\frac{2}{5};\frac{3}{5};z\Big)-2~_{2}F_{1}\Big(\frac{4}{5},-\frac{3}{5};\frac{3}{5};z\Big)+\frac17~_{2}F_{1}\Big(\frac{9}{5},-\frac{8}{5};\frac{3}{5};z\Big)\bigg)\nonumber\\
&=(z(1-z))^{-4/5}~_{2}F_{1}\left(-\frac{6}{5},-\frac{8}{5};\frac{3}{5};z\right),
\end{align}
and when $\alpha=2$,
\begin{align}\label{G2 F2}
    F_2&=(z(1-z))^{-4/5}z^{2/5}\frac{\Gamma(-\frac{2}{5})}{\Gamma(\frac{2}{5})}\sqrt{\frac{\Gamma(\frac{11}{5})\Gamma(-\frac{2}{5})}{\Gamma(\frac{7}{5})\Gamma(-\frac{6}{5})}}\nonumber\\
    &~~~\times\bigg(-~_{2}F_{1}\Big(-\frac{4}{5},\frac{9}{5};\frac{7}{5};z\Big)+\frac97~_{2}F_{1}\Big(\frac{1}{5},\frac{4}{5};\frac{7}{5};z\Big)+2\ _{2}F_{1}\Big(\frac{6}{5},-\frac{1}{5};\frac{7}{5};z\Big)-\frac27\ _{2}F_{1}\Big(\frac{11}{5},-\frac{6}{5};\frac{7}{5};z\Big)\bigg)\nonumber\\
    &=2(z(1-z))^{-4/5}z^{2/5}\frac{\Gamma(-\frac{2}{5})}{\Gamma(\frac{2}{5})}\sqrt{\frac{\Gamma(\frac{11}{5})\Gamma(-\frac{2}{5})}{\Gamma(\frac{7}{5})\Gamma(-\frac{6}{5})}}~ _{2}F_{1}\left(-\frac{4}{5},-\frac{6}{5};\frac{7}{5};z\right).
\end{align}

Finally, we construct a function $G$ as we have done in Section \ref{subsec:osp12}. For $(G_2)_1$, the relavent coefficient $X_{22}$ is 1, therefore
\begin{align}
G&\equiv\sum_{a_1,a_2,b_1,b_2}\mathbb{F}_{a_1 a_2 a_1 a_2,b_1 b_2 b_1 b_2}=|F_1|^2+|F_2|^2\\
&=|1-z|^{-\frac85}|z|^{-\frac45}\left(|z|^{-\frac45}\left|_2F_1\left(-\frac65,-\frac85;\frac35;z\right)\right|^2-4\frac{\Gamma(-\frac25)^3\Gamma(\frac{11}{5})}{\Gamma(\frac25)^2\Gamma(\frac75)\Gamma(-\frac65)}\left|_2F_1\left(-\frac45,-\frac65;\frac75;z\right)\right|^2\right).\nonumber
\end{align}
Comparing this expression with the $S^2_{(2)}$ partition function in \eqref{eq:kpartition}, we find
\be
G(z,\overline{z})=|1-z|^{-\frac85} \frac{\Gamma(\frac{11}{5})\Gamma(\frac{13}{5})\Gamma(\frac35)}{\Gamma(-\frac65)\Gamma(-\frac85)\Gamma(\frac25)} Z^{(2)}(z,\overline{z}),
\ee
again in agreement with our proposal.

\subsection{\texorpdfstring{$k=3$: $(F_4)_1$}{k=3: (F4)1}}
We proceed in the same way as in the $(G_2)_1$ case. The $(F_4)_1$ WZW model has one non-trivial primary $\phi$, in the representation $\mathbf{26}$ under $F_4$, with $h_\phi=\frac35$. The tensor product of two $\mathbf{26}$ decomposes as
\be
\mathbf {26}\otimes\mathbf{26}=\mathbf 1\oplus\mathbf{26}\oplus\mathbf{52}\oplus\mathbf{273}\oplus\mathbf{324}.\label{F4 2626 decomposition}
\ee
They are labeled as
\be
R^{(0)}=\mathbf{26},~~~~R^{(1)}=\mathbf{273},~~~~R^{(2)}=\mathbf{324},~~~~R^{(3)}=\mathbf{52},~~~~R^{(4)}=\mathbf{1}.
\ee
Among them, $\mathbf{1}$, $\mathbf{26}$ and $\mathbf{324}$ are in the symmetric part and $\mathbf{52}$ and $\mathbf{273}$ are in the anti-symmetric part. Thus the tensors $D^{(p)}$ should satisfy
\begin{align}
(D^{(0)}+D^{(2)}+D^{(4)})_{a_1 a_2 a_3 a_4}&=\frac12(\delta_{a_1 a_2}\delta_{a_3 a_4}+\delta_{a_1 a_3}\delta_{a_2 a_4}),\\
(D^{(1)}+D^{(3)})_{a_1 a_2 a_3 a_4}&=\frac12(\delta_{a_1 a_2}\delta_{a_3 a_4}-\delta_{a_1 a_3}\delta_{a_2 a_4}).
\end{align}
Therefore it suffices to determine the tensors $D^{(0)}$, $D^{(3)}$ and $D^{(4)}$, connecting $(a_1,a_4)$ and $(a_2,a_3)$ through $\mathbf{26}$, $\mathbf{52}$ and $\mathbf{1}$. They involve tensor from tensor product $\mathbf{26}\otimes\mathbf{26}$; $\delta_{a_1 a_2}$ projects onto singlet, $q_{a_1 a_2 a_3}$ projects onto $\mathbf{26}$ itself and $r_{a_1 a_2 \mu}$ projects onto $\mathbf{52}$. Here we denote $\mathbf{52}$ index as $\mu$. We construct a 26-dimensional representation of $F_4$ as $3\times3$ traceless Hermitian matrices of octonions. See \cite{Bernardoni:2007rf} for the details. Normalizing $q_{abc}$ and $r_{ab\mu}$ following \eqref{traceD},\footnote{We do a similar consistency check for the normalization of the tensors. The WZW model $(B_4)_1$ is embedded in $(F_4)_1$, thus consider a coset $\CT=\frac{(F_4)_1}{(B_4)_1}$. The central charge of $\CT$ is $\frac{26}{5}-\frac{9}{2}=\frac{7}{10}$. The branching rule for $\mathbf{26}$ of $F_4$ into irreps of $B_4$ is
\be
\mathbf{26}\rightarrow\mathbf{1}\oplus\mathbf{9}\oplus\mathbf{16}.
\ee
Let the singlet field under the subalgebra $B_4$ be $\phi_1$. We expect that $\CT$ is the tricritical Ising model and the conformal blocks of four identical fields $F_{\alpha,1111}$,
\be
F_{\alpha,1111}(z)=\frac{1}{14}f_{\alpha}^{(0)}(z)+\frac{81}{91}f_{\alpha}^{(2)}(z)+\frac{1}{26}f_{\alpha}^{(4)}(z),
\ee
reproduces that of $\CT$. The four-point function of $\phi_{1,3}$ of the tricritical Ising model is computed in \cite{Dotsenko:1984nm}.
It can be checked that, as $z$-Laurent series, they coincide up to an overall phase of $f_{2}$, which can be ignored when we compute the four-point function. We checked up to $\CO(z^{10})$.
Furthermore, the normalization of $D^{(3)}$ in \eqref{G2 normalization} and $D^{(4)}$ in \eqref{F4 normalization} are also consistent with the coset construction of \cite{Mukhi:2020sxt}; the conformal blocks of $(G_2)_1$ and $(F_4)_1$ are combined into a $(E_8)_1$ conformal block.}
\bea
D^{(0)}_{a_1 a_2 a_3 a_4}&=\sum_b q_{a_1 a_4 b}q_{a_2 a_3 b},\\
D^{(3)}_{a_1 a_2 a_3 a_4}&=\sum_\mu r_{a_1 a_4 \mu}r_{a_2 a_3 \mu},\\
D^{(4)}_{a_1 a_2 a_3 a_4}&=\frac{1}{26}\delta_{a_1 a_4}\delta_{a_2 a_3}.\label{F4 normalization}
\eea
The sub-block $f_{\alpha}^{(p)}$ is given as the hypergeometric functions
\bea
f_{1}^{(p)}&=(z(1-z))^{-6/5} {}_{2}F_{1}\left( p-\frac{9}{5}, \frac{8}{5}-p , \frac{2}{5};z\right), \\
f_{2}^{(p)}&=\cN^{(p)}(z(1-z))^{-6/5}z
^{3/5} {}_{2}F_{1}\left( p-\frac{6}{5}, \frac{11}{5}-p, \frac{8}{5};z\right), \\
\cN^{(p)}&=a_p\frac{\Gamma\left( -\frac{3}{5} \right)}{\Gamma\left( \frac{3}{5} \right)}\sqrt{\frac{\Gamma\left( \frac{14}{5}-p\right)\Gamma\left( p-\frac{3}{5} \right)}{\Gamma\left( \frac{8}{5}-p \right)\Gamma\left( p-\frac{9}{5} \right)}}. 
\eea
Here we fix the phase $a_p$ following \eqref{cN phase}.

Following the prescription of Section \eqref{subsec:contraction},
we contract each conformal block with the invariant tensor  $F_\alpha$ as before, by contracting with the invariant tensor $(D^{(4)})^{a_1 a_2 a_4 a_3}=\frac{1}{26}\delta^{a_1 a_3}\delta^{a_2 a_4}$. We obtain
\be
F_\alpha=\frac{1}{26}\sum_{a,b}F_{\alpha,abab}=\frac{1}{26}\left(26f_{\alpha}^{(0)}(z)-273f_{\alpha}^{(1)}(z)+324f_{\alpha}^{(2)}(z)-52f_{\alpha}^{(3)}(z)+f_{\alpha}^{(4)}(z)\right).
\ee
For the vacuum conformal block, the result simplifies to
\bea\label{F4 F1}
F_1&=(z(1-z))^{-6/5}\bigg(~_{2}F_1\Big(-\frac95,\frac85;\frac25;z\Big)-\frac{21}{2}~_{2}F_1\Big(-\frac45,\frac35;\frac25;z\Big)\\
&~~~+\frac{162}{13}~_{2}F_1\Big(\frac15,-\frac25;\frac25;z\Big)-2~_{2}F_1\Big(\frac65,-\frac75;\frac25;z\Big)+\frac{1}{26}~_{2}F_1\Big(\frac{11}{5},-\frac{12}{5};\frac25;z\Big)\bigg)\\
&=(z(1-z))^{-6/5}~_{2}F_{1}\left(-\frac{9}{5},-\frac{12}{5};\frac{2}{5};z\right).
\eea
For the non-vacuum block, we find
\begin{align}
F_2&=(z(1-z))^{-6/5}z^{3/5}\frac{\Gamma\left( -\frac{3}{5} \right)}{\Gamma\left( \frac{3}{5} \right)}\sqrt{\frac{\Gamma\left( \frac{14}{5}\right)\Gamma\left(-\frac{3}{5} \right)}{\Gamma\left( \frac{8}{5}\right)\Gamma\left(-\frac{9}{5} \right)}}\bigg(~_{2}F_1\Big(-\frac65,\frac{11}{5};\frac85;z\Big)-\frac72~_{2}F_1\Big(-\frac15,\frac65;\frac85;z\Big)\nonumber\\
&~~~-\frac{27}{13}~_{2}F_1\Big(\frac45,\frac15;\frac85;z\Big)+\frac{7}{3}~_{2}F_1\Big(\frac95,-\frac45;\frac85;z\Big)-\frac{7}{78}~_{2}F_1\Big(\frac{14}{5},-\frac{11}{5};\frac85;z\Big)\bigg)\nonumber\\
&=-\frac{7}{3}(z(1-z))^{-6/5}z^{3/5}\frac{\Gamma\left( -\frac{3}{5} \right)}{\Gamma\left( \frac{3}{5} \right)}\sqrt{\frac{\Gamma\left( \frac{14}{5}\right)\Gamma\left(-\frac{3}{5} \right)}{\Gamma\left( \frac{8}{5}\right)\Gamma\left(-\frac{9}{5} \right)}}~_{2}F_{1}\left(-\frac{9}{5},-\frac{6}{5};\frac{8}{5};z\right).\label{F4 F2}
\end{align}
These expressions are again consistent with the crossed-channel prescription \eqref{eq:prescription2}.

Finally, the scalar four-point function $G$ is
\begin{align}
G&\equiv\sum_{a_1,a_2,b_1,b_2}\mathbb{F}_{a_1 a_2 a_1 a_2,b_1 b_2 b_1 b_2}=|F_1|^2+|F_2|^2\\
&=|1-z|^{-\frac{12}{5}}|z|^{-\frac65}\left(|z|^{-\frac65}\left|_{2}F_{1}\left(-\frac{9}{5},-\frac{12}{5};\frac{2}{5};z\right)\right|^2-\frac{49}{9}\frac{\Gamma(-\frac35)^3\Gamma(\frac{14}{5})}{\Gamma(\frac35)^2\Gamma(\frac85)\Gamma(-\frac{9}{5})}\left|_{2}F_{1}\left(-\frac{9}{5},-\frac{6}{5};\frac{8}{5};z\right)\right|^2\right),\nonumber
\end{align}
with $X_{22}=1$. Comparing this expression with the $S^2_{(3)}$ partition function in \eqref{eq:kpartition}, we find
\be
G(z,\overline{z})=|1-z|^{-\frac{12}{5}} \frac{\Gamma(\frac{14}{5})\Gamma(\frac{17}{5})\Gamma(\frac25)}{\Gamma(-\frac{9}{5})\Gamma(-\frac{12}{5})\Gamma(\frac35)} Z^{(3)}\ ,
\ee
again in agreement with our proposal.

\subsection{\texorpdfstring{$k=4$: $(E_{7\frac12})_1$}{k=4: (E7.5)1}}\label{subsec:e75}

The intermediate Lie algebra $E_{7\frac12}$ is non-semisimple, with a 57-dimensional Heisenberg algebra as its radical. By a theorem of Dong and Mason \cite{dong2004rational}, the weight-one subspace of a strongly rational vertex algebra must be reductive. The radical of $E_{7\frac12}$ therefore obstructs the usual RCFT interpretation of $(E_{7\frac12})_1$. (See also \cite{Creutzig:2026ajk}) At genus one, however, the two characters associated with the intermediate vertex algebra span a modular invariant subspace, with effective central charge $c=38/5$ and conformal weight difference $h=4/5$. As observed in \cite{Kim:2024dxu}, the fourth power of the BPS monodromy operators produces the vacuum character of this vertex algebra. Applying the Verlinde formula restricted to this modular invariant subsector leads to negative fusion coefficients. 

Nevertheless, we observe that the prescription of the preceding examples continues to work at a formal level. In particular, applying the prescription \cite{Mukhi:2017ugw,Mukhi:2020sxt} to the subblocks obtained from the Wronskian method of Section \ref{subsec: wronskian} reproduces the $k=4$ sphere partition function, including the relative coefficients. Whether this identity admits an interpretation as a genuine four-point correlator of the full non-rational CFT remains an open question.

Following \cite{Mukhi:2017ugw,Mukhi:2020sxt}, we formally apply the Wronskian method of Section \ref{subsec: wronskian} with $h_A = h_B = \frac45$. Substituting these into \eqref{eq:WronskianGen}, we find that each conformal block of the four-point function consists of 6 sub-blocks,
\bea
f_{1}^{(p)}=~&(z(1-z))^{-8/5} {}_{2}F_{1}\left( p-\frac{12}{5}, \frac{9}{5}-p , \frac{1}{5};z\right), \\
f_{2}^{(p)}=~&\mathcal{N}^{(p)}(z(1-z))^{-8/5}z^{4/5} {}_{2}F_{1}\left( p-\frac{8}{5}, \frac{13}{5}-p, \frac{9}{5};z\right), \\
\mathcal{N}^{(p)}=~& a_p\frac{\Gamma\left( -\frac{4}{5} \right)}{\Gamma\left( \frac{4}{5} \right)}\sqrt{\frac{\Gamma\left( \frac{17}{5}-p\right)\Gamma\left( p-\frac{4}{5} \right)}{\Gamma\left( \frac{9}{5}-p \right)\Gamma\left( p-\frac{12}{5} \right)}},\label{E75 subblocks}
\eea
for $p=0,\ldots,5$. Here the phase $a_p$ is
\be
a_p=\begin{cases}
    -1& p=2,\\
    +1& \text{otherwise}.
\end{cases}
\ee

As discussed in Section \ref{subsec:contraction}, the minimal representation $\mathbf{57}$ of $E_{7\frac12}$ does not admit a non-degenerate invariant bilinear form. We therefore directly employ the crossed-channel prescription \eqref{eq:prescription2}, which only requires the sub-blocks associated with the singlet, $p=5$. This gives
\begin{align}
F_1(z)&=-z^{-8/5} (1-z)^{8/5}~_2F_1\left(\frac{13}{5},-\frac{16}{5};\frac15;\frac{z}{z-1}\right)~,\\
F_2(z)&=-\frac{\Gamma\left( -\frac{4}{5} \right)}{\Gamma\left( \frac{4}{5} \right)}\sqrt{\frac{\Gamma\left(-\frac{8}{5}\right)\Gamma\left(\frac{21}{5} \right)}{\Gamma\left( -\frac{16}{5}\right)\Gamma\left(\frac{13}{5} \right)}} z^{-4/5} (1-z)^{4/5}~_2F_1\left(\frac{17}{5},-\frac{12}{5};\frac95;\frac{z}{z-1}\right)~.\nonumber
\end{align}
We suppress overall phases associated with the transformation $z\rightarrow \frac{z}{z-1}$, since they cancel in the computation of $G(z,\overline{z})$.
From the hypergeometric function identity
\be
~_2F_1(a,b;c;z)=(1-z)^{-b}~_2F_1\left(c-a,b;c;\frac{z}{z-1}\right),
\ee
the holomorphic functions $F_1(z)$ and $F_2(z)$ are
\bea
F_1(z)&=-z^{-8/5}(1-z)^{-8/5}~_2F_1\left(-\frac{12}{5},-\frac{16}{5};\frac15;z\right)~,\\
F_2(z)&=-\frac{\Gamma\left( -\frac{4}{5} \right)}{\Gamma\left( \frac{4}{5} \right)}\sqrt{\frac{\Gamma\left(-\frac{8}{5}\right)\Gamma\left(\frac{21}{5} \right)}{\Gamma\left( -\frac{16}{5}\right)\Gamma\left(\frac{13}{5} \right)}} z^{-4/5}(1-z)^{-8/5}~_2F_1\left(-\frac{8}{5},-\frac{12}{5};\frac95;z\right)~.
\eea
Requiring invariance under monodromy fixes $X_{22}=-1$. Then,
\begin{align}
    G(z,\overline{z})&=|F_1|^2-|F_2|^2\nonumber\\
    &=|z|^{-16/5}|1-z|^{-16/5}\Bigg{(}\left|~_2F_1\left(-\frac{12}{5},-\frac{16}{5};\frac15;z\right)\right|^2\\
    &\qquad\qquad\qquad\qquad-\frac{\Gamma\left( -\frac{4}{5} \right)^2\Gamma\left(-\frac{8}{5}\right)\Gamma\left(\frac{21}{5} \right)}{\Gamma\left( \frac{4}{5} \right)^2\Gamma\left( -\frac{16}{5}\right)\Gamma\left(\frac{13}{5} \right)}|z|^{8/5}\left|~_2F_1\left(-\frac{8}{5},-\frac{12}{5};\frac95;z\right)\right|^2\Bigg{)}~,\nonumber
\end{align}
Remarkably, comparing this expression with $S^2_{(4)}$ partition function in $\eqref{eq:kpartition}$, we find
\be
G(z,\overline{z})=|1-z|^{-16/5}\frac{\Gamma(\frac{17}5)\Gamma(\frac{21}5)\Gamma(\frac{1}5)}{\Gamma(-\frac{12}5)\Gamma(-\frac{16}5)\Gamma(\frac{4}5)}Z^{(4)}(z,\overline{z}),
\ee
in agreement with our proposal.

Interestingly, the resulting scalar conformal blocks exhibit a close connection to the formal tensor-decomposition of the minimal representation of $E_{7\frac12}$ written in \cite{Lee:2023owa},
\be\label{eq:e75tensor}
\mathbf{57}\otimes\mathbf{57}=\mathbf{1}-\mathbf{57}+\mathbf{190}-\mathbf{1045}+\mathbf{1520}+\mathbf{2640}\ .
\ee
Although the negative coefficients do not allow an interpretation of the above as an ordinary direct sum decomposition, the six terms appearing in this expression are reminiscent of the six sub-blocks obtained from the Wronskian method. We label them as
\be
R^{(0)}=\mathbf{57},\quad R^{(1)}=\mathbf{1045},\quad
R^{(2)}=\mathbf{1520},\quad R^{(3)}=\mathbf{2640},\quad
R^{(4)}=\mathbf{190},\quad R^{(5)}=\mathbf{1}\ .
\ee
Interestingly, the scalar conformal block obtained from our prescription can be expressed as
\be\label{eq:e75linearcombination}
F_\alpha(z)=\frac{1}{57}\Big(57f_\alpha^{(0)}(z)-1045f_\alpha^{(1)}(z)-1520f_\alpha^{(2)}(z)+2640f_\alpha^{(3)}(z)-190f_\alpha^{(4)}(z)+f_\alpha^{(5)}(z)\Big)\ ,
\ee
up to an overall phase.\footnote{
We have also found a candidate realization of the generalized tensor structures anticipated in \cite{Mukhi:2020sxt}.
Using the embedding $E_7\subset E_{7\frac12}$, under which $\mathbf{57}=\mathbf{56}\oplus\mathbf{1}$, we construct the six tensors $D^{(p)}$ as linear combinations of four independent $E_7$-invariant tensors,
\be
A=\omega_{a_1a_2}\omega_{a_3a_4}~,\qquad
B=\omega_{a_1a_3}\omega_{a_2a_4}~,\qquad
C=\omega_{a_1a_4}\omega_{a_2a_3}~,\qquad
Q=r_{a_1a_4\mu}r_{a_2a_3}{}^\mu~,
\ee
where $\omega$ is the invariant symplectic form on $\mathbf{56}$ and $Q$ is the projector onto the adjoint $\mathbf{133}$ in the $(14)(23)$ channel, normalized by $\mathrm{Tr}\,Q=133$.
We extend these tensors to $\mathbf{57}$ by setting all components carrying at least one index along the singlet direction to zero.
A choice of tensor structures compatible with the exchange properties of the conformal blocks and the normalization $\sum_p D^{(p)}=A$ is
\be
\begin{alignedat}{2}
D^{(0)}&=-\frac{1}{638}(A+B)-\frac{120}{319}Q~,
&\qquad D^{(1)}&=-\frac{1}{87}C-\frac{19}{58}(A-B)~,\\
D^{(2)}&=\frac{160}{319}(A+B-2Q)~,
&\qquad D^{(3)}&=\frac{16}{551}C+\frac{24}{29}(A-B)~,\\
D^{(4)}&=\frac{40}{29}Q~,
&\qquad D^{(5)}&=-\frac{1}{57}C~.
\end{alignedat}
\ee
Introducing a modified bilinear form on the space of invariant tensors,
\be
(D,D')=\frac{29}{28}(D,D')_{E_7}
+\frac{1}{1008}(D_{\rm anti},D'_{\rm anti})_{E_7}~,
\ee
where $(\cdot,\cdot)_{E_7}$ denotes the standard contraction using $\omega^{-1}$ and $D_{\rm anti}$ is the totally antisymmetric part of $D$, we find that $(D^{(p)},D^{(5)})=\delta_{p5}$.
Furthermore, $(P_{34}D^{(5)},D^{(p)})$ precisely reproduces the coefficients in \eqref{eq:e75linearcombination}.
The representation-theoretic origin of this modified pairing remains to be understood.
}

\section{Four-point correlators from \texorpdfstring{$(A_{1},A_{4})$}{(A1,A4)} Argyres-Douglas theory}\label{sec:a1a4}
In \cite{Kim:2024dxu}, authors suggest that the VOA corresponding to $(A_{1},A_{4})$ Argyres-Douglas theory, for $k=1$ and $k=2$, are the affine vertex algebra $\mathfrak{osp}(1|4)_{1}$ and the intermediate vertex algebra $(X_{1})_{1}$, respectively. For $k>2$, the $k$-th powers of the monodromy operator are divergent, and the IR formula does not directly give a prediction for the corresponding vertex algebras.
Hecne, we focus on $\mathfrak{osp}(1|4)_{1}$ and $(X_1)_1$ correlators.

\subsection{$k=1$: $\mathfrak{osp}(1|4)_1$}

The $\mathfrak{osp}(1|4)$ superalgebra has dimension $10|4$.
The even part is  $\mathrm{sp}(4)$ and the odd part is generated by its defining representation $\mathbf{4}$.
In an orthogonal basis $\{\delta_{1},\delta_{2}\}$, its root system is
\begin{equation}
\begin{split}
    \text{even roots:}&\quad \pm 2\delta_{i},\pm\delta_{1}\pm\delta_{2}\\
    \text{odd roots:}&\quad \pm \delta_{i}
\end{split}
\end{equation} 
with $(\delta_{i},\delta_{j})=\frac{1}{2}\delta_{ij}$.
Simple roots are
\begin{equation}
    \alpha_{1}=\delta_{1}-\delta_{2}\;(\text{even}),\quad \alpha_{2}=\delta_{2}\;(\text{odd}).
\end{equation}
with highest root $\theta=2\delta_{1}$ and Weyl vector $\rho=\frac{3}{2}\delta_{1}+\frac{1}{2}\delta_{2}$. The Cartan matrix is
\begin{equation}
    A_{ij}=
    \begin{pmatrix}
        2&-1\\-2&2
    \end{pmatrix}.
\end{equation} 

At level $k=1$, we have
\begin{equation}
    c=\frac{k~\mathrm{sdim}\mathfrak{g}}{k+h^{\vee}}=\frac{6}{1+\frac{5}{2}}=\frac{12}{7},\qquad h(\Lambda)=\frac{1}{2}\frac{(\Lambda,\Lambda+2\rho)}{k+h^{\vee}}.
\end{equation} 
The integrability condition leaves three modules, and we will denote them by their dimensions.
\begin{center}
\begin{tabular}{cccccc}
\hline
$\Lambda$ & Dynkin labels & $h$ & $\mathrm{dim}$ & $\mathrm{sdim}$ & $\mathfrak{sp}(4)$\\
\hline
$0$ & $(0,0)$ & $0$ & $\mathbf1$& $1$& $\mathbf{1}$\\
$\delta_1$ & $(1,0)$ & $2/7 $ & $\mathbf5$ & $3$& $\mathbf{4}\oplus \mathbf{1}$\\
$\delta_1+\delta_2$ & $(0,2)$ & $3/7$ & $\mathbf{10}$ & $2$& $(\mathbf{5}\oplus \mathbf{1})\oplus \mathbf{4}$\\
\hline
\end{tabular}
\end{center}
The module of our interest is the $\mathbf{5}$\footnote{Here, $\mathbf{5}\cong\Pi\mathbb{C} ^{1|4}$ is the parity-reversed defining module. Conformal weights and fusion multiplicities, with parity labels suppressed, are unchanged. With the induced parity shifts and graded signs consistently included, the conformal block equations for all insertion patterns considered below are equivalent to those in the canonical grading.} where the weights of its components are $\{\delta_{1},\delta_{2},0,-\delta_{2},-\delta_{1}\}$.
It decomposes into $\mathbf{4}$ and $\mathbf{1}$ in terms of $\mathfrak{sp}(4)$ with Grassmann parity even and odd, respectively.

Using the finite decompositions
\begin{align}
    \mathbf{5}\otimes \mathbf{5}=&\mathbf{1}\oplus \mathbf{10}\oplus \mathbf{14},\\
    \mathbf{5}\otimes \mathbf{10}=&\mathbf{10}\oplus \mathbf{35}\oplus \mathbf{5},\\
    \mathbf{10}\otimes \mathbf{10}=&\mathbf{1}\oplus \mathbf{5}\oplus \mathbf{10}\oplus \mathbf{14}\oplus \mathbf{35}\oplus \mathbf{35'}
\end{align} 
and the level-one fusion rules
\begin{equation}
    \phi_\mathbf{5}\times \phi_\mathbf{5}=I+ \phi_\mathbf{10},\qquad
    \phi_\mathbf{5}\times \phi_\mathbf{10}=\phi_\mathbf{5}+ \phi_\mathbf{10},\qquad
    \phi_\mathbf{10}\times \phi_\mathbf{10}=I+ \phi_\mathbf{5}+ \phi_\mathbf{10}\ ,
\end{equation}
we can count the number of blocks (and hence the form of hypergeometric functions) and the intermediate affine families in our choice of the channel $(14)\rightarrow (23)$:
\begin{center}
\begin{tabular}{ccc}
\hline
    External legs & Affine families ($\alpha$) & Block counts\\
\hline
    $\mathbf{5},\mathbf{5},\mathbf{5},\mathbf{5}$ & $\mathbf{1},\mathbf{10}$ & two ${}_{2}F_{1}$ \\
     $ \mathbf{10},\mathbf{5},\mathbf{5},\mathbf{5}$ & $\mathbf{10}$ & one ${}_{1}F_{0}$ \\
    $ \mathbf{10},\mathbf{10},\mathbf{5},\mathbf{5}$ & $\mathbf{5},\mathbf{10}$ & two ${}_{2}F_{1}$ \\
    $\mathbf{10},\mathbf{10},\mathbf{10},\mathbf{5}$ & $\mathbf{5},\mathbf{10}$ & two ${}_{2}F_{1}$ \\
    $ \mathbf{10},\mathbf{10},\mathbf{10},\mathbf{10}$ & $\mathbf{1},\mathbf{5},\mathbf{10}$ & three ${}_{3}F_{2}$\\ 
\hline
\end{tabular}
\end{center}
For mixed external representations, the selected sub-block need not admit an interpretation as a singlet of the horizontal subalgebra. In these cases, we regard the prescription as a formal generalization of the crossed-channel singlet projection, whose validity can be tested against the corresponding supersymmetric partition functions. 

\paragraph{$(\mathbf{5},\mathbf{5},\mathbf{5},\mathbf{5})$ correlator}
The tensor prodcut of two $\mathbf{5}$ representations decomposes as
\begin{equation}\label{eq:5x5rep}
    \mathbf{5}\otimes\mathbf{5} =\mathbf{1}\oplus \mathbf{10}\oplus \mathbf{14}.
\end{equation} 
The level-one fusion rule allows two intermediate affine conformal families, $I$ and $\phi_{\mathbf{10}}$.
We label the finite representations in $(14)(23)$ pairing by
\begin{equation}
    R^{(0)}=\mathbf{10},\quad R^{(1)}=\mathbf{14},\quad R^{(2)}=\mathbf{1}.
\end{equation} 
Plugging in $h_{A}=2/7$, $h_{B}=3/7$, and $N=2$ into \eqref{eq:WronskianGen} we get
\begin{equation}
\begin{split}
    f_{1}^{(p)}=&(z(1-z))^{-\frac{4}{7}}{}_{2}F_{1}\left(p-\frac{5}{7},\frac{6}{7}-p;\frac{4}{7};z\right),\\
    f_{2}^{(p)}=& \mathcal{N}^{(p)}(z(1-z))^{-\frac{4}{7}}z^{\frac{3}{7}}{}_{2}F_{1}\left(p-\frac{2}{7},\frac{9}{7}-p;\frac{10}{7};z\right),\\
    \mathcal{N}^{(p)}=&a_{p}\frac{\Gamma(\frac{4}{7})}{\Gamma(\frac{10}{7})}\sqrt{\frac{\Gamma(\frac{12}{7}-p)\Gamma(p+\frac{1}{7})}{\Gamma(\frac{6}{7}-p)\Gamma(p-\frac{5}{7})}} ~,
\end{split}
\end{equation} 
and we choose
\be
a_{p}=\begin{cases}
        +1 & p=0\\
        -1 & p=1,2
    \end{cases}~.
\ee

The rank-2 invariant tensor for the defining representation $\mathbf{5}$, in the basis of $\{\delta_{1},\delta_{2},0,-\delta_{2},-\delta_{1}\}$ and parities $(0,0,1,0,0)$, is
\begin{equation}
    g=
    \begin{pmatrix}
        0&0&0&0&1\\
        0&0&0&-1&0\\
        0&0&1&0&0\\
        0&1&0&0&0\\
        -1&0&0&0&0
    \end{pmatrix}.
\end{equation} 
In the decomposition \eqref{eq:5x5rep}, $\mathbf{1}$ and $\mathbf{10}$ are in the anti-symmetric sector while the $\mathbf{14}$ is symmetric.
Therefore, the tensors $D^{(0)}+D^{(2)}$ and $D^{(1)}$ should be proportional to anti-symmetric and symmetric rank-4 invariant tensors $g_{a_{1}a_{2}}g_{a_{3}a_{4}}\pm(-1)^{p(a_{1})p(a_{4})}g_{a_{1}a_{3}}g_{a_{2}a_{4}}$, respectively.
We fix the normalization of $D^{(2)}$ by \eqref{traceD} and get
\begin{equation}
\begin{split}
    D^{(0)}=&\frac{1}{2}(g_{a_{1}a_{2}}g_{a_{3}a_{4}}-(-1)^{p(a_{1})p(a_{4})}g_{a_{1}a_{3}}g_{a_{2}a_{4}})+\frac{1}{3}g_{a_{1}a_{4}}g_{a_{2}a_{3}},\\
    D^{(1)}=&\frac{1}{2}(g_{a_{1}a_{2}}g_{a_{3}a_{4}}+(-1)^{p(a_{1})p(a_{4})}g_{a_{1}a_{3}}g_{a_{2}a_{4}}),\\
    D^{(2)}=&-\frac{1}{3}g_{a_{1}a_{4}}g_{a_{2}a_{3}}
\end{split}
\end{equation} 

We obtain a single holomorphic function $F_{\alpha}$ from the conformal block for each channel by contracting it with an invariant tensor $(-1)^{p(a_{1})p(a_{4})}D^{(2)}=-\frac{1}{3}(-1)^{p(a_{1})p(a_{4})}(g^{-1})^{a_{1}a_{3}}(g^{-1})^{a_{2}a_{4}}$
\begin{equation}
    F_{\alpha}=\frac23f_{\alpha}^{(0)}-2f_{\alpha}^{(1)}+\frac13f_{\alpha}^{(2)}.
\end{equation} 
We checked, up to $\mathcal{O}(z^{10})$, that
\begin{equation}
\begin{split}
    F_{1}=&-z^{-\frac{4}{7}}(1-z)^{-\frac{4}{7}}{}_{2}F_{1}\left( -\frac{5}{7},-\frac{8}{7};\frac{4}{7};z \right),\\
    F_{2}=&\frac{4}{5}\frac{\Gamma(\frac{4}{7})}{\Gamma(\frac{10}{7})}\sqrt{\frac{\Gamma(\frac{12}{7})\Gamma(\frac{1}{7})}{\Gamma(\frac{6}{7})\Gamma(-\frac{5}{7})}}z^{-\frac{1}{7}}(1-z)^{-\frac{4}{7}}{}_{2}F_{1}\left( -\frac{2}{7},-\frac{5}{7};\frac{10}{7};z \right) .
\end{split}
\end{equation} 

Assembling the holomorphic and anti-holomorphic blocks with $X_{22}=+1$, fixed by the single-valuedness, we construct the non-chiral conformal block $G$.
\begin{equation}
\begin{split}
    G_{\mathbf{5555}}(z,\overline{z})=|z|^{-\frac{8}{7}}|1-z|^{-\frac{8}{7}}
    \Bigg[&\left|{}_{2}F_{1}\left( -\frac{5}{7},-\frac{8}{7};\frac{4}{7};z \right)\right|^{2}\\
    &-\frac{16}{25}\frac{\Gamma(\frac{4}{7})^2\Gamma(\frac{12}{7})\Gamma(\frac{1}{7})}{\Gamma(\frac{10}{7})^2\Gamma(\frac{6}{7})\Gamma(-\frac{5}{7})}|z|^{\frac{6}{7}}\left| {}_{2}F_{1}\left( -\frac{2}{7},-\frac{5}{7};\frac{10}{7};z \right) \right|^2\Bigg].
\end{split}
\end{equation} 
It is reproduced by \eqref{eq:2222kpartition},
\be
G_{\mathbf{5555}}(z,\overline{z})=|1-z|^{-\frac87}\frac{\Gamma(\frac47)\Gamma(\frac{12}7)\Gamma(\frac{15}7)}{\Gamma(\frac37)\Gamma(-\frac57)\Gamma(-\frac87)}Z^{(1)}(z,\overline{z}).
\ee

\paragraph{$(\mathbf{10},\mathbf{5},\mathbf{5},\mathbf{5})$ correlator}
The only common sector in  $\mathbf{10}\otimes \mathbf{5}$ and $\mathbf{5}\otimes \mathbf{5}$ is $R^{(0)}=\mathbf{10}$,
and the invariant space is one-dimensional.
The invariant tensor is obtained by projecting two indices of the super Pfaffian tensor $\epsilon$ with $E$
\begin{equation}
    D^{(0)}_{Abcd}=-\frac{1}{2}\sum _{e,f}E\indices{_{A}^{ef}}\epsilon _{efbcd}.
\end{equation} 
See Appendix~\ref{app:10555} for the detailed construction of the invariant tensor in this case.

All three affine channels contain only $\mathbf{10}$, the conformal block satisfies the following first-order differential equation
\begin{equation}
    \frac{df_{1}^{(0)}}{dz}-\frac{1}{7}\left( -\frac{2}{z}-\frac{2}{z-1} \right)f_{1}^{(0)}=0.
\end{equation} 
Imposing the condition of the positive real powers for $0<z<1$ and a unit leading coefficient at zero gives the solution
\begin{equation}
    f_{1}^{(0)}(z)=(z(1-z))^{-\frac{2}{7}}.
\end{equation} 

Combining holomorphic and anti-holomorphic blocks, and normalizing the overall constant from the contraction to $1$, we construct the non-chiral conformal block  $G$.
 \begin{equation}
    G_{\mathbf{10}\,\mathbf{5}\,\mathbf{5}\,\mathbf{5}}(z,\overline{z})=|z(1-z)|^{-\frac{4}{7}}.
\end{equation} 
It is fully factorized into holomorphic and anti-holomorphic parts, as $\la\phi_{(3,1)}\phi_{(2,1)}\phi_{(2,1)}\phi_{(2,1)}\ra$.

\paragraph{$(\mathbf{10},\mathbf{10},\mathbf{5},\mathbf{5})$ correlator}
In tensor product of $\mathbf{10}$ and $\mathbf{5}$ representations decomposes as
 \begin{equation}
    \mathbf{10}\otimes \mathbf{5}=\mathbf{10}\oplus \mathbf{35}\oplus \mathbf{5}.
\end{equation} 
The level-one fusion rule allows two intermediate affine conformal families, $\phi_{\mathbf{5}}$ and $\phi_{\mathbf{10}}$.
We label the finite representations in $(14)(23)$ pairing by
\begin{equation}
    R^{(0)}=\mathbf{10},\quad R^{(1)}=\mathbf{35},\quad R^{(2)}=\mathbf{5}.
\end{equation}
The invariant tensors are linear combination of the tensors $I_{j}$ built out of three metrics $g$
\begin{equation}
    D^{(0)}=\frac{1}{3}I_{1}-\frac{2}{3}I_{2}+\frac{4}{3}I_{3},\quad
    D^{(1)}=\frac{2}{3}I_{1}+\frac{2}{3}I_{2}+\frac{1}{6}I_{3},\quad
    D^{(2)}=-\frac{3}{2}I_{3}.
\end{equation} 
See Appendix~\ref{app:101055} for the detailed construction of the invariant tensor, and the explicit form of $I_{j}$ is given in \eqref{eq:I101055}.

For mixed insertions, the external conformal weights and the intermediate affine families depend on the OPE channel.
We therefore use the Wronskian equation from the local exponents of conformal blocks at $z=0,1,\infty$, rather than using the identical-field specialization in \eqref{eq:WronskianGen}.
For example, in this case
\begin{center}
\begin{tabular}{ccc}\hline
    Limit & Affine families & Exponents\\\hline
    $z\rightarrow 0$ & $\mathbf{1},\mathbf{10}$ & $-6 /7,-3 /7$\\
    $z\rightarrow 1$ & $\mathbf{5},\mathbf{10}$ & $-3 /7,-2/7$ \\
    $z\rightarrow \infty $ & $\mathbf{5},\mathbf{10}$ & $3/7+p_1,4 /7+p_2$\\\hline
\end{tabular} 
\end{center}
We introduce the general notation
\begin{equation}
    (\delta,\delta')\text{ at }0,\quad
    (\beta,\beta')\text{ at }1,\quad
    (\gamma+p_1,\gamma'+p_2)\text{ at }\infty.
\end{equation} 
For the second-order differential equations, with three regular singularities, the Wronskian is of the form
\begin{equation}
    W^{(p)}(z)\propto z^{\delta+\delta'-1}(1-z)^{\beta+\beta'-1}~,
\end{equation}
and the behavior of the Wronskian at infinity fixes $p_1+p_2=N$, where
\be
N\equiv1-\delta-\delta'-\beta-\beta'-\gamma-\gamma'~.
\ee
So, we reorder the singular data into
\begin{equation}
    a=\delta+\beta+\gamma',\quad b=\delta+\beta+\gamma+2,\quad c=1+\delta-\delta',
\end{equation} 
and the sub-blocks are computed in terms of the hypergeometric functions, 
\begin{equation}\label{eq:WronskianMixed}
\begin{split}
    f_{1}^{(p)}&=z^{\delta}(1-z)^{\beta}{}_{2}F_{1}(a+p,b-p;c;z),\\
    f_{2}^{(p)}&=\mathcal{N}^{(p)}z^{\delta'}(1-z)^{\beta}{}_{2}F_{1}(a-c+1+p,b-c+1-p;2-c;z),\\
    \mathcal{N}^{(p)}&=a_{p}\frac{\Gamma(c)}{\Gamma(2-c)}\sqrt{\frac{\Gamma(1-a-p)\Gamma(1-b+p)\Gamma(1+a-c+p)\Gamma(1+b-c-p)}{\Gamma(c-a-p)\Gamma(c-b+p)\Gamma(a+p)\Gamma(b-p)}}\ ,
\end{split}
\end{equation} 
where the first sub-block is normalized to have a unit leading coefficient.

In this case, $N=2$ and the parameters are
\begin{equation}
    (\delta,\delta')=\left(-\frac{6}{7},-\frac{3}{7}\right),\quad
    (\beta,\beta')=\left(-\frac{3}{7},-\frac{2}{7}\right),\quad
    (a,b,c)=\left(-\frac{5}{7},\frac{8}{7},\frac{4}{7}\right),
\end{equation} 
and the sub-blocks are
\begin{equation}
\begin{split}
    f_{1}^{(p)}=&z^{-\frac{6}{7}}(1-z)^{-\frac{3}{7}}{}_{2}F_{1}\left( -\frac{5}{7}+p,\frac{8}{7}-p;\frac{4}{7};z \right),\\
    f_{2}^{(p)}=&\mathcal{N}^{(p)}z^{-\frac{3}{7}}(1-z)^{-\frac{3}{7}}{}_{2}F_{1}\left( -\frac{2}{7}+p,\frac{11}{7}-p;\frac{10}{7};z \right),\\
    \mathcal{N}^{(p)}=&a_p\frac{\Gamma(\frac{4}{7})}{\Gamma(\frac{10}{7})}\sqrt{\frac{\Gamma(\frac{12}{7}-p)\Gamma(-\frac{1}{7}+p)\Gamma(-\frac{2}{7}+p)\Gamma(\frac{11}{7}-p)}{\Gamma(\frac{9}{7}-p)\Gamma(-\frac{4}{7}+p)\Gamma(-\frac{5}{7}+p)\Gamma(\frac{8}{7}-p)}}~,
\end{split}
\end{equation} 
where $a_p=1$ for all $p$.

We contract with $D^{(2)}$ with raised indices, and the third and fourth indices are exchanged to obtain a single holomorphic function,
\begin{equation}
    F_{\alpha}=-3f_{\alpha}^{(0)}-\frac{15}{4}f_{\alpha}^{(1)}+\frac{15}{4}f_{\alpha}^{(2)}.
\end{equation} 
We put together the holomorphic and anti-holomorphic parts to get
\begin{align}
    G_{\mathbf{10\,10\,5\,5}}(z,\overline{z})=
    |z|^{-\frac{6}{7}}|1-z|^{-\frac{6}{7}}
    \bigg[&9|z|^{-\frac{6}{7}}\left|{}_{2}F_{1}\left( -\frac{5}{7},-\frac{6}{7};\frac{4}{7};z \right)\right|^2\\
    &-9\frac{\Gamma(\frac{4}{7})^2\Gamma(\frac{12}{7})\Gamma(\frac{6}{7})\Gamma(-\frac{2}{7})\Gamma(\frac{11}{7})}{\Gamma(\frac{10}{7})^2\Gamma(\frac{9}{7})\Gamma(\frac{3}{7})\Gamma(-\frac{5}{7})\Gamma(\frac{8}{7})}\left|{}_{2}F_{1}\left( -\frac{2}{7},-\frac{3}{7};\frac{10}{7};z \right)\right|^2\bigg],\nonumber
\end{align}
where $X_{22}=-1$. It is reproduced by \eqref{eq:3322kpartition},
\be
G_{\mathbf{10\,10\,5\,5}}(z,\overline{z})=9|z|^{-\frac47}|1-z|^{-\frac67}\frac{\Gamma(\frac47)\Gamma(\frac{12}7)\Gamma(\frac{13}7)}{\Gamma(\frac37)\Gamma(-\frac57)\Gamma(-\frac67)}Z^{(1)}(z,\overline{z}).
\ee

\paragraph{$(\mathbf{10},\mathbf{10},\mathbf{10},\mathbf{5})$ correlator}
The common finite summands of $\mathbf{5}\otimes \mathbf{10}$ and $\mathbf{10}\otimes \mathbf{10}$ are again
\begin{equation}
    R^{(0)}=\mathbf{10},\quad R^{(1)}=\mathbf{35},\quad R^{(2)}=\mathbf{5}.
\end{equation} 
The invariant tensors are linear combination of the tensors $I_{j}$ built out of $g\varepsilon$
\begin{equation}
    D^{(0)}=\frac{1}{8}\left( I_{1}+I_{2}+\frac{5}{2}I_{3} \right),\quad
    D^{(1)}=\frac{1}{4}(I_{1}-I_{2}),\quad
    D^{(2)}=-\frac{3}{8}I_{3}.
\end{equation} 
See Appendix~\ref{app:1010105} for the detailed construction of the invariant tensor, and the explicit form of $I_{j}$ is given in \eqref{eq:I1010105}

The local exponents of the conformal blocks at $z=0,1,\infty$ are
\begin{center}
\begin{tabular}{ccccc}\hline
    Limits & Affine families & Exponents \\\hline
    $z\rightarrow 0$ & $\mathbf{5},\mathbf{10}$ & $-4 /7, -3/7$ \\
    $z\rightarrow 1$ & $\mathbf{5},\mathbf{10}$ & $-4 /7, -3/7$\\
    $z\rightarrow \infty $ & $\mathbf{5},\mathbf{10}$ & $3/7+p_1,4/7+p_2$\\\hline
\end{tabular}
\end{center}
In this case, $N=2$ and the sub-blocks are computed by substituting the parameters
\begin{equation}
    (\delta,\delta')=\left( -\frac{4}{7},-\frac{3}{7} \right),\quad
    (\beta,\beta')=\left( -\frac{4}{7},-\frac{3}{7} \right),\quad
    (a,b,c)=\left( -\frac{4}{7},\frac{9}{7},\frac{6}{7} \right)
\end{equation} 
to \eqref{eq:WronskianMixed} as
\begin{equation}
\begin{split}
    f_{1}^{(p)}&=z^{-\frac{4}{7}}(1-z)^{-\frac{4}{7}}{}_{2}F_{1}\left( -\frac{4}{7}+p,\frac{9}{7}-p;\frac{6}{7};z \right),\\
    f_{2}^{(p)}&=\mathcal{N}^{(p)}z^{-\frac{3}{7}}(1-z)^{-\frac{4}{7}}{}_{2}F_{1}\left( -\frac{3}{7}+p,\frac{10}{7}-p;\frac{8}{7};z \right),\\
    \mathcal{N}^{(p)}&=a_p\frac{\Gamma(\frac{6}{7})}{\Gamma(\frac{8}{7})}\sqrt{\frac{\Gamma(\frac{11}{7}-p)\Gamma(-\frac{2}{7}+p)}{\Gamma(-\frac{4}{7}+p)\Gamma(\frac{9}{7}-p)}} ,
\end{split}
\end{equation} 
where $a_p=1$ for all $p$.

We contract the conformal blocks with $D^{(2)}$ with raised indices, and the first and the second indices are exchanged to obtain a single holomorphic function
\begin{equation}
    F_{\alpha}=\frac{15}{4}f_{\alpha}^{(0)}+\frac{15}{8}f_{\alpha}^{(1)}-\frac{27}{8}f_{\alpha}^{(2)}.
\end{equation} 
We put together the holomorphic and anti-holomorphic parts to get
\begin{equation}
\begin{split}
    G_{\mathbf{10\,10\,10\,5}}(z,\overline{z})=|z|^{-\frac{6}{7}}|1-z|^{-\frac{8}{7}}
    \bigg[&\frac{81}{16}|z|^{-\frac{2}{7}}\left|{}_{2}F_{1}\left( -\frac{4}{7},-\frac{5}{7};\frac{6}{7};z \right)\right|^2\\
    &-\frac{225}{64}\frac{\Gamma(\frac{6}{7})^2\Gamma(\frac{11}{7})\Gamma(-\frac{2}{7})}{\Gamma(\frac{8}{7})^2\Gamma(-\frac{4}{7})\Gamma(\frac{9}{7})}\left| {}_{2}F_{1}\left( -\frac{3}{7},-\frac{4}{7};\frac{8}{7};z \right) \right|^2\bigg],
\end{split}
\end{equation} 
where $X_{22}=-1$. It is reproduced by \eqref{eq:3332kpartition},
\be
G_{\mathbf{10\,10\,10\,5}}(z,\overline{z})=\frac{81}{16}|z|^{-\frac47}|1-z|^{-\frac87}\frac{\Gamma(\frac{6}7)\Gamma(\frac{11}7)\Gamma(\frac{12}7)}{\Gamma(\frac17)\Gamma(-\frac47)\Gamma(-\frac57)}Z^{(1)}(z,\overline{z}).
\ee

\paragraph{$(\mathbf{10},\mathbf{10},\mathbf{10},\mathbf{10})$ correlator}
\begin{equation}
    \mathbf{10}\otimes \mathbf{10}=\mathbf{1}\oplus \mathbf{5}\oplus\mathbf{10}\oplus\mathbf{14}\oplus\mathbf{35}\oplus\mathbf{35'}
\end{equation} 
The level-one fusion rule allows three intermediate affine conformal families $(I,\phi_{\mathbf{5}},\phi_{\mathbf{10}})$ and we use this order for $\alpha=1,2,3$.
We label the representation in $(14)(23)$ pairing by
\begin{equation}
    (R^{(0)},R^{(1)},R^{(2)},R^{(3)},R^{(4)},R^{(5)})=(\mathbf{1},\mathbf{5},\mathbf{10},\mathbf{14},\mathbf{35},\mathbf{35'}).
\end{equation} 
The invariant tensors are linear combination of the tensors $I_{j}$ built out of four metrics $g$
\begin{equation}\label{eq:10D}
    (D^{(0)},\cdots ,D^{(5)})=
    (I_{1},\cdots ,I_{6})
    \left(
    \begin{array}{cccccc}
        0 & \frac{1}{6} & 0&0&\frac{1}{2}&\frac{1}{3}\\
        0& -\frac{2}{3} & 0& 0& 0& \frac{2}{3}\\
        0&-\frac{4}{3}&\frac{6}{5}&-2& 2 &\frac{2}{15}\\
        0&\frac{1}{6}& 0& 0&-\frac{1}{2}&\frac{1}{3}\\
        0&\frac{4}{3}&-\frac{6}{5}&-2&2&-\frac{2}{15}\\
        \frac{1}{2}&-\frac{4}{3}&\frac{4}{5}&0&0&\frac{1}{30}
    \end{array}
    \right).
\end{equation} 
See Appendix~\ref{app:10101010} for the detailed construction of the invariant tensors.

There are three affine conformal families and six finite tensor sectors.
We therefore use a third-order Wronskian equation.
The local exponents are
\begin{center}
\begin{tabular}{ccccc}\hline
    Limits & Affine families & Exponents \\\hline
    $z\rightarrow 0$ & $\mathbf{1},\mathbf{5},\mathbf{10}$ & $-6 /7, -4/7,-3/7$ \\
    $z\rightarrow 1$ & $\mathbf{1},\mathbf{5},\mathbf{10}$ & $-6 /7, -4/7,-3/7$\\
    $z\rightarrow \infty $ & $\mathbf{1},\mathbf{5},\mathbf{10}$ & $p_1, 2/7+p_2,3/7+p_3$\\\hline
\end{tabular}
\end{center}
We introduce a notation $(\delta_{1},\delta_{2},\delta_{3})$ for the expoenents at $z\rightarrow0$ and $z\rightarrow1$.
At infinity, the exponent is $h_{\text{internal}}$ plus $p_\alpha$ that contributes to the selected finite tensor component:
\begin{center}
\begin{tabular}{ccccccc}\hline
    Affine family & $\mathbf{1}$&$\mathbf{5}$&$\mathbf{10}$&$\mathbf{14}$&$\mathbf{35}$&$\mathbf{35'}$\\\hline
    $p_1$ & 0&4&2&1&3&2\\
    $p_2$ & 4&0&2&3&1&2\\
    $p_3$ & 2&2&0&1&1&2\\\hline
\end{tabular}
\end{center}
For example, the scalar component $p=0$ has exponents $-\frac{6}{7},-\frac{4}{7},-\frac{3}{7}$ at both zero and one, and $0,\frac{30}{7},\frac{17}{7}$ at infinity.
Its Wronskian is proportinal to $[z(1-z)]^{-\frac{6}{7}-\frac{4}{7}-\frac{3}{7}-3}$ and the differential equation is
\begin{equation}
    (f_{\alpha}^{(0)})'''+\frac{34(2z-1)}{7z(z-1)}(f_{\alpha}^{(0)})''+\frac{2(444z^2-444z+97)}{49z^2(z-1)^2}(f_{\alpha}^{(0)})'+\frac{72(2z-1)}{343z^3(z-1)^3}f_{\alpha}^{(0)}=0~.
\end{equation}
The local exponents leave one accessory parameter in the coefficient of $f_\alpha^{(0)}$.
It is fixed by the exchange of legs $2\leftrightarrow3$: 
the singlet sector is preserved, and the coefficient of $f_\alpha^{(0)}$ must be odd under $z\mapsto 1-z$.

For $p=0,1,3,4,5$, the corresponding ODE reduces to the generalized hypergeometric equations after setting $w=4z(1-z)$ and extracting the prefactors displayed below.
This variable identifies the two OPE points $z=0,1$, which have the same exponent triples, while the factor $4$ sends their midpoint $z=1/2$ to $w=1$, the second finite singular point of the standard ${}_3F_{2}$ equation.
The resulting sub-blocks are
\begin{equation}\label{eq:subblock10-1}
    f_{\alpha}^{(p)}=\mathcal{N}_{\alpha}^{(p)}[z(1-z)]^{\delta_{\alpha}}(1-2z)^{e_{p}} {}_{3}F_{2}\left(
    \begin{array}{c}
        \{a_{i}^{(p)}+\delta_{\alpha}+\frac{6}{7}\}_{i=1,2,3}\\
        \{b_{\alpha,j}\}_{j=1,2}
    \end{array}
    ;4z(1-z)
    \right).
\end{equation} 
The exponents and hypergeometric parameters are given in the following tables.
\begin{center}
\renewcommand{\arraystretch}{1.15}
\begin{tabular}[t]{cccc}
\hline
$\alpha$  & $\delta_\alpha$ & $b_{\alpha 1}$ & $b_{\alpha 2}$ \\
\hline
1 & $-6/7$ & $5/7$  & $4/7$ \\
2 & $-4/7$ & $9/7$  & $6/7$ \\
3 & $-3/7$ & $10/7$ & $8/7$ \\
\hline
\end{tabular}
\hspace{2em}
\begin{tabular}[t]{c c c c c}
\hline
$p$ & $a_1^{(p)}$ & $a_2^{(p)}$ & $a_3^{(p)}$ & $e_p$ \\
\hline
0 & $-6/7$ & $9/7$  & $5/14$ & 0 \\
1 & $8/7$  & $-5/7$ & $5/14$ & 0 \\
3 & $1/7$  & $9/7$  & $5/14$ & 1 \\
4 & $8/7$  & $2/7$  & $5/14$ & 1 \\
5 & $1/7$  & $2/7$  & $5/14$ & 0 \\
\hline
\end{tabular}
\end{center}

For $p=2$, the exponents at infinity are $2,\frac{16}{7},\frac{3}{7}$ and sum of exponents
\begin{equation}
    2\left( -\frac{6}{7}-\frac{4}{7}-\frac{3}{7} \right)+\left( 2+\frac{16}{7}+\frac{3}{7} \right)=1.
\end{equation} 
This sum differs from $3$, as required by Fuchs' relation for a third-order Fuchsian equation with three singular points.
Thus, the assumption that there are three singularities is insufficient.
Equivalently, its Wronskian has two additional zeros, counted with multiplicity, and takes the form
\begin{equation}
    W^{(2)}(z)\propto (\text{quadratic in }z)[z(1-z)]^{-\frac{6}{7}-\frac{4}{7}-\frac{3}{7}-3}.
\end{equation} 
The exponent data determine the degree of this polynomial, but not the locations of its zeros.
Note that these are zeros of the Wronskian, and not the singularities of the conformal block itself.

The KZ equation \cite{Knizhnik:1984nr} can supply the missing current-algebra information.
For our four external $\phi_{\mathbf{10}}$ insertions, it reads
\begin{equation}
    \frac{d}{dz}\left( \sum _{p=0}^{5}D^{(p)}f_{\alpha}^{(p)}(z) \right)=\frac{1}{7}\left[ \frac{\mathcal{C}_{12}-6}{z}+\frac{\mathcal{C}_{13}-6}{z-1} \right]\left( \sum _{p=0}^{5}D^{(p)}f_{\alpha}^{(p)}(z) \right),
\end{equation} 
where $\mathcal{C}_{12}$ is the quadratic Casimir acting on the first and the second external legs and likewise for $\mathcal{C}_{13}$.
The subtraction is $2C_{2}(\mathbf{10})=6$.
The coefficient is $2(k+h^{\vee})=7$, in our convention $h_{R}=C_{2}(R)/7$.
We substitute \eqref{eq:10D} and \eqref{eq:subblock10-1} for $p=0,1,3,4,5$ to the KZ equaion and obtain the $p=2$ sub-block as a linear combination of two hypergeometric functions
\begin{equation}
\begin{split}
    f_{1}^{(2)}=&[z(1-z)]^{-\frac{6}{7}}\Bigg[
    \frac{25}{4}{}_{3}F_{2}\left( 
    \begin{array}{c}
        \frac{1}{7},\frac{2}{7},-\frac{9}{14}\\
        \frac{5}{7},\frac{4}{7}
    \end{array};
    4z(1-z)
    \right)-\frac{21}{4}{}_{3}F_{2}\left( 
    \begin{array}{c}
        \frac{1}{7},\frac{2}{7},\frac{5}{14}\\
        \frac{5}{7},\frac{4}{7}
    \end{array};
    4z(1-z)
    \right)\Bigg],\\
    f_{2}^{(2)}=&\mathcal{N}_{2}^{(2)}[z(1-z)]^{-\frac{4}{7}}\Bigg[
    \frac{15}{8}{}_{3}F_{2}\left( 
    \begin{array}{c}
        \frac{3}{7},\frac{4}{7},-\frac{5}{14}\\
        \frac{9}{7},\frac{6}{7}
    \end{array};
    4z(1-z)
    \right)-\frac{7}{8}{}_{3}F_{2}\left( 
    \begin{array}{c}
        \frac{3}{7},\frac{4}{7},\frac{9}{14}\\
        \frac{9}{7},\frac{6}{7}
    \end{array};
    4z(1-z)
    \right)\Bigg],\\
    f_{3}^{(2)}=&\mathcal{N}_{3}^{(2)}[z(1-z)]^{-\frac{3}{7}}\Bigg[
    \frac{25}{18}{}_{3}F_{2}\left( 
    \begin{array}{c}
        \frac{4}{7},\frac{5}{7},-\frac{3}{14}\\
        \frac{10}{7},\frac{8}{7}
    \end{array};
    4z(1-z)
    \right)-\frac{7}{18}{}_{3}F_{2}\left( 
    \begin{array}{c}
        \frac{4}{7},\frac{5}{7},\frac{11}{14}\\
        \frac{10}{7},\frac{8}{7}
    \end{array};
    4z(1-z)
    \right)\Bigg],
\end{split}
\end{equation} 

The relative coefficients, with normalization $\mathcal{N}_{1}^{(0)}=1$, are
\begin{equation}
\begin{split}
    \mathcal{N}_{\alpha}^{(0)}=&4^{\delta_{\alpha}-\delta_{1}}
    \left| \frac{\prod _{j=1}^{3}\Gamma(a_{j}^{(0)}+\delta_{\alpha}-\delta_{1})\prod _{k\neq1}\Gamma(1+\delta_{1}-\delta_{k})}{\prod _{j=1}^{3}\Gamma(a_{j}^{(0)})\prod _{k\neq\alpha}\Gamma(1+\delta_{\alpha}-\delta_{k})} \right|\\
    &\times \sqrt{\left| \frac{\prod _{j=1}^{3}\sin\pi(a_{j}^{(0)}+\delta_{\alpha}-\delta_{1})\prod _{k\neq1}\sin\pi(\delta_{1}-\delta_{k})}{\prod_{j=1}^{3}\sin\pi a_{j}^{(0)}\prod _{k\neq\alpha}\sin\pi(\delta_{\alpha}-\delta_{k})} \right|} 
\end{split}
\end{equation} 
with
\begin{center}
\begin{tabular}{ccccccc}\hline
    $p$& 0&1&2&3&4&5\\\hline
    $\mathcal{N}_{1}^{(p)}$ & $1$ &  $1$ & $1$ & $1$ &  $1$ & $1$ \\
    $\mathcal{N}_{2}^{(p)}/\mathcal{N}_{2}^{(0)}$ & $1$ &  $\frac{5}{3}$ & $2$ & $\frac{2}{3}$ &  $1$ & $\frac{1}{3}$ \\
    $\mathcal{N}_{3}^{(p)}/\mathcal{N}_{3}^{(0)}$ & $1$ &  $2$ & $\frac{27}{10}$ & $\frac{1}{2}$ &  $\frac{4}{5}$ & $\frac{1}{5}$ \\\hline
\end{tabular}
\end{center}

For identical $\mathbf{10}$ legs, we retain the inverse-metric invariant from the tensor associated with the trivial representation.
Contracting with $(-1)^{p(B)p(C)}D^{(0)}=\frac12(-1)^{p(B)p(C)}(g_{\mathbf{10}}^{-1})^{AC}(g_{\mathbf{10}}^{-1})^{BD}$, we obtain
\begin{equation}
    F_{\alpha}=\frac12f_{\alpha}^{(0)}-\frac32f_{\alpha}^{(1)}+f_{\alpha}^{(2)}-3f_{\alpha}^{(3)}+\frac52f_{\alpha}^{(4)}+\frac32f_{\alpha}^{(5)}.
\end{equation} 
Substituting all eighteen sub-blocks gives
\begin{equation}
\begin{split}
    G_{\mathbf{10\,10\,10\,10}}(z,\overline{z})=&|F_{1}|^2-|F_{2}|^2+|F_{3}|^2,\\
    F_{1}=&z^{-\frac{6}{7}}(1-z)^{\frac{6}{7}}{}_{3}F_{2}\left(
    \begin{array}{c}
        -\frac{6}{7},\frac{9}{7},\frac{5}{14}\\ \frac{5}{7},\frac{4}{7}
    \end{array};
    -\frac{4z}{(z-1)^2}
    \right),\\
    F_{2}=&\mathcal{N}_{2}^{(0)}z^{-\frac{4}{7}}(1-z)^{\frac{2}{7}}{}_{3}F_{2}\left(
    \begin{array}{c}
        -\frac{4}{7},\frac{11}{7},\frac{9}{14}\\ \frac{9}{7},\frac{6}{7}
    \end{array};
    -\frac{4z}{(z-1)^2}
    \right),\\
    F_{3}=&\mathcal{N}_{3}^{(0)}z^{-\frac{3}{7}}{}_{3}F_{2}\left(
    \begin{array}{c}
        -\frac{3}{7},\frac{12}{7},\frac{11}{14}\\ \frac{10}{7},\frac{8}{7}
    \end{array};
    -\frac{4z}{(z-1)^2}
    \right),
\end{split}
\end{equation} 
where $X_{11}=X_{33}=1$ and $X_{22}=-1$. It is reproduces by \eqref{eq:3333kpartition},
\be
G_{\mathbf{10\,10\,10\,10}}(z,\overline{z})=\frac{25}{5929}|1-z|^{-\frac{12}7}\frac{\Gamma(\frac{11}7)^2\Gamma(\frac{13}7)^2}{\Gamma(-\frac{11}7)^2\Gamma(-\frac{6}7)^2}Z^{(1)}(-z,-\overline{z})~.
\ee

\subsection{$k=2$: $(X_1)_1$}\label{subsec:x1}

We finally consider the intermediate vertex algebra $(X_1)_1$, associated with the 156-dimensional Lie algebra $X_1$ proposed to lie between $D_6$ and $E_8$. In \cite{Lee:2024fxa}, the characters of $(X_1)_1$ were identified with a set of candidate characters arising in the classification of chiral algebras with three irreducible modules \cite{rank3vertex}. More recently, a realization of $(X_1)_1$ as a boundary vertex algebra of a 3d rank-zero $\CN=4$ SCFT was proposed in  \cite{Creutzig:2026ajk}.

The three characters  of $(X_1)_1$ span a modular invariant subspace with central charge $c=52/7$, and two non-trivial contormal weights $h_{\mathbf{13}}=\frac47$, $h_{\mathbf{78}}=\frac67$, where the subscripts denote the representation of $X_1$ associated with the corresponding primary fields. Applying the Verlinde formula to the modular $S$-matrix of these characters \cite{Lee:2024fxa,Das:2021uvd}, we obtain formal fusion rules
\begin{equation}\label{eq:x1fusion}
    \phi_\textbf{13}\times\phi_\textbf{13}=I-\phi_\textbf{78}~,\quad
    \phi_\textbf{13}\times\phi_\textbf{78}=-\phi_\textbf{13}+\phi_\textbf{78}~,\quad
    \phi_\textbf{78}\times\phi_\textbf{78}=I+\phi_\textbf{13}-\phi_\textbf{78}~.
\end{equation}

As in the case of $(E_{7\frac12})_1$, the appearance of negative fusion rule coefficients does not allow a straightforward interpretation of this modular invariant subsector as an ordinary RCFT.

Nevertheless, we find that the prescription of the preceding examples continues to work at a formal level, as in the $(E_{7\frac12})_1$ example. In particular, we find that the resulting scalar four-point functions reproduce the $S^2_{(2)}$ partition functions of the corresponding GLSMs for all four choices of external operators admitting a non-trivial GLSM prescription. 

To proceed, we use the formal fusion rules \eqref{eq:x1fusion} to identify the candidate intermediate affine families in the $(14)\rightarrow (23)$ channel:
\begin{center}
\begin{tabular}{cccc}
\hline
    External reps & Intermediate affine families ($\alpha$) & Number of blocks\\
\hline
    $\mathbf{13},\mathbf{13},\mathbf{13},\mathbf{13}$ & $\mathbf{1},\mathbf{78}$ & two ${}_{2}F_{1}$\\
     $ \mathbf{78},\mathbf{13},\mathbf{13},\mathbf{13}$ & $\mathbf{78}$ & one ${}_{1}F_{0}$\\
    $ \mathbf{78},\mathbf{78},\mathbf{13},\mathbf{13}$ & $\mathbf{13},\mathbf{78}$ & two ${}_{2}F_{1}$\\
    $\mathbf{78},\mathbf{78},\mathbf{78},\mathbf{13}$ & $\mathbf{13},\mathbf{78}$ & two ${}_{2}F_{1}$\\
    $ \mathbf{78},\mathbf{78},\mathbf{78},\mathbf{78}$ & $\mathbf{1},\mathbf{13},\mathbf{78}$ & three ${}_{3}F_{2}$ \\
\hline
\end{tabular}
\end{center}

An additional subtlety in this example is that the tensor-product decompositions of the relevant representations of $X_1$ are not known to us. Consequently, although the intermediate affine families determine the local exponents of the conformal blocks modulo integers, we lack a representation-theoretic prescription for determining the integer shifts associated with the affine descendants. Furthermore, the Wronskian may have additional zeros away from the OPE singularities. In what follows, we assume that the Wronskian associated with the sub-blocks entering our prescription has no such additional zeros. Under this assumption, we apply the Wronskian method and extract the scalar conformal blocks using the crossed-channel prescription of Section \ref{subsec:contraction}. As in the $(E_{7\frac12})_1$ case, we suppress overall phases that cancel in the scalar four-point functions.

\paragraph{$(\mathbf{13},\mathbf{13},\mathbf{13},\mathbf{13})$ correlator}
Let us begin with the four-point function of $\mathbf{13}$, where the common affine families are $I$ and $\phi_\mathbf{78}$. Plugging in $h_A=\frac47$ and $h_B=\frac67$ to \eqref{eq:WronskianGen}, we obain $N=3$ and
\bea
f_1^{(p)}&=(z(1-z))^{-\frac87}~_2F_1\left(p-\frac{10}{7},\frac57-p;\frac17;z\right)~,\\
f_2^{(p)}&=\cN^{(p)}(z(1-z))^{-\frac87}z^{\frac67}~_2F_1\left(p-\frac{4}{7},\frac{11}{7}-p;\frac{13}7;z\right)~,\\
\cN^{(p)}&=a_p\frac{\Gamma(-\frac67)}{\Gamma(\frac67)}\sqrt{\frac{\Gamma(\frac{17}{7}-p)\Gamma(p+\frac27)}{\Gamma(\frac57-p)\Gamma(p-\frac{10}7)}}~,
\eea
where
\be
a_p=\begin{cases}
    -1 & p=1\\
    +1 & \text{(otherwise)}
\end{cases}~.
\ee
From the prescription \eqref{eq:prescription2}, the scalar holomorphic blocks are
\bea
F_1&=(1-z)^{\frac{4}7}z^{-\frac87}~_2F_1\left(\frac{11}7,-\frac{16}7;\frac17;\frac{z}{z-1}\right)~,\\
F_2&=\frac{\Gamma(-\frac67)}{\Gamma(\frac67)}\sqrt{\frac{\Gamma(-\frac{4}{7})\Gamma(\frac{23}7)}{\Gamma(-\frac{16}7)\Gamma(\frac{11}7)}}(1-z)^{-\frac{2}7}z^{-\frac27}~_2F_1\left(\frac{17}7,-\frac{10}7;\frac{13}7;\frac{z}{z-1}\right)~.
\eea

Assembling the holomorphic and anti-holomorphic blocks with $X_{22}=-1$ gives the non-chiral conformal block $G$.
\begin{align}
\begin{split}
G_{\mathbf{13}\,\mathbf{13}\,\mathbf{13}\,\mathbf{13}}(z,\bar z)
&=|z|^{-\frac{16}{7}}|1-z|^{-\frac{24}{7}}
\Bigg[
\left|{}_2F_1\left(
-\frac{10}{7},-\frac{16}{7};\frac17;z
\right)\right|^2\\
&\qquad -
\frac{\Gamma(-\frac67)^2\Gamma(-\frac47)\Gamma(\frac{23}{7})}
{\Gamma(\frac67)^2\Gamma(-\frac{16}{7})\Gamma(\frac{11}{7})}
|z|^{\frac{12}{7}}
\left|{}_2F_1\left(
-\frac47,-\frac{10}{7};\frac{13}{7};z
\right)\right|^2
\Bigg].
\end{split}
\end{align}
Comparing this expression with the $S^2_{(2)}$ partition function in \eqref{eq:2222kpartition}, we find
\begin{equation}
    G_{\mathbf{13}\,\mathbf{13}\,\mathbf{13}\,\mathbf{13}}(z,\bar z)
=
|1-z|^{-\frac{24}{7}}
\frac{
\Gamma(\frac17)\Gamma(\frac{17}{7})\Gamma(\frac{23}{7})
}{
\Gamma(\frac67)\Gamma(-\frac{10}{7})\Gamma(-\frac{16}{7})
}
Z^{(2)}(z,\bar z)\ ,
\end{equation}
in agreement with our proposal.

\paragraph{$(\mathbf{78},\mathbf{13},\mathbf{13},\mathbf{13})$ correlator}

The formal fusion rules allow only $\phi_{\mathbf{78}}$ to appear in the intermediate channel. The local exponents of conformal blocks at $z\rightarrow0,1,\infty$ are
\begin{center}
\begin{tabular}{ccccc}\hline
    Limits & Exponents \\\hline
    $z\rightarrow 0$ & $-4 /7$ \\
    $z\rightarrow 1$ & $-4 /7$\\
    $z\rightarrow \infty $ & $8/7+p$\\\hline
\end{tabular}
\end{center}
The Wronskian is of the form
\be
W^{(p)}(z)\propto z^{-\frac47}(1-z)^{-\frac47}~,
\ee
and the behavior of the Wronskian at infinity forces $p=0$; there is only one sub-block.
The conformal block satisfies the following first-order differential equation,
\be
\frac{df_1^{(0)}}{dz}-\frac17\left(-\frac4z-\frac4{z-1}\right)f_1^{(0)}=0~,
\ee
therefore,
\be
f_{1}^{(0)}=(z(1-z))^{-\frac47}.
\ee
The four-point function is
\be
G(z,\overline{z})=|z(1-z)|^{-\frac87}~,
\ee
which is fully factorized into holomorphic and anti-holomorphic parts.

\paragraph{$(\mathbf{78},\mathbf{78},\mathbf{13},\mathbf{13})$ correlator}
From the formal fusion rule, the intermediate affine families for the $(14)\rightarrow(23)$ channel are $\phi_{\mathbf{13}}$ and $\phi_{\mathbf{78}}$. The local exponents of the conformal blocks at $z=0,1,\infty$ are
\begin{center}
\begin{tabular}{ccccc}\hline
    Limits & Affine families & Exponents \\\hline
    $z\rightarrow 0$ & $\mathbf{1},\mathbf{78}$ & $-12 /7, -6/7$ \\
    $z\rightarrow 1$ & $\mathbf{13},\mathbf{78}$ & $-6/7, -4/7$\\
    $z\rightarrow \infty $ & $\mathbf{13},\mathbf{78}$ & $6/7+p_1,8/7+p_2$\\\hline
\end{tabular}
\end{center}
Therefore, we have $N=3$ and
\bea
f_{1}^{(p)}&=z^{-\frac{12}7}(1-z)^{-\frac67}~_2F_1\left(-\frac{10}7+p,\frac{9}7-p;\frac17;z\right)~,\\
f_{2}^{(p)}&=\cN^{(p)}z^{-\frac{6}7}(1-z)^{-\frac67}~_2F_1\left(-\frac{4}7+p,\frac{15}7-p;\frac{13}7;z\right)~,\\
\cN^{(p)}&=a_p\frac{\Gamma(\frac17)}{\Gamma(\frac{13}7)}\sqrt{-\frac{\Gamma(\frac{17}7-p)\Gamma(-\frac{2}7+p)\Gamma(-\frac{4}7+p)\Gamma(\frac{15}7-p)}{\Gamma(-\frac{10}7+p)\Gamma(\frac{9}7-p)\Gamma(\frac{11}7-p)\Gamma(-\frac{8}7+p)}}~.
\eea
Applying \eqref{eq:prescription2} to the sub-blocks with $p=3$, we obtain
\bea
F_1(z)=&z^{-\frac{12}{7}}(1-z)^{\frac67}
{}_2F_1\left(
\frac{11}{7},-\frac{12}{7};\frac17;\frac{z}{z-1}
\right),\\[4pt]
F_2(z)=&
\frac{\Gamma(\frac17)}{\Gamma(\frac{13}{7})}
\sqrt{-
\frac{
\Gamma(-\frac47)\Gamma(\frac{19}{7})
\Gamma(\frac{17}{7})\Gamma(-\frac67)}
{\Gamma(\frac{11}{7})\Gamma(-\frac{12}{7})
\Gamma(-\frac{10}{7})\Gamma(\frac{13}{7})}
}z^{-\frac67}
{}_2F_1\left(
\frac{17}{7},-\frac67;\frac{13}{7};\frac{z}{z-1}
\right).
\eea

Monodromy invariance again gives $X_{22}=-1$.
The scalar four-point function is therefore
\begin{align}
\begin{split}
G_{\mathbf{78}\,\mathbf{78}\,\mathbf{13}\,\mathbf{13}}(z,\bar z)&=|z|^{-\frac{24}{7}}|1-z|^{-\frac{12}{7}}
\Bigg[
\left|{}_2F_1\left(
-\frac{10}{7},-\frac{12}{7};\frac17;z
\right)\right|^2\\
&\qquad -\frac{\Gamma(\frac17)^2}{\Gamma(\frac{13}{7})^2}
\frac{
\Gamma(-\frac47)\Gamma(\frac{19}{7})
\Gamma(\frac{17}{7})\Gamma(-\frac67)}
{
\Gamma(\frac{11}{7})\Gamma(-\frac{12}{7})
\Gamma(-\frac{10}{7})\Gamma(\frac{13}{7})}
|z|^{\frac{12}{7}}
\left|{}_2F_1\left(
-\frac47,-\frac67;\frac{13}{7};z
\right)\right|^2
\Bigg].
\end{split}
\end{align}
Comparing with \eqref{eq:3322kpartition}, we find
\begin{equation}
G_{\mathbf{78}\,\mathbf{78}\,\mathbf{13}\,\mathbf{13}}(z,\bar z)
=|z|^{-\frac87}|1-z|^{-\frac{12}{7}}
\frac{\Gamma(\frac17)\Gamma(\frac{17}{7})\Gamma(\frac{19}{7})}
{\Gamma(\frac67)\Gamma(-\frac{10}{7})\Gamma(-\frac{12}{7})}
Z^{(2)}(z,\bar z).
\end{equation}

\paragraph{$(\mathbf{78},\mathbf{78},\mathbf{78},\mathbf{13})$ correlator}
In this case, the two intermediate affine families $\phi_{\mathbf{13}}$ and $\phi_{\mathbf{78}}$ appear in all three OPE channels. The local exponents of the conformal blocks at $z=0,1,\infty$ are
\begin{center}
\begin{tabular}{ccccc}\hline
    Limits & Affine families & Exponents \\\hline
    $z\rightarrow 0$ & $\mathbf{13},\mathbf{78}$ & $-8 /7, -6/7$ \\
    $z\rightarrow 1$ & $\mathbf{13},\mathbf{78}$ & $-8/7, -6/7$\\
    $z\rightarrow \infty $ & $\mathbf{13},\mathbf{78}$ & $6/7+p_1,8/7+p_2$\\\hline
\end{tabular}
\end{center}
In this case, we have $N=3$ and
\bea
f_{1}^{(p)}&=z^{-\frac{8}7}(1-z)^{-\frac87}~_2F_1\left(-\frac{8}7+p,\frac{11}7-p;\frac57;z\right)~,\\
f_{2}^{(p)}&=\cN^{(p)}z^{-\frac{6}7}(1-z)^{-\frac87}~_2F_1\left(-\frac{6}7+p,\frac{13}7-p;\frac97;z\right)~,\\
\cN^{(p)}&=a_p\frac{\Gamma(\frac57)}{\Gamma(\frac{9}7)}\sqrt{\frac{\Gamma(\frac{15}7-p)\Gamma(-\frac{4}7+p)}{\Gamma(-\frac{8}7+p)\Gamma(\frac{11}7-p)}}~.
\eea

Since the third and fourth insertions now correspond to distinct primaries, we implement the crossed-channel prescription by exchanging the first and second insertions instead. This induces the same transformation of the cross-ratio, $z\rightarrow z/(z-1)$, but with a different conformal prefactor,
\be
F_\alpha=(1-z)^{-h_1-h_2-h_3+h_4} \eta_\alpha f^{(N)}_{\alpha}\left(\frac{z}{z-1}\right)~.
\ee
We obtain,
\bea
F_1(z)=&-z^{-\frac87}(1-z)^{\frac87}
{}_2F_1\left(
\frac{13}{7},-\frac{10}{7};\frac57;\frac{z}{z-1}
\right),\\[5pt]
F_2(z)=&
-\frac{\Gamma(\frac57)}{\Gamma(\frac97)}
\sqrt{
\frac{\Gamma(-\frac67)\Gamma(\frac{17}{7})}
{\Gamma(\frac{13}{7})\Gamma(-\frac{10}{7})}
} z^{-\frac67}(1-z)^{\frac67}
{}_2F_1\left(
\frac{15}{7},-\frac87;\frac97;\frac{z}{z-1}
\right).
\eea
In this case, monodromy invariance fixes $X_{22}=1$.
The resulting scalar four-point function is
\bea
G_{\mathbf{78}\,\mathbf{78}\,\mathbf{78}\,\mathbf{13}}(z,\bar z)=|z|^{-\frac{16}{7}}|1-z|^{-\frac{4}{7}}
\Bigg[&
\left|{}_2F_1\left(
-\frac87,-\frac{10}{7};\frac57;z
\right)\right|^2\\[4pt]
&-
\frac{\Gamma(\frac57)^2
\Gamma(-\frac67)\Gamma(\frac{17}{7})}
{\Gamma(\frac97)^2
\Gamma(\frac{13}{7})\Gamma(-\frac{10}{7})}
|z|^{\frac47}
\left|{}_2F_1\left(
-\frac67,-\frac87;\frac97;z
\right)\right|^2
\Bigg].
\eea
Comparing with \eqref{eq:3332kpartition}, we find
\begin{equation}
G_{\mathbf{78}\,\mathbf{78}\,\mathbf{78}\,\mathbf{13}}(z,\bar z)
=|z|^{-\frac87}|1-z|^{-\frac{4}{7}}
\frac{\Gamma(\frac57)\Gamma(\frac{15}{7})\Gamma(\frac{17}{7})}
{\Gamma(\frac27)\Gamma(-\frac87)\Gamma(-\frac{10}{7})}
Z^{(2)}(z,\bar z).
\end{equation}

\paragraph{$(\mathbf{78},\mathbf{78},\mathbf{78},\mathbf{78})$ correlator}

Finally, we consider the four-point function of identical primaries $\phi_{\bf 78}$. In this case, the intermediate affine families that appear are $I$, $\phi_{\mathbf{13}}$ and $\phi_{\mathbf{78}}$. The local exponents of the conformal block are
\begin{center}
\begin{tabular}{ccccc}\hline
    Limits & Affine families & Exponents \\\hline
    $z\rightarrow 0$ & $\mathbf{1},\mathbf{13},\mathbf{78}$ & $-12 /7, -8/7,-6/7$ \\
    $z\rightarrow 1$ & $\mathbf{1},\mathbf{13},\mathbf{78}$ & $-12 /7, -8/7,-6/7$\\
    $z\rightarrow \infty $ & $\mathbf{1},\mathbf{13},\mathbf{78}$ & $p_1, 4/7+p_2,6/7+p_3$\\\hline
\end{tabular}
\end{center}
Its Wronskian is proportional to $[z(1-z)]^{-\frac{12}7-\frac87-\frac67-3}$, and the differential equation for the conformal block is
\be
(f_{\alpha}^{(0)})'''+\frac{47(2z-1)}{7z(z-1)}(f_{\alpha}^{(0)})''+\frac{1802z^2-1802z+447)}{49z^2(z-1)^2}(f_{\alpha}^{(0)})'+\frac{576(2z-1)}{343z^3(z-1)^3}f_{\alpha}^{(0)}=0~.
\ee
Solving this equation, the conformal blocks are given as hypergeometric functions,
\bea
f_1^{(0)}&=[z(1-z)]^{-\frac{12}7}~_3F_2\left( 
    \begin{array}{c}
        -\frac{12}{7},\frac{11}{7},\frac{3}{14}\\
        \frac{3}{7},\frac{1}{7}
    \end{array};
    4z(1-z)
    \right)~,\\
f_2^{(0)}&=\frac{\Gamma(\frac{19}7)}{\Gamma(\frac97)\Gamma(\frac{11}7)}\sqrt{\frac{\Gamma(\frac17)\Gamma(\frac37)\Gamma(\frac47)}{\Gamma(\frac67)}}[z(1-z)]^{-\frac{8}7}~_3F_2\left( 
    \begin{array}{c}
        -\frac{8}{7},\frac{15}{7},\frac{11}{14}\\
        \frac{11}{7},\frac{5}{7}
    \end{array};
    4z(1-z)
    \right)~,\\
f_3^{(0)}&=\frac{\Gamma(\frac17)^2\Gamma(\frac{12}{7})^2}{\Gamma(\frac67)^2\Gamma(\frac97)}\sqrt{\frac{\Gamma(\frac37)^3}{\Gamma(\frac47)^3\Gamma(\frac27)\Gamma(\frac57)}}[z(1-z)]^{-\frac{6}7}~_3F_2\left( 
    \begin{array}{c}
        -\frac{6}{7},\frac{17}{7},\frac{15}{14}\\
        \frac{13}{7},\frac{9}{7}
    \end{array};
    4z(1-z)
    \right)~.
\eea
Using the prescription \eqref{eq:prescription2}, the scalar conformal blocks are
\bea
F_1(z)&=z^{-\frac{12}{7}}(1-z)^{\frac{12}7}~_3F_2\left( 
    \begin{array}{c}
        -\frac{12}{7},\frac{11}{7},\frac{3}{14}\\
        \frac{3}{7},\frac{1}{7}
    \end{array};
    -\frac{4z}{(z-1)^2}
    \right)~,\\
F_2(z)&=\frac{\Gamma(\frac{19}7)}{\Gamma(\frac97)\Gamma(\frac{11}7)}\sqrt{\frac{\Gamma(\frac17)\Gamma(\frac37)\Gamma(\frac47)}{\Gamma(\frac67)}}z^{-\frac87}(1-z)^{\frac{4}7}~_3F_2\left( 
    \begin{array}{c}
        -\frac{8}{7},\frac{15}{7},\frac{11}{14}\\
        \frac{11}{7},\frac{5}{7}
    \end{array};
    -\frac{4z}{(z-1)^2}
    \right)~,\\
F_3(z)&=\frac{\Gamma(\frac17)^2\Gamma(\frac{12}{7})^2}{\Gamma(\frac67)^2\Gamma(\frac97)}\sqrt{\frac{\Gamma(\frac37)^3}{\Gamma(\frac47)^3\Gamma(\frac27)\Gamma(\frac57)}}z^{-\frac67}~_3F_2\left( 
    \begin{array}{c}
        -\frac{6}{7},\frac{17}{7},\frac{15}{14}\\
        \frac{13}{7},\frac{9}{7}
    \end{array};
    -\frac{4z}{(z-1)^2}
    \right)~.
\eea
Requiring invariance under monodromy fixes the relative coefficients to $X_{22}=1$ and $X_{33}=-1$. Comparing with the partition function of the $U(2)$ GLSM in \eqref{eq:3333kpartition}, we obtain
\be
G_{\mathbf{78\,78\,78\,78}}(z,\overline{z})=\frac{2^8 3^4 5^2}{7^8}\frac{\Gamma(\frac57)\Gamma(\frac{15}7)^2\Gamma(\frac{19}7)}{\Gamma(-\frac{12}7)\Gamma(-\frac{8}7)^2\Gamma(\frac{2}7)}|1-z|^{-\frac{24}{7}}Z^{(2)}(-z,-\overline{z})~.
\ee

It is remarkable that the formal application of the Wronskian method, supplemented by the crossed-channel prescription, reproduces the higher $R$-twisted sphere partition functions for all the non-trivial examples considered above, including the relative coefficients of the conformal blocks. These results provide explicit predictions for the scalar four-point functions associated with $(X_1)_1$, despite our limited understanding of its representation theory. As in the case of $(E_{7\frac12})_1$, it remains an interesting open question whether these functions admit a consistent interpretation as correlation functions of a full CFT.

\begin{acknowledgments}
{
We acknowledge the use of Codex/ChatGPT for computing $\mathfrak{osp}(1|4)$ correlators and constructing $E_{7\frac12}$ tensors and a proper bilinear form of them. All results are checked by the authors.
This work is supported by the National Research Foundation of Korea grant RS-2024-00405629. The work of Heeyeon Kim is also supported by the National Research Foundation of Korea grant NRF2023R1A2C1004965 and by the POSCO Science Fellowship of POSCO TJ Park Foundation. The work of HM and JS is also supported by the National Research Foundation of Korea (NRF) Grant RS-2026-25482546. This research is also supported by the KAIST-KIAS collaboration program. 
}
\end{acknowledgments}

\appendix
\section{Conventions} \label{app:conventions}
We mainly follow the (squashed) sphere metric and spinor conventions of \cite{Gomis:2012wy,Doroud:2012xw}. We review the convention for completeness.
\subsection{Conventions on (squashed) two-sphere}
We use $\mu,\nu,\ldots$ for the coordinate indices and $\hat{\mu},\hat{\nu},\ldots$ for the tangent space indices. In the polar coordinate $(\theta,\varphi)$, the metric on $S^2$ with radius $\ell$ is
\be
ds^2=\ell^2(d\theta^2+\sin^2\theta d\varphi^2)~.
\ee
We choose the vielbein as
\be
e^{\hat{1}}=\ell d\theta~,\quad e^{\hat{2}}=\ell \sin\theta d\varphi~,
\ee
and the spin connection as
\be
\omega_{\hat{1}\hat{2}}=-\cos\theta d\varphi~.
\ee
The squashed two-sphere is described as an embedding in $\mathbb{R}^3$,
\be
\frac{x_1^2+x_2^2}{\ell^2}+\frac{x_3^2}{\tilde{\ell}^2}=1~.
\ee
The metric on the squashed two-sphere $S^2_b$ is
\be
ds^2=f^2(\theta)d\theta^2+\ell^2\sin^2\theta d\varphi^2~,
\ee
where
\be
f^2(\theta)=\tilde{\ell}^2\sin^2\theta+\ell^2\cos^2\theta~,~~~~ b=\ell/\tilde{\ell}~.
\ee
It reduces to the round sphere when $f(\theta)=\ell$, i.e. $\tilde{\ell}=\ell$. For the squashed sphere, we choose the vielbein as
\be
e^{\hat{1}}=f(\theta) d\theta~,\quad e^{\hat{2}}=\ell \sin\theta d\varphi~,
\ee
and the spin connection is
\be
\omega_{\hat{1}\hat{2}}=-\frac{\ell}{f(\theta)}\cos\theta d\varphi~.
\ee

\subsection{Spinor conventions}
In two-dimensional Euclidean spacetime, the minimal spinors are the complex Weyl spinors, forming a Dirac spinor $\psi^{\alpha}$. The Dirac matrices $\gamma_{\hat{\mu}}$ are $\gamma_{\hat{\mu}}=\sigma_\mu$, for standard Pauli matrices
\be
\sigma_{1}=\begin{pmatrix}0 & 1\\ 1 & 0\end{pmatrix},\quad\sigma_{2}=\begin{pmatrix}0 & -i\\ i & 0\end{pmatrix},\quad\sigma_{3}=\begin{pmatrix}1 & 0\\ 0 & -1\end{pmatrix}.
\ee
The spinor indices are raised and lowered by a charge conjugation matrix $C$,
\be
\psi^{\alpha}=C^{\alpha\beta}\psi_{\beta}~,\quad\psi_{\alpha}=C_{\alpha\beta}\psi^{\beta}~,
\ee
for $C^{12}=C_{21}=1$ and $C_{12}=C^{21}=-1$. The implicit contractions of spinor indices are
\be
\psi\lambda=\psi^{\alpha}\lambda_\alpha=\lambda\psi~,\quad\psi\gamma^{\hat\mu}\lambda=\psi^\alpha\tensor{(\gamma^{\hat\mu})}{_\alpha^{\beta}}\lambda_{\beta}=-\lambda\gamma^{\hat{\mu}}\psi~.
\ee
The constant Dirac spinors in Killing spinors \eqref{eq:killingSpinor} satisfy
\be
\gamma^{\hat{3}}\epsilon_0=\epsilon_0~,\quad \gamma^{\hat{3}}\overline{\epsilon}_0=-\overline{\epsilon}_0~.
\ee
We fix the overall normalization as\footnote{Our overall normalization differs from \cite{Doroud:2012xw} by a sign.}
\be
\overline{\epsilon}_0\epsilon_0=i.
\ee

\section{Two-sphere partition function} \label{app:localization}

In this Appendix, we review the supersymmetric localization computation of the 
 partition function of $\CN=(2,2)$ gauge theories on a round two-sphere discussed in \cite{Benini:2012ui,Doroud:2012xw}, and its generalization to the background with a singular flat connection relevant for the discussion in Section \ref{subsec:s2bg}.

We consider the supersymmetric action in the background \eqref{eq:roundS2bg},
\be
S = \frac{1}{g^2}\int d^2x\sqrt{g}~\left[\CL_{\text{vector}} + \CL_{\text{chiral}} + \CL_{\text{FI}} \right]
\ee
where the bosonic Lagrangian for a vector multiplet is
\be
\CL_{\text{vector}}|_{\text{bos}} = \text{tr}\left[\frac12 \left(F_{12} -\frac{\eta}{\ell}\right)^2 + \frac12\left(D+\frac{\sigma}{\ell}\right)^2 + \frac12 \left(D_\mu\sigma\right)^2 + \frac12 \left(D_\mu\eta \right)^2 - \frac12 [\sigma,\eta]^2\right]\ ,
\ee
and for a chiral multiplet of $R$-charge $r$,
\be
\CL_{\text{chiral}}|_{\text{bos}} = |D_\mu\phi |^2 + \bar \phi \left(\sigma^2 + \eta^2+ \frac{ir}{\ell}\sigma + \frac{r(2-r)}{4\ell^2}+i D\right)\phi + \bar F F \ .
\ee
We also consider a complexified FI-term
\be
\CL_{\text{FI}} = -i\zeta D + i \frac{\theta}{2\pi} F_{12}\ .
\ee
The background preserves four complex Killing spinors $\e$ and $\bar \e$, satisfying the Killing spinor equations \eqref{eq:kse}. We consider the localizing supercharge $\CQ = \e_+ Q + \e^c_+ Q^\dagger$ which generates the $\mathfrak{su}(1|1)$ subalgebra,
\be
\CQ^2 = J + \frac{R}{2} + \delta_{\text{gauge/flavor}}\ .
\ee
The vector and chiral multiplet Lagrangians are then $\CQ$-exact. The localization loci are solutions to
\be
F_{12} = \frac{\eta}{\ell}=\frac{\mathfrak m}{2\ell^2}\ ,\quad D = -\frac{\sigma}{\ell}\ ,
\ee
with $\sigma$ constant and diagonal.
Here ${\mathfrak m}\in \Gamma^\vee_G$ is the magnetic flux on $S^2$ valued in the cocharacter lattice of $G$.

Let $N_{\text{bos}}$ and $N_{\text{fer}}$ be the (real) bosonic and fermionic fluctuation spaces at a point on the $\CQ$-fixed locus. For $X_b\in N_{\text{bos}}$, $X_f\in N_{\text{fer}}$, the quadratic part of the $\CQ$-exact Lagrangians can be written as $\CQ \CV$, where $\CV$ takes the form of
\be\label{localizing V}
\CV = \left(\CQ X_b, X_f\right)\left(\begin{array}{cc} D_{00} & D_{01} \\ D_{10} & D_{11}\end{array}\right) \left(\begin{array}{c} X_b \\ \CQ X_f \end{array}\right)\ ,
\ee
where $D_{ab}$ for $a,b=0,1$ are differential operators. In particular, the operator mapping bosonic to fermionic fluctuation spaces
\be
D_{10}: N_{\text{bos}} \rightarrow  N_{\text{fer}}\ . 
\ee
is transversally elliptic.
Writing the quadratic Lagrangian as
\be
(X_b, \Delta_b X_b) + (X_f, \Delta_f X_f)\ ,
\ee
the one-loop determinants can be written
\be
Z_{\text{1-loop}} = \left(\frac{\det \Delta_b}{\det \Delta_f}\right)^{-1/2}\ .
\ee
Using \eqref{localizing V}, we can argue that
\be
\frac{\det \Delta_b}{\det \Delta_f} = \frac{\det_{\text{ker}D_{10}}\CQ^2}{\det_{\text{coker}D_{10}}\CQ^2} := e_{\CQ^2}\!\left(
N^{\mathbb{R}}_{\rm vir}|_{\sigma,{\frak m}}\right)\ ,
\ee
where $N_{\rm vir}^{\mathbb{R}}|_{\sigma,{\frak m}}$ is the virtual moving fluctuation compex around a saddle point $(\sigma,{\frak m})$, which is represented as a two-term complex
\be
N_{\rm vir}^{\mathbb{R}}
=
\left[
N_{\rm bos}
\overset{D_{10}}{\longrightarrow}
N_{\rm fer}
\right]\ .
\ee

Then the localized partition function can be viewed as the
$\CQ^2$-equivariant integral of the inverse square-root Euler class of the
virtual normal fluctuation complex to the fixed locus. 
In the Coulomb-branch representation, this gives
\be
Z_{S^2}
=
\frac{1}{|W_G|}
\sum_{{\frak m}\in \Gamma^\vee_G}
\int_{\mathfrak t} da\,
e^{-S_{\rm cl}(a,{\frak m})}
\frac{1}{
e_{\CQ^2}\!\left(
N_{\rm vir}^{\mathbb{R}}|_{a,{\frak m}}
\right)^{1/2}}
\ .
\ee

The equivariant Euler class is computed from the
$\CQ^2$-equivariant index of $D_{10}$. For a chiral multiplet in a
gauge representation $R$ with vector R-charge $r$, 
\be
\begin{split}
\operatorname{Ind}_{\CQ^2}(t) 
= &~ \sum_{p\in F} \frac{\text{tr}_{N_{\text{bos}}}t-\text{tr}_{N_{\text{fer}}}t}{\det_{TM_p} (1-t)} \\
=&~\sum_{\rho\in R}\left[\frac{t^{r/2}e^{-i \rho(a)-\rho(\mathfrak m)/2\ell}}{1-t} + \frac{t^{-r/2} e^{i\rho(a)+\rho(\mathfrak m)/2\ell}}{1-t^{-1}} \right.\\
& \left.- \frac{t^{r/2-1}e^{-i \rho(a) + \rho(\mathfrak m)/2\ell}}{1-t^{-1}} - \frac{t^{-r/2+1}e^{i \rho(a) - \rho(\mathfrak m)/2\ell}}{1-t}\right] \\
=&~\sum_{\rho\in R}\sum_{n=0}^\infty \left(t^{r/2+n}e^{-i \rho(a)-\rho(\mathfrak m)/2\ell } +  t^{-r/2-n}e^{i \rho(a)+\rho(\mathfrak m)/2\ell}\right) \\
&-\sum_{\rho\in R}\sum_{n=0}^\infty \left(t^{r/2-1-n}e^{-i \rho(a)+\rho(\mathfrak m)/2\ell }+t^{-r/2+1+n}e^{i \rho(a)-\rho(\mathfrak m)/2\ell}\right)\ ,
\end{split}
\ee
which gives the one-loop determinant
\be
Z_{\text{1-loop}}^{\text{chiral}} =\prod_{\rho\in R} \frac{\Gamma\left(r/2-i\ell \rho(a)-\rho(\mathfrak{m})/2\right)}{\Gamma\left(1-r/2+i\ell \rho(a)-\rho(\mathfrak{m})/2\right)}\ .
\ee
The twisted mass $m$ can be included by complexifying the $R$-charge $ir/2\ell\rightarrow ir/2\ell + m$.

In this paper, we consider a one-parameter deformation of supersymmetric backgrounds obtained by turning on the singular flat connection \eqref{eq:Rconnection}, together with a $\mathbb{Z}_2$ holonomy for fermion parity as in \eqref{eq:Z2connection}. This deformation shifts the $\CQ^2$-weight by replacing the covariant derivative
\be
\CL_v \;\rightarrow\; \CL_v - i r \iota_v A^{(R)} = \CL_v - \frac{ir}{2\ell} (k+1)\ ,
\ee
which shifts the angular momentum eigenvalues at both poles as
\be
J_N \rightarrow J_N - \frac{r}{2}(k+1)\ ,\quad J_S \rightarrow J_S + \frac{r}{2}(k+1) \ .
\ee
The $\CQ^2_k$-equivariant index is then
\be
\begin{split}
\operatorname{Ind}_{\CQ^2_k}(t) = &~\sum_{\rho\in R}\sum_{n=0}^\infty \left(t^{-k r/2+n}e^{-i \rho(a)-\rho(\mathfrak m)/2\ell } +  t^{k r/2-n}e^{i \rho(a)+\rho(\mathfrak m)/2\ell}\right) \\
&-\sum_{\rho\in R}\sum_{n=0}^\infty \left(t^{-k r/2-1-n}e^{-i \rho(a)+\rho(\mathfrak m)/2\ell }+t^{kr/2+1+n}e^{i \rho(a)-\rho(\mathfrak m)/2\ell}\right)\ ,
\end{split}
\ee
and the one-loop determinant is modified to
\be
Z_{\text{1-loop}}^{\text{chiral}} =\prod_{\rho\in R}\frac{\Gamma\left(-k r/2-i\ell \rho(a)-\rho(\mathfrak{m})/2\right)}{\Gamma\left(1+k r/2+i\ell \rho(a)-\rho(\mathfrak{m})/2\right)}\ .
\ee

\section{\texorpdfstring{Free field realization of $\mathfrak{osp}(1|2)_1$}{Free field}}\label{app:osp12freefield}
The free field representation of $\mathfrak{osp}(1|2)_1$ is given in \cite{Ennes:1996wt}. It consists of scalar field $\phi$, conjugate bosonic fields $(\omega,\chi)$ and a fermionic $bc$ system $(\psi,\overline{\psi})$. The non-vanishing operator product expansions are
\be
\omega(z_1)\chi(z_2)\sim\psi(z_1)\overline{\psi}(z_2)\sim\frac{1}{z_1-z_2},~~~~\phi(z_1)\phi(z_2)\sim-\log(z_1-z_2).
\ee
Their conformal dimensions are $h_\omega=h_{\overline{\psi}}=h_{\partial\phi}=1$ and $h_\chi=h_\psi=0$. In terms of the free fields, the $\mathfrak{osp}(1|2)_1$ currents are written as
\bea
J_+&=\omega,\\
J_-&=-\omega\chi^2+i\sqrt{5}\chi\partial\phi-\chi\psi\overline{\psi}+\partial\chi+2\psi\partial\psi,\\
H&=-\omega\chi+i\frac{\sqrt{5}}{2}\partial\phi-\frac12\psi\overline{\psi},\\
j_+&=\overline{\psi}+\omega\psi,\\
j_-&=-\chi(\overline{\psi}+\omega\psi)+i\sqrt{5}\psi\partial\phi+3\partial\psi.
\eea
The Sugawara energy-momentum tensor is
\be
T=\omega\partial\chi-\overline{\psi}\partial\psi-\frac12(\partial\phi)^2+\frac i2\alpha_0\partial^2\phi.
\ee
Here $\alpha_0$ is the background charge of the Coulomb-gas formalism. We fix the value as
\be
\alpha_0=-\frac{1}{\sqrt{5}}.
\ee

We denote the Virasoro primary field associated with the state $|j,m\ra$ as $\Phi^j_m$. Let us consider the field associated with the highest weight state $\Phi^j_j$. The OPE of $\Phi^j_j$ with $j_+$ or $J_+$ should vanish, and the charge of $\Phi^j_j$ under $H$ and $L_0$ is $j$ and $\frac{j(2j+1)}{5}$. There are two combinations of free fields satisfying this. The first one is
\be
\Phi^j_j=e^{-2ij\alpha_0\phi},
\ee
and by acting with the lowering operators,
\be
\Phi^{j}_{m}=\begin{cases}
\chi^{j-m}e^{-2ij\alpha_{0}\phi} & \text{if }j-m\in \mathbb{Z}, \\
\chi^{j-m-1/2}\psi e^{-2ij\alpha_{0}\phi}  & \text{if }j-m\in \mathbb{Z}+\frac{1}{2}. 
\end{cases}
\ee
The second representation is
\be
\tilde{\Phi}^{j}_{j}=w^{2j-2}e^{2i(j-2)\alpha_{0}\phi}.
\ee
The $j_-$ and $J_-$ actions are rather complicated. We only show $\tilde{\Phi}^{\frac12}_{0}$, and this is the only one we need for our purpose.
\be
\tilde{\Phi}^{\frac{1}{2}}_{0}(z)=(-\overline{\psi}(z)\omega^{-2}(z)+2\omega^{-1}(z)\psi(z))e^{-3i\alpha_{0}\phi}(z).
\ee
Note that the form of the identity field $\tilde{\Phi}^0_0=\tilde{I}$ is
\be
\tilde{I}=\omega^{-2}e^{-4i\alpha_0\phi}
\ee
in the second representation. This expression fixes the charge asymmetry, giving a series of selection rules for non-zero correlators. For an expectation value $\la\prod_i O_i\ra$ with $O_i=\omega^{n_i}\chi^{m_i}e^{i\alpha_i \phi}$ to be non-zero, it should satisfy following conditions:
\be
\sum_i n_i-\sum_i m_i=-2,~~~~\sum_i\alpha_i=-4\alpha_0.\label{osp21 selection}
\ee
The fulfillment of these selection rules is achieved by the insertion of screening charge operators $Q$, which introduces an integral
\be
Q=\oint dz~\left(\overline{\psi}(z)-w(z)\psi(z)\right)e^{i\alpha_{0}\phi(z)}.
\ee

Let us consider the 4-point function of $\Phi^{\frac12}_m$, of conformal dimension $h=\overline{h}=\frac15$,
\be
\mathbb{F}_{a_1 a_2 a_3 a_4,b_1 b_2 b_3 b_4}(z_i,\overline{z}_i)=\la\Phi^{\frac12}_{a_1,b_1}(z_1,\overline{z}_1)\Phi^{\frac12}_{a_2,b_2}(z_2,\overline{z}_2)\Phi^{\frac12}_{a_3,b_3}(z_3,\overline{z}_3)\tilde{\Phi}^{\frac12}_{a_4,b_4}(z_4,\overline{z}_4)Q^2\ra.\label{osp 4pt}
\ee
In the following, we consider the limit $z_2\rightarrow0$, $z_3\rightarrow1$ and $z_4\rightarrow\infty$ and denote $z_1=z$. We assume that $z$ is real-valued in $(0,1)$ for the calculation. For the integral of the screening charge, each integral contour can be shrunk into either $[0,z]$ or $[1,\infty)$. Therefore, there are $n+1$ possibilities for choosing the integral contour when the correlator contains $n$ screening charges $Q^n$. We label them by $\alpha$, where $0\leq\alpha-1\leq2$ is the number of screening charges in $[1,\infty)$. The four-point function is decomposed into holomorphic and anti-holomorphic blocks,
\be
\mathbb{F}_{a_1 a_2 a_3 a_4,b_1 b_2 b_3 b_4}(z,\overline{z})=\sum_{\alpha=1}^3 X_\alpha F_{\alpha,a_1 a_2 a_3 a_4}(z)\overline{F}_{\alpha,b_1 b_2 b_3 b_4}(\overline{z}).
\ee
The coefficients $X_\alpha$ are determined from the monodromy,
\bea
X_\alpha&=\prod_{i=1}^{3-\alpha}s(-\frac25 i)\prod_{j=0}^{2-\alpha}\frac{s(-\frac15-\frac25 j)s(\frac45-\frac25 j)}{s(\frac35-\frac25(2-\alpha+j))}\prod_{k=1}^{\alpha-1}s(-\frac25 k)\prod_{l=0}^{\alpha-2}\frac{s(\frac75-\frac25 l)s(\frac45-\frac25 l)}{s(\frac75-\frac25(l+\alpha-4))},
\eea
where $s(x)\equiv \sin(\pi x)$. Plugging in $\alpha=1,2$ and $3$,
\be
X_1=-\frac{5}{32}(1+\sqrt{5}),~~~~X_2=\frac{5}{16},~~~~X_3=0.
\ee
Since $X_3=0$, we only compute $F_{1,a_1 a_2 a_3 a_4}(z)$ and $F_{2,a_1 a_2 a_3 a_4}(z)$.\footnote{The physical reason for $X_3$ to be zero comes from the affine fusion rule. When there are $\alpha-1$ screening charges in $[1,\infty)$, the behavior of conformal block in the limit $z\rightarrow0$ is
\be
F_{\alpha,a_1 a_2 a_3 a_4}\sim z^{h_{j_\alpha}-h_{j_1}-h_{j_2}},
\ee
where $j_\alpha$ is the isospin of the s-channel intermediate state, depending on $\alpha$ as
\be
j_\alpha=j_1+j_2+\frac{\alpha-3}{2}.
\ee
For \eqref{osp 4pt}, when $\alpha=1,2,3$, the internal state corresponds to the vacuum state, the $j=\frac12$ state, and the $j=1$ state, respectively. However, the affine fusion rule \eqref{osp12 fusion} forbids $\alpha=3$.}

Let us construct a single holomorphic function $F_\alpha$ from the rank-4 tensor $F_{\alpha,a_1 a_2 a_3 a_4}$ in the same way we have done in \ref{subsec:osp12};
\bea
F_\alpha&=F_{\alpha,0000}+F_{\alpha,0+0-}-F_{\alpha,0-0+}+F_{\alpha,+0-0}-F_{\alpha,-0+0}-F_{\alpha,++--}-F_{\alpha,--++}\\
&~~~~+F_{\alpha,+--+}+F_{\alpha,-++-}.
\eea
Here we used shorthand notation $\pm$ for $\pm\frac12$. Due to the conformal symmetry, $F_{a_1 a_2 a_3 a_4}(z)$ is the same as $F_{a_3 a_4 a_1 a_2}(z)$ up to a sign, which is determined by the statistics of fields. Therefore, we can simplify $F_\alpha$,
\be
F_\alpha=F_{\alpha,0000}-2F_{\alpha,0-0+}+2F_{\alpha,+0-0}-2F_{\alpha,--++}+2F_{\alpha,+--+}.\label{osp Fa}
\ee
Let us first compute $F_{\alpha,--++}$. It corresponds to
\bea
\oint d\tau_1\oint d\tau_2~ {\big\la}&\chi(z)e^{-i\alpha_0\phi(z)}\chi(0)e^{-i\alpha_0\phi(0)}e^{-i\alpha_0\phi(1)}\omega^{-1}(\infty)e^{-3i\alpha_0\phi(\infty)}\\
&\times(\overline{\psi}(\tau_1)-\omega(\tau_1)\psi(\tau_1))e^{i\alpha_0\phi(\tau_1)}(\overline{\psi}(\tau_2)-\omega(\tau_2)\psi(\tau_2))e^{i\alpha_0\phi(\tau_2)}\big\ra.
\eea
The integrand can be decomposed into the $\phi$ part and the remaining part. The $\phi$ part is
\bea
\la& e^{-i\alpha_0\phi(z)}e^{-i\alpha_0\phi(0)}e^{-i\alpha_0\phi(1)}e^{-3i\alpha_0\phi(\infty)}e^{i\alpha_0\phi(\tau_1)}e^{i\alpha_0\phi(\tau_2)}\ra\\
&=z^\frac15 (1-z)^\frac15 \tau_1^{-\frac15}|\tau_1-z|^{-\frac15}|\tau_1-1|^{-\frac15} \tau_2^{-\frac15}|\tau_2-z|^{-\frac15}|\tau_2-1|^{-\frac15}|\tau_1-\tau_2|^\frac15 e^{-4i\alpha_0\phi(\infty)}.
\eea
Here the equality holds up to a diverging term. Combined with the diverging term of the remaining parts, it will give the expected diverging behavior in the end. For the remaining $\chi,\omega$ and $\psi$ parts, the first selection rule \eqref{osp21 selection} determines which terms of $Q^2$ contribute: 
\bea
\la & \chi(z)\chi(0)\omega^{-1}(\infty)(-\overline{\psi}(\tau_1)\omega(\tau_2)\psi(\tau_2)-\omega(\tau_1)\psi(\tau_1)\overline{\psi}(\tau_2))\ra\\
&=-\la\chi(z)\chi(0)\omega^{-1}(\infty)\omega(\tau_2)\ra \la \overline{\psi}(\tau_1)\psi(\tau_2)\ra-\la\chi(z)\chi(0)\omega^{-1}(\infty)\omega(\tau_1)\ra \la \psi(\tau_1)\overline{\psi}(\tau_2)\ra\\
&=\left(-\frac{1}{\tau_1-\tau_2}\right)\left(-\frac{1}{\tau_2-z}-\frac{1}{\tau_2}-\frac{1}{\tau_1-z}-\frac{1}{\tau_1}\right)\omega^{-2}(\infty).
\eea
Combining the two parts, the operator at infinity becomes an identity $\tilde{I}(\infty)=\omega^{-2}(\infty)e^{-4i\alpha_0\phi(\infty)}$.

The $\phi$ part is common in all five terms in \eqref{osp Fa}. The remaining part in $F_{\alpha,+--+}$ can be calculated in similar way as that of $F_{\alpha,--++}$,
\bea
\left(-\frac{1}{\tau_1-\tau_2}\right)\left(-\frac{1}{\tau_2-1}-\frac{1}{\tau_2}-\frac{1}{\tau_1-1}-\frac{1}{\tau_1}\right)\omega^{-2}(\infty).
\eea
For $F_{\alpha,0000}$, the remaining part satisfying \eqref{osp21 selection} is
\begin{align}
\la& \psi(z)\psi(0)\psi(1)(-\overline{\psi}(\infty)\omega^{-2}(\infty))\overline{\psi}(\tau_1)\overline{\psi}(\tau_2) \ra\\
&=\Bigg(\frac{1}{(z-\tau_1)\tau_2}-\frac{1}{(z-\tau_2)\tau_1}+\frac{1}{(z-\tau_1)(1-\tau_2)}-\frac{1}{(1-\tau_1)(z-\tau_2)}+\frac{1}{\tau_1(1-\tau_2)}-\frac{1}{\tau_2(1-\tau_1)}\Bigg)\omega^{-2}(\infty).\nonumber
\end{align}
For $F_{\alpha,0-0+}$, the remaining part is
\be
\la\psi(z)\psi(1)\overline{\psi}(\tau_1)\overline{\psi}(\tau_2)\ra\la\chi(0)\omega^{-1}(\infty)\ra=-\left(\frac{1}{(z-\tau_2)(1-\tau_1)}-\frac{1}{(z-\tau_1)(1-\tau_2)}\right)\omega^{-2}(\infty),
\ee
and for $F_{\alpha,+0-0}$,
\begin{align}
    \la&\psi(0)\chi(1)(-\overline{\psi}\omega^{-2}(\infty)+2\omega^{-1}\psi(\infty))(\overline{\psi}(\tau_1)-\omega\psi(\tau_1))(\overline{\psi}(\tau_2)-\omega\psi(\tau_2))\ra\nonumber\\
    &=\left[\frac{1}{1-\tau_2}\left(-\frac{1}{\tau_1-\tau_2}+\frac{1}{\tau_1}\right)+\frac{1}{1-\tau_1}\left(-\frac{1}{\tau_1-\tau_2}-\frac{1}{\tau_2}\right)\right]\omega^{-2}(\infty).
\end{align}
In total, the conformal blocks are a summation of terms in the following form;
\begin{align}
I(a,&b,c;d,e,f;g;z)\\
    &\equiv z^{\frac15}(1-z)^{\frac15}\oint d\tau_{1}\oint d\tau_{2}~
    |\tau_{1}|^{-a}|\tau_{1}-z|^{-b}|\tau_{1}-1|^{-c}|\tau_{2}|^{-d}|\tau_{2}-z|^{-e}|\tau_{2}-1|^{-f}
    |\tau_{1}-\tau_{2}|^{-g}.\nonumber\label{osp bb}
\end{align}
We are now in a position to compute $F_\alpha$ as a holomorphic function about $z$.
\paragraph{\texorpdfstring{$\mathbf{\alpha=2}$}{alpha=2}} We start with $\alpha=2$, which is the simpler case. When $\alpha=2$, the integral contour for $\tau_1$ shrinks into $[1,\infty)$ and integral contour for $\tau_2$ shrinks into $[0,z]$. Then the building block \eqref{osp bb} is
\begin{align}
I&(a,b,c;d,e,f;g;z)|_{\alpha=2}\\
    &= z^{\frac15}(1-z)^{\frac15}\int_1^\infty  d\tau_{1}\int_0^z d\tau_{2}~
    \tau_{1}^{-a}(\tau_{1}-z)^{-b}(\tau_{1}-1)^{-c}\tau_{2}^{-d}(z-\tau_{2})^{-e}(1-\tau_{2})^{-f}
    (\tau_{1}-\tau_{2})^{-g}.\nonumber
\end{align}
To evaluate the integral, we use the integral representation of the beta function,\footnote{The defining integral diverges when $\mathrm{Re}(a)\leq0$ or $\mathrm{Re}(b)\leq0$. Though the physical origin of such divergence is the UV divergence arising when the screening charges come closer to $0,\ 1,\ z$ and $\infty$ or themselves, we regulate the divergence by analytic continuation as usual in QFT.}
\begin{equation}
    \int _{0}^{1}du~ u^{a-1}(1-u)^{b-1}= \frac{\Gamma(a)\Gamma(b)}{\Gamma(a+b)}=B(a,b).
\end{equation} 
The building block after the change of variable $\tau_{1}\rightarrow \frac{1}{\tau_{1}}$ and $\tau_{2}\rightarrow z\tau_{2}$ is,
\begin{align}
    I&(a,b,c;d,e,f;g;z)|_{\alpha=2}\nonumber\\
        &=(1-z)^{1/5}\sum_{l,m,n=0}^{\infty}\frac{1}{l!m!n!}(b)_{l}(f)_{m}(g)_{n}z^{6/5-d-e+l+m+n}\nonumber\\
        &~~~~~~\times B(-1+a+b+c+g+l+n,1-c)B(1-d+m+n,1-e),
\end{align}
where the Pochhammer symbol is defined as
\be
(a)_n\equiv a(a+1)\cdots(a+n-1)=\frac{\Gamma(a+n)}{\Gamma(a)}.
\ee
Then the holomorphic function $F_2$ is
\begin{align}
    F_2&=F_{2,0000}-2F_{2,--++}+2F_{2,+--+}-2F_{2,0-0+}+2F_{2,+0-0}\nonumber\\
    &=-(1-z)^{-\frac25}z^{-\frac15}\frac{6\Gamma(-\frac15)\Gamma(\frac25)\Gamma(\frac45)^2}{\Gamma(\frac35)\Gamma(\frac65)}~_{2}F_{1}\left(-\frac25,-\frac35;\frac65;z\right).
\end{align}
We checked this identity up to $\CO(z^{10})$ order, as a $z$-Laurent series.
\paragraph{\texorpdfstring{$\mathbf{\alpha=1}$}{alpha=1}} When $\alpha=1$, both integral coutours shrink into $[0,z]$. The integral variables are ordered; therefore, the building block is
\begin{align}
    I&(a,b,c;d,e,f;g;z)|_{\alpha=1}\\
    &=z^{\frac15}(1-z)^{\frac15}\int_0^z d\tau_{1}\int_0^{\tau_1} d\tau_{2}~
    \tau_{1}^{-a}(z-\tau_{1})^{-b}(1-\tau_{1})^{-c}\tau_{2}^{-d}(z-\tau_{2})^{-e}(1-\tau_{2})^{-f}
    (\tau_{1}-\tau_{2})^{-g}.\nonumber
\end{align}
We evaluate the integral using the integral representation of the hypergeometric function,\footnote{The integral converges only when $\mathrm{Re}(c)>\mathrm{Re}(b)>0$, but we do analytic continuation to the entire complex plane except for the poles.}
\be
    B(b,c-b)\ _{2}F_{1}(a,b;c;z)=\int_{0}^{1}du\ u^{b-1}(1-u)^{c-b-1}(1-zu)^{-a}.
\ee

After the change of variable $\tau_2\rightarrow\tau_1\tau_2$ and $\tau_1\rightarrow z\tau_1$,
\begin{align}
    I&(a,b,c;d,e,f;g;z)|_{\alpha=1}\nonumber\\
    &=(1-z)^{1/5}\sum_{m,n=0}^{\infty}\frac{1}{m!n!}(c)_{m}(f)_{n}z^{-a-b-d-e-g+m+n+11/5}\nonumber\\
    &~~~~~~\times\ B(-d+n+1,-g+1)\frac{\Gamma(-b+1)\Gamma(-a-d-g+m+n+2)}{\Gamma(-a-b-d-g+m+n+3)}\nonumber\\
    &~~~~~~\times\sum_{k}\frac{1}{k!}\frac{(e)_{k}(-d+n+1)_{k}(-a-d-g+m+n+2)_{k}}{(-d-g+n+2)_{k}(-a-b-d-g+m+n+3)_{k}}.\label{alpha2 bb}
\end{align}
The holomorphic function $F_1$ is
\begin{align}
    F_1=F_{1,0000}-2F_{1,0-0+}+2F_{1,+0-0}-2F_{1,--++}+2F_{1,+--+}.
\end{align}
Even though the general form of infinite sum in \eqref{alpha2 bb} is unknown,\footnote{It is a hypergeometric function $~_3F_2(e,-d+n+1,-a-d-g+m+n+2;-d-g+n+2,-a-b-d-g+m+n+3;z)|_{z=1}$.} we can check numerically that
\be
F_1=(1-z)^{-\frac25}z^{-\frac25}6\sqrt{\frac{2}{1+\sqrt{5}}}\sqrt{\frac{\Gamma(-\frac45)\Gamma(\frac15)\Gamma(\frac75)\Gamma(\frac65)}{\Gamma(\frac95)\Gamma(\frac45)\Gamma(-\frac25)\Gamma(-\frac15)}}\frac{\Gamma(-\frac15)\Gamma(\frac25)\Gamma(\frac45)^2}{\Gamma(\frac35)\Gamma(\frac65)}~_2F_1\left(-\frac35,-\frac45;\frac45;z\right),
\ee
up to an overall phase. We have checked that these agree as $z$-series up to $\CO(z^{10})$, with numerical precision $\CO(10^{-10})$.

We now compute the entire 4-point correlator, after contracting the holomorphic and anti-holomorphic indices by the rank-4 invariant tensor $g$,
\be
G\equiv\mathbb{F}_{a_1 a_2 a_3 a_4,b_1 b_2 b_3 b_4}g^{a_1 a_3}g^{a_2 a_4}g^{b_1 b_3}g^{b_2 b_4}=X_{1}|F_{1}(z)|^{2}+X_{2}|F_{2}(z)|^{2}.
\ee
Then,
\bea
G&=|1-z|^{-\frac45}|z|^{-\frac25}\frac{45}{4}\left(\frac{\Gamma(-\frac15)\Gamma(\frac25)\Gamma(\frac45)^2}{\Gamma(\frac35)\Gamma(\frac65)}\right)^2\\
&~~\times\left(|z|^{-\frac25}\frac{\Gamma(-\frac45)\Gamma(\frac15)\Gamma(\frac75)\Gamma(\frac65)}{\Gamma(\frac95)\Gamma(\frac45)\Gamma(-\frac25)\Gamma(-\frac15)}\left|_2F_1\left(-\frac35,-\frac45;\frac45;z\right)\right|^2+\left|_{2}F_{1}\left(-\frac25,-\frac35;\frac65;z\right)\right|^2\right).
\eea
The partition function \eqref{eq:kpartition}, on the deformed background by $k=1$ reproduces $G$ up to an overall prefactor;
\be
Z^{(1)}=-|1-z|^{\frac45}\frac{4}{81}\frac{\Gamma(\frac65)\Gamma(-\frac25)^2}{\Gamma(\frac25)^2\Gamma(\frac45)^5} G.
\ee

\section{Hypergeometric identities}\label{app:hypergeometric}
In this appendix, we provide a term-by-term proof of identities involving hypergeometric functions. The equation \eqref{osp12 F1} says that
\bea
_2F_1\left(-\frac35,-\frac45;\frac45;z\right)=~_2F_1\left(-\frac35,\frac65;\frac45;z\right)+~_2F_1\left(\frac25,\frac15;\frac45;z\right)-~_2F_1\left(\frac75,-\frac45;\frac45;z\right).
\eea
When $|z|<1$, the RHS is defined as a $z$-series,
\bea
\text{RHS}=\sum_{n=0}^{\infty}\frac{z^n}{n!(\frac45)_n}\Bigg[\left(-\frac35\right)_n\left(-\frac45+2\right)_n+\left(-\frac35+1\right)_n\left(-\frac45+1\right)_n-\left(-\frac35+2\right)_n\left(-\frac45\right)_n\Bigg]
\eea
We use the following property of the Pochhammer symbol,
\be
\frac{(a+r)_s}{(a)_s}=\frac{(a+s)_r}{(a)_r},
\ee
which can be directly derived from the definition of the Pochhammer symbol. Then,
\be
\text{RHS}=\sum_{n=0}^{\infty}\frac{(-\frac35)_n(-\frac45)_n}{n!(\frac45)_n}z^n\Bigg[\frac{(-\frac45+n)_2}{(-\frac45)_2}+\frac{(-\frac45+n)_1(-\frac35+n)_1}{(-\frac45)_1(-\frac35)_1}-\frac{(-\frac35+n)_2}{(-\frac35)_2}\Bigg],
\ee
and the term inside the square bracket evaluates to 1. Therefore
\be
\text{RHS}=\sum_{n=0}^{\infty}\frac{(-\frac35)_n(-\frac45)_n}{n!(\frac45)_n}z^n=~_2F_1\left(-\frac35,-\frac45;\frac45;z\right).
\ee
Let us do one more example; the hypergeomtric identity \eqref{G2 F1} says that,
\bea
_{2}F_{1}\Big(-\frac{6}{5},-\frac{8}{5};\frac{3}{5};z\Big)&=-~_{2}F_{1}\Big(-\frac{6}{5},\frac{7}{5};\frac{3}{5};z\Big)+\frac{27}{7}~_{2}F_{1}\Big(-\frac{1}{5},\frac{2}{5};\frac{3}{5};z\Big)\\
&~~~~-2~_{2}F_{1}\Big(\frac{4}{5},-\frac{3}{5};\frac{3}{5};z\Big)+\frac17~_{2}F_{1}\Big(\frac{9}{5},-\frac{8}{5};\frac{3}{5};z\Big).
\eea
When $|z|<1$, the RHS is defined as a $z$-series,
\bea
\text{RHS}=\sum_{n=0}^{\infty}\frac{z^{n}}{n!(\frac35)_n}\Bigg[&-\left(-\frac65\right)_n\left(-\frac85+3\right)_n+\frac{27}{7}\left(-\frac65+1\right)_n\left(-\frac85+2\right)_n\\
&~~-2\left(-\frac65+2\right)_n\left(-\frac85+1\right)_n+\frac17\left(-\frac65+3\right)_n\left(-\frac85\right)_n\Bigg].
\eea
Then,
\bea
\text{RHS}=\sum_{n=0}^{\infty}\frac{(-\frac65)_n(-\frac85)_n}{n!(\frac35)_n}z^{n}\Bigg[&-\frac{(-\frac85+n)_3}{(-\frac85)_3}+\frac{27}{7} \frac{(-\frac65+n)_1(-\frac85+n)_2}{(-\frac65)_1(-\frac85)_2}\\
&~~ -2\frac{(-\frac65+n)_2(-\frac85+n)_1}{(-\frac65)_2(-\frac85)_1} + \frac17 \frac{(-\frac65+n)_3}{(-\frac65)_3}\Bigg].
\eea
The last term inside the square bracket evaluates to 1. Therefore, the RHS is
\be
\text{RHS}=\sum_{n=0}^{\infty}\frac{(-\frac65)_n(-\frac85)_n}{n!(\frac35)_n}z^{n}=~_{2}F_{1}\Big(-\frac{6}{5},-\frac{8}{5};\frac{3}{5};z\Big).
\ee
The other identities, \eqref{osp12 F2}, \eqref{G2 F2}, \eqref{F4 F1} and \eqref{F4 F2} can be also proved term-by-term, via the same logic.

\section{\texorpdfstring{$\mathfrak{osp}(1|4)$}{osp(1|4)} invariant tensors}\label{app:osp14tensors}
In this appendix, we will explain the construction of invariant tensors of $\mathfrak{osp}(1|4)$ following \cite{Lehrer:2014} and \cite{Lehrer:2015}.

\subsection{Basis for $\mathbf{5}$ and $\mathbf{10}$}
We use a homogeneous basis $\{e_{a}\}$, $a=1,\cdots ,5$ of the (parity-reversed) defining representation $\mathbf{5}\cong\mathbb{C}^{4|1}$ with parities $p(a)=\{0,0,1,0,0\}$ and
\begin{equation}\label{eq:g5}
    g=
    \begin{pmatrix}
        0&0&0&0&1\\
        0&0&0&-1&0\\
        0&0&1&0&0\\
        0&1&0&0&0\\
        -1&0&0&0&0
    \end{pmatrix}.
\end{equation} 
For homogeneous vectors, the graded flip is
\begin{equation}
    \tau(v\otimes w)=(-1)^{p(v)p(w)}w\otimes v.
\end{equation} 
The adjacent flips define the action of the ordinary symmetric group $S_{n}$ on $(\mathbb{C}^{4|1})^{\otimes n}$, and hence the (anti-)symmetrization.
For the case of two indices, let
\begin{equation}
    [ab]:=e_{a}\otimes e_{b}-\tau(e_a\otimes e_{b})
\end{equation} 
denotes the graded antisymmetrization.

We can decompose $\mathbf{5}\otimes \mathbf{5}$ into three parts: the traceless part, the graded antisymmetric product corresponding to $\mathbf{10}$, the trace part corresponding to $\mathbf{1}$, and the graded symmetric product corresponding to $\mathbf{14}$.

For $\mathbf{10}$, choose the basis $w_{A}$, $A=1,\cdots ,10$ as follows:
\begin{center}
\begin{tabular}{ccl@{\qquad}ccl}
\hline
$A$&$p(A)$&$w_A$&$A$&$p(A)$&$w_A$\\\hline
1&0&$[12]$&6&0&$[25]$\\
2&1&$[13]$&7&0&$[33]-[15]$\\
3&0&$[14]$&8&1&$[34]$\\
4&1&$[23]$&9&1&$[35]$\\
5&0&$[15]+[24]$&10&0&$[45]$\\\hline
\end{tabular}
\end{center}
We introduce a Clebsch-Gordan tensor $E$
\begin{equation}
    w_A=\sum_{a,b}E\indices{_{A}^{ab}}e_a\otimes e_b.\label{eq:E}
\end{equation}
whose components can be read directly from the table.
The metric of $\mathbf{10}$ is induced by the projecting the tensor product bilinear form $\left< e_{a}\otimes e_{b},e_{c}\otimes e_{d} \right>$ through $E$ i.e.
\begin{equation}
    (g_{10})_{AB}=\sum _{a,b,c,d}E\indices{_{A}^{ab}}E\indices{_{B}^{cd}}(-1)^{p(b)p(c)}g_{ac}g_{bd}.
\end{equation}

\subsection{One $\mathbf{10}$ and Three $\mathbf{5}$: Super Pfaffian}\label{app:10555}
Replacing the $\mathbf{10}$ index with its embedding into $\mathbf{5}\otimes\mathbf{5}$, we have five $\mathbf{5}$ indices.
\begin{equation}
    (A,b,c,d)\mapsto (e,f,b,c,d)
\end{equation} 
One cannot pair all five indices by the product of a two-index metric $g$.
The extra degree-five invaraint is supplied by the super Pfaffian $\varepsilon$ \cite{Lehrer:2015}, which satisfies
\begin{equation}\label{eq:veAntisym}
    \varepsilon _{\cdots ab\cdots }=-(-1)^{p(a)p(b)}\varepsilon _{\cdots ba\cdots }.
\end{equation} 

Temporarily, let us use canonical $\mathbb{C}^{1|4}$ with the ordinary coordinate $t$ for index $a=3$ and Grassmann coordinates $\theta_{a}$ for index $a=1,2,4,5$.
The invariant quadratic polynomial is
\begin{equation}
    q=t^2+\phi,\qquad \phi=2(\theta_{1}\theta_{5}-\theta_{2}\theta_{4})
\end{equation} 
where the pairing $(1,5),(2,4)$ and the sign comes from \eqref{eq:g5}.
The super Pfaffian in this case is (as in Example 3.7 of \cite{Lehrer:2015})
\begin{equation}
\begin{split}
    \Omega=&q^{\frac{5}{2}}\\
    =&t^{5}+5t^{3}(\theta_{1}\theta_{5}-\theta_{2}\theta_{4})-15t\theta_{1}\theta_{2}\theta_{4}\theta_{5}.
\end{split}
\end{equation} 
The graded symmetric form $\tilde{\varepsilon}$ can be read off from
\begin{equation}
    \Omega(\tilde{v})=\tilde\varepsilon (\tilde{v},\tilde{v},\tilde{v},\tilde{v},\tilde{v}).
\end{equation} 
Writing $\tilde{v}=\sum _{a}\tilde{e}_{a}\tilde{v}^{a}$,
\begin{equation}
    \Omega(\tilde{v})=\sum _{a_{1},\cdots ,a_{5}}(-1)^{\sum _{i<j}\tilde{p}(a_{i})\tilde{p}(a_{j})}\tilde{\varepsilon}_{a_{1}\cdots a_{5}}\tilde{v}^{a_{1}}\cdots \tilde{v}^{a_{5}}. 
\end{equation} 
Switching back to our reversed parity convention by $p(a)=1-\tilde{p}(a)$ we obtain the $\varepsilon$ satisfying \eqref{eq:veAntisym} and normalizing $\varepsilon_{12345}=1$ nontrivial components are
\begin{equation}
    \varepsilon_{12345}=1,\quad \varepsilon _{13335}=2,\quad \varepsilon _{23334}=-2,\quad \varepsilon_{33333}=-8
\end{equation} 
up to flips.

Finally, evaluating $\varepsilon$ on $w_{A}\otimes e_{b}\otimes e_{c}\otimes e_{d}$ we obtain
\begin{equation}
    D^{(0)}_{Abcd}=-\frac{1}{2}\sum _{e,f}E\indices{_{A}^{ef}}\varepsilon _{efbcd}.
\end{equation} 
The coefficient $-1/2$ is fixed by $D^{(0)}_{1345}=-\frac{1}{2}(\varepsilon _{12345}-\varepsilon_{21345})=-1$ for convenience.

\subsection{Two $\mathbf{10}$ and Two $\mathbf{5}$}
Let $T^{Ac}$ be a component of arbitrary vector in $\mathbf{10}\otimes \mathbf{5}$, and again consider the embedding of $\mathbf{10}$ into two $\mathbf{5}$ 
\begin{equation}
    T^{abc}=\sum _{A}E\indices{_{A}^{ab}}T^{Ac}.
\end{equation} 
Among the components that vanish under metric contraction of the last two indices, i.e.
\begin{equation}\label{eq:510MetricCon}
    \sum _{b,c}g_{bc}T^{abc}
\end{equation} 
vanishes for all $a$,
the fully graded alternating part is $\mathbf{10}$, and the rest is $\mathbf{35}$, which is in fact the kernel of full graded antisymmetrization on all three indices.
The \eqref{eq:510MetricCon} transform as $\mathbf{5}$, so we just supply the other two indices with the inverse metric $g^{-1}$.

\paragraph{$\mathbf{10,10,5,5}$}\label{app:101055}
For the external indices $A,B,c,d$ embed $A$ as $(u,v)$ and $B$ as  $(r,s)$.
We now have six fundamental indices, so we choose the following three linearly independent metric pairings
\begin{equation}\label{eq:I101055}
\begin{split}
    (I_{1})_{ABcd}=&(g_{10})_{AB}g_{cd},\\
    (I_{2})_{ABcd}=&\sum _{u,v,r,s}E\indices{_{A}^{uv}}E\indices{_{B}^{rs}}(-1)^{p(v)p(r)+p(c)p(s)}g_{ur}g_{vc}g_{sd},\\
    (I_{3})_{ABcd}=&\sum _{u,v,r,s}E\indices{_{A}^{uv}}E\indices{_{B}^{rs}}(-1)^{p(v)p(r)+p(d)p(s)+p(c)p(d)}g_{ur}g_{vd}g_{sc}.
\end{split}
\end{equation} 
Acting $I_{3}$ isolates $\mathbf{5}$ from $T\in\mathbf{10}\otimes \mathbf{5}$, but its trace is $-10/3$\footnote{The raising convention is
\begin{equation}
    I\indices{^{Ad}_{Bc}}=\sum _{A',d'}(g_{10}^{-1})^{AA'}I_{A'Bcd'}(g^{-1})^{d'd},
\end{equation} 
and the trace is $\mathrm{Tr}~I=\sum _{AA'dd'}(g_{10}^{-1})^{AA'}I_{A'Add'}(g^{-1})^{d'd}.$}.
So normalizing it to have trace $5$ gives
 \begin{equation}
    D^{(2)}=-\frac{3}{2}I_{3}
\end{equation} 
Next, we impose the condtion on linear combination of $I_{1},I_{2}$ and $I_{3}$ to have vanishing antisymmetrication.
Such combination is $4I_{1}+4I_{2}+I_{3}$ with trace $210$.
Normalizing to have trace  $35$ gives
 \begin{equation}
    D^{(1)}=\frac{1}{6}(4I_{1}+4I_{2}+I_{3}).
\end{equation} 
Finally, removing these two sectors from the identity,
\begin{equation}
    D^{(0)}=I_{1}-D^{(1)}-D^{(2)}=\frac{1}{3}I_{1}-\frac{2}{3}I_{2}+\frac{4}{3}I_{3}
\end{equation} 
and its image is the fully alternating traceless $\mathbf{10}$.

In summary,
\begin{equation}
    D^{(0)}=\frac{1}{3}I_{1}-\frac{2}{3}I_{2}+\frac{4}{3}I_{3},\quad
    D^{(1)}=\frac{2}{3}I_{1}+\frac{2}{3}I_{2}+\frac{1}{6}I_{3},\quad
    D^{(2)}=-\frac{3}{2}I_{3}.
\end{equation}

\subsection{Three $\mathbf{10}$ and One $\mathbf{5}$}\label{app:1010105}
The external indices $A,B,C,d$ expand to seven fundamental indices $(u,v),(r,s),(t,w),d$.
The invariant theory generators now require one metric $g$ and one five-index super-Pfaffian tensor $\varepsilon$.
We choose
\begin{equation}\label{eq:I1010105}
\begin{split}
    (I_{1})_{ABCd}=&\sum_{u,v,r,s,t,w}E\indices{_{A}^{uv}}E\indices{_{B}^{rs}}E\indices{_{C}^{tw}}(-1)^{p(v)p(r)}g_{ur}\varepsilon _{vstwd},\\
    (I_{2})_{ABCd}=&\sum_{u,v,r,s,t,w}E\indices{_{A}^{uv}}E\indices{_{B}^{rs}}E\indices{_{C}^{tw}}(-1)^{p(t)(p(v)+pv(r)+p(s))}g_{ut}\varepsilon_{vrswd},\\
    (I_{3})_{ABCd}=&\sum_{u,v,r,s,t,w}E\indices{_{A}^{uv}}E\indices{_{B}^{rs}}E\indices{_{C}^{tw}}(-1)^{p(d)(p(v)+p(r)+p(s)+p(t)+p(w))}g_{ud}\varepsilon _{vrstw}.
\end{split}
\end{equation} 

First, under flipping $B\leftrightarrow C$, we see that
\begin{equation}
    \tau_{23}I_{1}=I_{2},\quad
    \tau_{23}I_{2}=I_{1},\quad
    \tau_{23}I_{3}=I_{3}.
\end{equation} 
Therefore, $I_{1}-I_{2}$ is the antisymmetric, which corresponds to $\mathbf{35}$ in $\mathbf{10}\otimes \mathbf{10}$.
The symmetric sectors are spanned by $I_{1}+I_{2}$ and $I_{3}$ and contain $\mathbf{10}$ and $\mathbf{5}$.

Next, under contraction of $v$(second index from $A$) and $d$ by $g^{-1}$. Let's denote this expression $\hat{C}_{14}$.
Applying this to \eqref{eq:I1010105} we get
\begin{equation}
    \hat{C}_{14}I_{1}=\hat{C}_{14}I_{2}=-\frac{5}{4}\hat{C}_{14}I_{3}\neq0.
\end{equation} 
So the symmetric and ``traceless'' part is $I_{1}+I_{2}+\frac{5}{2}I_{3}$ which corresponds to $\mathbf{10}$ and the symmetric ``trace'' part is $I_{3}$ corresponding to $\mathbf{5}$.

To fix the normalization, let's consider the $z\rightarrow 0$ limit of the conformal block $F_{1}$ whose internal channel in this OPE is $\mathbf{5}$.
In the OPE, the leading power is $h_{\mathbf{5}}-2h_{\mathbf{10}}=-\frac{4}{7}$:
\begin{equation}
    (\phi_{\mathbf{10}})_{A}(z)(\phi_{\mathbf{10}})_{B}(0)|_{\mathbf{5}}=z^{-\frac{4}{7}}\sum _{e}C\indices{_{AB}^{e}}((\phi_{\mathbf{5}})_{e}(0)+\mathcal{O}(z)).
\end{equation} 
Then, we introduce the quadratic Casimir $\mathcal{C}_{2}^{\mathbf{10}}$ acting on first two $\mathbf{10}$, made out of $\mathfrak{osp}(1|4)$ generator $t_{\mu}$ on $\mathbf{10}$.
The generators act on the product as
\begin{equation}
    w_{A}\otimes w_{B}\mapsto (t_{\mu}w_{A})\otimes w_{B}+(-1)^{p(t_{\mu})p(w_{A})}w_{A}\otimes (t_{\mu}w_{B}).
\end{equation} 
The OPE tensor $C\indices{_{AB}^{e}}$ maps the combined action on $\mathbf{10}\otimes \mathbf{10}$ to the action on $\mathbf{5}$.
So for the quadratic Casimir,
\begin{equation}
    \sum _{A',B'}(\mathcal{C}_{2}^{\mathbf{10}})\indices{^{A'B'}_{AB}}C\indices{_{A'B'}^{e}}=\sum _{f}C\indices{_{AB}^{f}}(\mathcal{C}_{2}^{\mathbf{5}})\indices{^{e}_{f}}.
\end{equation} 
The Casimir eigenvalue of $\mathbf{5}$ is 2 hence the OPE requires
\begin{equation}
    \mathcal{C}_{2}^{\mathbf{10}}\left( \lim_{z \to 0} z^{\frac{4}{7}}F_{1} \right)=2\left( \lim_{z \to 0} z^{\frac{4}{7}}F_{1}(z) \right).
\end{equation}
Applying $\mathcal{C}_{2}^{\mathbf{10}}$ to \eqref{eq:I1010105} gives
\begin{equation}
    \mathcal{C}_{2}^{\mathbf{10}}I_{1}=3I_{1},\quad
    \mathcal{C}_{2}^{\mathbf{10}}I_{2}=\frac{3}{2}I_{1}+\frac{7}{2}I_{2}-\frac{5}{4}I_{3},\quad
    \mathcal{C}_{2}^{\mathbf{10}}I_{3}=3I_{1}-3I_{2}+\frac{9}{2}I_{3}.
\end{equation} 
The OPE requirement on $\sum_{p}D^{(p)}$ gives two constraints, and we can fix relative coefficients.
As a result, we obtain
\begin{equation}
    D^{(0)}=\frac{1}{8}\left( I_{1}+I_{2}+\frac{5}{2}I_{3} \right),\quad
    D^{(1)}=\frac{1}{4}(I_{1}-I_{2}),\quad
    D^{(2)}=-\frac{3}{8}I_{3}.
\end{equation} 

\subsection{Four $\mathbf{10}$}\label{app:10101010}
Expand four $W$ indices as
\begin{equation}
    A\leftrightarrow (a_{1},a_{2}),\quad B\leftrightarrow (a_{3},a_{4}),\quad
    C\leftrightarrow (a_{5},a_{6}),\quad D\leftrightarrow (a_{7},a_{8}).
\end{equation} 
Consider the exchange of the two whole $\mathbf{10}$ factors.
For example, exchangeing $A$ and  $D$ has sign
 \begin{equation}
     (-1)^{(p(a_{1})+p(a_{2}))(p(a_{7})+p(a_{8}))}=(-1)^{p(A)p(D)}.
\end{equation} 
We decompose the product $\mathbf{10}\otimes \mathbf{10}$ into symmetric sector
\begin{equation}
    \mathbf{1}\oplus \mathbf{5}\oplus \mathbf{10}\oplus \mathbf{35'}
\end{equation} 
and the alternating sector
\begin{equation}
    \mathbf{14}\oplus \mathbf{35}.
\end{equation} 

We construct six tensors by pairing four metrics
\begin{equation}
\begin{split}
    (I_{j})_{ABCD}=
    &\sum_{a_{1},\cdots ,a_{8}}E\indices{_{A}^{a_{1}a_{2}}}E\indices{_{B}^{a_{3}a_{4}}}E\indices{_{C}^{a_{5}a_{6}}}E\indices{_{D}^{a_{7}a_{8}}}\\
    &\times (-1)^{\sum_{r<s,\pi_{j}(r)>\pi_{j}(s)}p(a_{\pi_{j}(r)})p(a_{\pi_{j}(s)})}\prod_{k=1}^{4}g_{a_{\pi_{j}}(2k-1),a_{\pi_{j}}(2k)}.
\end{split}
\end{equation} 
where the pairings of $\mathbf{5}$ indices are denoted using the ordered list $\pi_{j}$:
\begin{equation}
    \setlength{\arraycolsep}{8pt}
    \renewcommand{\arraystretch}{1.15}
    \begin{array}{c|c}\hline
        j & \text{ordered pairings }\pi_{j}\\\hline
        1 & (1,3),(2,4),(5,7),(6,8)\\
        2 & (1,3),(2,5),(4,7),(6,8)\\
        3 & (1,3),(2,7),(4,5),(6,8)\\
        4 & (1,5),(2,6),(3,7),(4,8)\\
        5 & (1,5),(2,7),(3,6),(4,8)\\
        6 & (1,7),(2,8),(3,5),(4,6)\\\hline
    \end{array}
\end{equation} 

The raising convention is
\begin{equation}\label{eq:raising10}
    (D^{(p)})\indices{^{AD}_{BC}}=\sum _{A',D'}(g_{\mathbf{10}}^{-1})^{AA'}D^{(p)}_{A'BCD'}(g_{\mathbf{10}}^{-1})^{D'D}.
\end{equation} 

The singlet is fixed first.
\begin{equation}
    D^{(0)}=\frac{1}{2}I_{6}=\frac{1}{2}g_{AD}g_{BC}.
\end{equation} 
Here, we can use the matrix trace prescription to fix normalizations of $D^{(p)}$.

To distinguish other channels, we use the quadratic Casimir $\mathcal{C}_{2}^{\mathbf{10}}$ acting on first and the last $\mathbf{10}$ indices $A,D$.
The Casimir Eigenvalues in the symmetric and alternating sectors are as follows:
\begin{equation}
\setlength{\arraycolsep}{8pt}
\renewcommand{\arraystretch}{1.15}
\begin{array}{clcc}
    \hline
    p & R^{(p)} & \text{graded exchange} & C_{2}\\\hline
    0 & \mathbf{1} & + & 0\\
    1 & \mathbf{5} & + & 2\\
    2 & \mathbf{10} & + & 3\\
    3 & \mathbf{14} & - & 5\\
    4 & \mathbf{35} & - & 6\\
    5 & \mathbf{35'} & + & 8\\\hline
\end{array}
\end{equation} 
Then the projectors are (here, all tensors are those with indices raised by \eqref{eq:raising10}.)
\begin{equation}\label{eq:projector10}
\begin{split}
    P^{(0)}=&\frac{1}{2}I_{6},\\
    P^{(1)}=&\frac{1}{6}(\mathcal{C}_{2}^{\mathbf{10}}-3)(\mathcal{C}_{2}^{\mathbf{10}}-8)(\mathcal S-P^{(0)})\\
    P^{(2)}=&-\frac{1}{5}(\mathcal{C}_{2}^{\mathbf{10}}-2)(\mathcal{C}_{2}^{\mathbf{10}}-8)(\mathcal S-P^{(0)}),\\
    P^{(5)}=&\frac{1}{30}(\mathcal{C}_{2}^{\mathbf{10}}-2)(\mathcal{C}_{2}^{\mathbf{10}}-3)(\mathcal S-P^{(0)}),\\
    P^{(3)}=&(6-\mathcal{C}_{2}^{\mathbf{10}})\mathcal A,\qquad P^{(4)}=(\mathcal{C}_{2}^{\mathbf{10}}-5)\mathcal A.
\end{split}
\end{equation} 
where $\mathcal S(\mathcal A)$ denotes (anti-)symmetrization of the $A$ and $D$ indices.
The number prefactors are the values of the projector evaluated on the projected eigenvalue. For example, the denominator in $P^{(1)}$ is $(2-3)(2-8)=6$.

Using \eqref{eq:raising10}, we can express them in terms of $I_{1}$ and $I_{4}$.
\begin{equation}\label{eq:AS10}
    \mathcal{S}=\frac{1}{2}(I_{1}+I_{4}),\quad \mathcal{A}=\frac{1}{2}(I_{1}-I_{4}).
\end{equation} 
The action of $\mathcal{C}_{2}^{\mathbf{10}}$ on the raised $I_{j}$ tensor is
\begin{equation}\label{eq:C10}
    (\mathcal{C}_{2}^{\mathbf{10}}I_{1},\cdots ,\mathcal{C}_{2}^{\mathbf{10}}I_{6})=(I_{1},\cdots ,I_{6})
    \left(
    \begin{array}{cccccc}
        6&1&0&0&0&0\\
        4&4&0&4&0&0\\
        4&-1&4&0&1&0\\
        0&1&0&6&0&0\\
        0&1&1&-4&4&0\\
        0&0&1&0&-1&0
    \end{array}
    \right).
\end{equation}
Finally, substituting \eqref{eq:AS10} and \eqref{eq:C10} to \eqref{eq:projector10} and lowering back the indices, we get
\begin{equation}
    (D^{(0)},\cdots ,D^{(5)})=
    (I_{1},\cdots ,I_{6})
    \left(
    \renewcommand{\arraystretch}{1.15}
    \begin{array}{rrrrrrr}
        0 & \frac{1}{6} & 0&0&\frac{1}{2}&\frac{1}{3}\\
        0& -\frac{2}{3} & 0& 0& 0& \frac{2}{3}\\
        0&-\frac{4}{3}&\frac{6}{5}&-2& 2 &\frac{2}{15}\\
        0&\frac{1}{6}& 0& 0&-\frac{1}{2}&\frac{1}{3}\\
        0&\frac{4}{3}&-\frac{6}{5}&-2&2&-\frac{2}{15}\\
        \frac{1}{2}&-\frac{4}{3}&\frac{4}{5}&0&0&\frac{1}{30}
    \end{array}
    \right).
\end{equation} 

\bibliographystyle{nb}
\bibliography{refs}

\end{document}

%% file: preamble.tex
\usepackage[all]{xy}
\usepackage{amsfonts}
\usepackage{amscd}
\usepackage{amssymb}
\usepackage{amsmath,bbm}
\usepackage{graphicx}
\usepackage{epsfig}
\usepackage{latexsym}
\usepackage{mathtools}
\usepackage{hyperref}
\usepackage{amsthm}
\usepackage[vcentermath]{youngtab}
\usepackage{accents}
    
\usepackage{calligra}

\DeclareMathAlphabet{\mathcalligra}{T1}{calligra}{m}{n}
\DeclareFontShape{T1}{calligra}{m}{n}{<->s*[2.2]callig15}{}

\def \be  {\begin{equation}}
\def \ee  {\end{equation}}
\def \bea {\begin{equation}\begin{aligned}}
\def \eea {\end{aligned}\end{equation}}
\def \ba  {\begin{eqnarray}}
\def \ea  {\end{eqnarray}}
\def \bb  {\begin{thebibliography}}
\def \eb  {\end{thebibliography}}
\def \lab #1 {\label{#1}}

\newcommand\cC{\mathcal{C}}

\newcommand\cF{\mathcal{F}}

\newcommand\cM{\mathcal{M}}
\newcommand\cN{\mathcal{N}}

\newcommand\cT{\mathcal{T}}

\newcommand\cV{\mathcal{V}}
\newcommand\cW{\mathcal{W}}

\newcommand\e{\mathrm{e}}

\newcommand\la{\langle}
\newcommand\ra{\rangle}

\definecolor{cardinal}{rgb}{0.6,0,0}
\definecolor{darkgreen}{rgb}{0,0.5,0}
\definecolor{golden}{rgb}{0.92, 0.7, 0}
\definecolor{midnight}{rgb}{0, 0, 0.5}
\definecolor{darkblue}{rgb}{0.2, 0, 0.8}

\theoremstyle{definition}

\def\CL{{\cal L}}
\def\CN{{\cal N}}\def\CO{{\cal O}}
\def\CQ{{\cal Q}}
\def\CT{{\cal T}}\def\CV{{\cal V}}

\def\e{\epsilon}